\documentclass[10pt,aps,prx,secnumarabic,superscriptaddress,nofootinbib]{revtex4-2}
\usepackage{amsmath,amssymb,amsfonts}
\usepackage{graphicx}
\usepackage{xcolor}
\usepackage{amsthm}
\usepackage{fancyhdr}
\usepackage[calcwidth]{titlesec}
\usepackage{setspace}
\usepackage{extarrows}
\usepackage[hidelinks]{hyperref}
\hypersetup{
pdftitle={Exact chi-squared Identities for Quantum Decoupling and Convex Splitting},
pdfauthor={Pavel Shteyner, Rajeev Gangwar, and Gilad Gour}}

\usepackage[most]{tcolorbox}

\tcbset{
  papergraybox/.style={
    enhanced,
    breakable,
    sharp corners,
    boxrule=0pt,
    frame hidden,
    colback=black!4.5,
    borderline west={0.7pt}{0pt}{black!50},
    left=7pt,
    right=7pt,
    top=5pt,
    bottom=5pt,
    before skip=8pt,
    after skip=8pt
  }
}

\newtcolorbox{myt}[2][]{papergraybox,#1}
\newtcolorbox{myd}[2][]{papergraybox,#1}
\newtcolorbox{mye}[2][]{papergraybox,#1}
\newtcolorbox{myg}[2][]{papergraybox,#1}

\providecommand{\U}[1]{\protect\rule{.1in}{.1in}}

\usepackage{dsfont}

\usepackage{mathtools}

\usepackage[normalem]{ulem}
\newcommand{\stkout}[1]{\ifmmode\text{\sout{\ensuremath{#1}}}\else\sout{#1}\fi}

\def\1{\mathbf{1}}

\def\prob{{\rm Prob}}

\def\bchi{{\boldsymbol{\chi^2}}}
\def\bchimin{{\boldsymbol{\chi}^{\boldsymbol{2}}_{\min}}}
\def\bchiP{{\boldsymbol{\chi}^{\boldsymbol{2}}_P}}

\def\pos{{\rm Pos}}
\def\posd{{\rm Pos_{>0}}}

\def\cptp{{\rm CPTP}}

\def\ker{{\rm Ker}}

\newcommand{\epm}{\end{pmatrix}}
\newcommand{\bpm}{\begin{pmatrix}}

\renewcommand{\log}{{\operatorname{log}}}

\newcommand{\ebm}{\end{bmatrix}}
\newcommand{\bbm}{\begin{bmatrix}}

\def\bmyd{\begin{myd}{}
		\begin{definition}}
		\def\emyd{\end{definition}\end{myd}}

\def\bmyl{\begin{myg}{}
		\begin{lemma}}
		\def\emyl{\end{lemma}\end{myg}}

\def\bmyt{\begin{myt}{}
		\begin{theorem}}
		\def\emyt{\end{theorem}\end{myt}}

\def\bmyp{\begin{myg}{}
		\begin{proposition}}
		\def\emyp{\end{proposition}\end{myg}}

\def\bmyc{\begin{myg}{}
		\begin{corollary}}
		\def\emyc{\end{corollary}\end{myg}}

\def\M{\mathbb{M}}

\def\wt{\widetilde}

\def\>{\rangle}
\def\<{\langle}

\def\id{\mathsf{id}}
\def\mB{\mathcal{B}}
\def\mE{\mathcal{E}}

\def\mL{\mathcal{L}}
\def\mP{\mathcal{P}}

\def\mG{\mathcal{G}}

\newcommand{\supp}{\operatorname{supp}}

\newcommand{\rl}{\rangle\langle}

\renewcommand{\ge}{\geqslant}
\renewcommand{\le}{\leqslant}
\renewcommand{\geq}{\geqslant}
\renewcommand{\leq}{\leqslant}

\newcommand{\ben}{\begin{enumerate}}
	\newcommand{\een}{\end{enumerate}}

\theoremstyle{definition}
\newtheorem{theorem}{Theorem}
\theoremstyle{definition}
\newtheorem{corollary}{Corollary}
\theoremstyle{definition}
\newtheorem{lemma}{Lemma}
\newtheorem{proposition}{Proposition}

\theoremstyle{definition}
\newtheorem{definition}{Definition}

\theoremstyle{remark}

\usepackage{array}
\usepackage{amsmath}

\newcommand{\bea}{\begin{eqnarray}}
	\newcommand{\eea}{\end{eqnarray}}
\newcommand{\be}{\begin{equation}}
	\newcommand{\ee}{\end{equation}}
\newcommand{\ba}{\begin{equation}\begin{aligned}}
		\newcommand{\ea}{\end{aligned}\end{equation}}

\newcommand{\bee}{\begin{enumerate}}
	\newcommand{\eee}{\end{enumerate}}

\def\be{\begin{equation}}
	\def\ee{\end{equation}}

\newcommand{\herm}{{\rm Herm}}

\newcommand{\Q}{\mathbf{Q}}

\newcommand{\md}{\mathfrak{D}}

\newcommand{\mfu}{\mathfrak{U}}

\newcommand{\mK}{\mathcal{K}}

\newcommand{\lr}{\rangle\langle}

\newcommand{\tr}{{\rm Tr}}

\newcommand{\mbb}[1]{\mathbb{#1}}

\newcommand{\bra}[1]{\langle #1|}
\newcommand{\ket}[1]{|#1\rangle}

\newcommand{\eqdef}{\coloneqq}

\def\p{\mathbf{p}}
\def\q{\mathbf{q}}

\def\x{\mathbf{x}}

\def\u{\mathbf{u}}

\def\0{\mathbf{0}}

\def\tA{\tilde{A}}
\def\tB{\tilde{B}}
\def\tC{\tilde{C}}

\def\tR{{\tilde{R}}}

\def\tH{\tilde{H}}

\def\QMg{{\Q_2^{(g_M)}}}
\def\QMsup{{\Q_2^\M}}

\newcommand{\Power}{\widetilde\Q}

\newcommand{\bchiheading}{%
\texorpdfstring{$\bchi$}{chi-squared}%
}

\begin{document}
	
	\title{Exact \bchiheading{} Identities for Quantum Decoupling and Convex Splitting}
    \author{Pavel Shteyner}
	\email{p.shteyner@campus.technion.ac.il}
	\affiliation{Technion - Israel Institute of Technology, Faculty of Mathematics, Haifa 3200003, Israel}
    \author{Rajeev Gangwar}
	\email{rajeev@unist.ac.kr}
	\affiliation{Technion - Israel Institute of Technology, Faculty of Mathematics, Haifa 3200003, Israel}
    \affiliation{Department of Physics, Ulsan National Institute of Science and Technology (UNIST), Ulsan 44919, Republic of Korea}
    \author{Gilad Gour}
	\affiliation{Technion - Israel Institute of Technology, Faculty of Mathematics, Haifa 3200003, Israel}
	
	\date{\today}

\begin{abstract}
We study quantum decoupling and convex splitting using a family of quantum $\bchi$-divergences. We derive exact identities for the Haar-averaged divergence in decoupling and for the divergence of the convex-split state. The decoupling identity applies to general Hermiticity-preserving maps and Hermitian inputs, and retains the dependence on the input, the map, and an auxiliary reference operator. For convex splitting, we
extend the weighted identity for the sandwiched collision quantity to the entire quadratic family and
to Hermitian inputs. 
For the sandwiched R\'enyi quantity of order $1<\alpha\leq2$, we determine the exact supremum of the convex-split output quantity at fixed joint and marginal input values. We obtain the corresponding supremum over channels with a prescribed replacer component, both for the output quantity and for its Haar average over input unitaries. We use the two quadratic identities to derive smooth trace-distance bounds based on the measured quadratic divergence, as well as bounds involving measured Rényi divergences of orders $1<\alpha\leq2$. This includes factorized decoupling bounds for general channels, with separate terms describing the input and the channel. We also obtain direct bounds on squared purified distance for both decoupling and convex splitting. These bounds avoid the square-root loss that arises when passing from quadratic divergences through trace distance.
\end{abstract}

	\maketitle
	
	\tableofcontents

	\section{Introduction}
Metrics on the space of density operators play a central role in quantum information theory. Among the most widely used are the trace distance and the purified distance, both of which are genuine metrics and, moreover, divergences that satisfy the data-processing inequality (DPI)~\cite{Tomamichel2015,Wilde2013,KW2024,Watrous2018,Gour2025}. Their operational interpretations and stability properties make them especially valuable in single-shot analyses. In classical information theory, an additional and highly useful measure of distinguishability is the $\bchi$-distance, whose quadratic dependence on the underlying probability distribution often leads to sharper concentration bounds and simplified proofs~\cite{Tsybakov2009,CT2006}. Extending this divergence to the quantum domain, however, is inherently non-unique: as with essentially all classical divergences, the non-commutativity of density operators gives rise to multiple inequivalent quantum generalizations (see, e.g.,~\cite{Hayashi2006,Tomamichel2015,GT2020}).

The key structural advantage of the classical $\bchi$-distance is its quadratic dependence on the first argument (of the two input distributions), a feature that underlies many of its information-theoretic applications~\cite{Tsybakov2009}. Motivated by this observation, the present work focuses on a family of quantum $\bchi$-distances that preserve this quadratic dependence~\cite{TKR+2010}. This family includes the quadratic quantities associated with the Petz and sandwiched R\'enyi divergences of order two. The measured $\bchi$-divergence on states is the Bures member of this family, with an optimal projective measurement~\cite[Lemma~5]{TV2015}. The associated quadratic form, evaluated on tangent vectors to a family of states, coincides with the quantum Fisher information associated with the symmetric logarithmic derivative~\cite{BC1994,PG2011}. We then exploit this structure to derive exact identities for quantum decoupling and convex splitting.

Decoupling and convex splitting are two basic tools in single-shot quantum information theory. Both provide ways to make one quantum system approximately independent of another, and both underlie protocols for quantum communication and entanglement manipulation. The decoupling approach \cite{DBWR2014} achieves this by applying a random unitary followed by a quantum channel, and has applications to entanglement distillation \cite{ADHW2009,DHW2008}, quantum state merging~\cite{HOW2005}, and quantum state redistribution~\cite{Devetak-2008b,Yard09}. The convex split lemma, introduced by Anshu, Devabathini, and Jain~\cite{ADJ2017}, achieves a related effect by distributing a correlated state among many otherwise independent systems. It has become an important ingredient in quantum message compression and state redistribution~\cite{ADJ2017,AJW2018}. These techniques are particularly useful when resources are finite and no assumption of independent and identically distributed inputs is available.

The quality of decoupling or convex splitting is usually measured by the trace distance or the purified distance. Their analysis has led to a variety of bounds expressed in terms of smooth entropies and R\'enyi divergences. Among subsequent developments, Dupuis obtained decoupling bounds in terms of sandwiched R\'enyi entropies without smoothing~\cite{Dupuis2023NoSmoothing}, and Cheng and Gao established a tight one-shot analysis of convex splitting under the trace distance~\cite{ChengGao2025ConvexSplit}. More recently, Berta, Cheng, and Yao developed relative-entropy decoupling bounds with applications formulated in purified distance~\cite{BertaChengYao2026}, while Regula and Tomamichel derived smooth trace-distance bounds using measured R\'enyi divergences~\cite{RegulaTomamichel2026}. Cheng, Dupuis, and Gao obtained general-channel trace-distance bounds involving sandwiched R\'enyi entropies of both the input and the channel~\cite{ChengDupuisGao2026}. Cheng, Gao, Hirche, Huang, and Liu bounded the relative-entropy error for decoupling and convex splitting, including nonuniform splitting~\cite{ChengEtAlCovering2025}. Li and Yao~\cite{LY2024} studied error exponents for
catalytic decoupling, introduced in~\cite{Majenz-2017a}, and derived a strengthened convex-split bound.

In this paper, we study both decoupling and convex splitting through a family of quantum $\bchi$-distances. Our first identity determines the Haar-averaged output divergence in decoupling for a specified input, map, and reference operator. Our second determines the divergence of a weighted convex split from the joint and marginal input divergences. To obtain smooth trace-distance bounds, we apply these identities to Hermitian approximations of the input state. This requires the measured quadratic form on Hermitian operators, including its domain for singular references as characterized in~\cite{RegulaTomamichel2026}.

To describe the decoupling identity, let $\rho_{RA}\in\md(RA)$ and let $\mE_{A\to B}\in\cptp(A\to B)$ have normalized Choi state $\tau_{AB}$. Let $\u_A=I_A/|A|$. For $|A|>1$, we obtain
\be\label{bchi}
\int_{\mfu(A)}dU\;
\bchi\left(\mE_{A\to B}(U_{\!A}\rho_{RA}U_{\!A}^*)\big\|\rho_R\otimes\tau_B\right)
=
\frac{
\bchi\left(\rho_{RA}\big\|\rho_R\otimes\u_A\right)
\bchi\left(\tau_{AB}\big\|\u_A\otimes\tau_B\right)+\Delta
}{|A|^2-1}.
\ee
Here, $dU$ is the normalized Haar measure and $\Delta$, defined in~\eqref{eq:delta_definition}, measures the failure of the corresponding quadratic quantity $\Q_2$ to be multiplicative under tensor products. In particular, $\Delta=0$ for the Petz and sandwiched quantities. It also vanishes for every member of the family when $\tau_B=\u_B$, including the measured quantity. Theorem~\ref{thmchi2} gives the more general identity with an arbitrary reference $\omega_{RB}$, and also applies to Hermitian inputs and Hermiticity-preserving maps under the stated support condition. The identity and its decoupling consequences remain valid when Haar averaging is replaced by averaging over a unitary $2$-design.

Gour~\cite{Gour2025b} established an exact convex-split identity for the sandwiched collision quantity. Our second identity extends that result to every admissible quadratic divergence and to Hermitian first arguments. Let $\rho_{RA}\in\md(RA)$, $\sigma_A\in\md(A)$, and let $\p=(p_1,\ldots,p_n)$ be a probability distribution. Consider the state
\be\label{eq:intro:convex_split_state}
\tau_{RA^n}(\rho)
\eqdef\sum_{x=1}^n p_x\,
\rho_{RA_x}\otimes\bigotimes_{i\ne x}\sigma_{A_i}.
\ee
For any $\omega_R\in\md(R)$ such that $\rho_{RA}\ll\omega_R\otimes\sigma_A$, Theorem~\ref{csl} gives
\be\label{eq:intro:convex_split_identity}
\bchi\left(\tau_{RA^n}(\rho)\big\|\omega_R\otimes\sigma_A^{\otimes n}\right)
=\left(1-\|\p\|^2\right)\bchi(\rho_R\|\omega_R)
+\|\p\|^2\bchi(\rho_{RA}\|\omega_R\otimes\sigma_A),
\ee
where $\|\p\|^2=\sum_x p_x^2$. This identity holds throughout the quadratic family without a multiplicativity correction. In particular, for the uniform distribution and $\omega_R=\rho_R$, the $\bchi$-distance of the convex-split state from $\rho_R\otimes\sigma_A^{\otimes n}$ is exactly $1/n$ times the $\bchi$-distance of $\rho_{RA}$ from $\rho_R\otimes\sigma_A$. The theorem also allows Hermitian first arguments, which is essential for its smoothed applications.

For the sandwiched member of the family, we investigate what part of~\eqref{eq:intro:convex_split_identity} survives at orders $1<\alpha<2$. Write $\Power_\alpha$ for the sandwiched R\'enyi quantity defined in~\eqref{eq:def:power}. If the joint and marginal input quantities are fixed at $a=\Power_\alpha(\rho_{RA}\|\omega_R\otimes\sigma_A)$ and $b=\Power_\alpha(\rho_R\|\omega_R)$, respectively, Theorem~\ref{th:review-split} gives the exact supremum for the output quantity. For a probability distribution $\p$ and arbitrary $a \geq b \geq 1$,
\be
 \sup_{\substack{\Power_\alpha(\rho_{RA}\|\omega_R\otimes\sigma_A)=a\\
   \Power_\alpha(\rho_R\|\omega_R)=b}}
 \Power_\alpha\!\left(\tau_{RA^n}(\rho)\,\middle\|\,
                          \omega_R\otimes\sigma_A^{\otimes n}\right)
 =b+\|\p\|_\alpha^\alpha(a-b),
\ee
where the supremum ranges over states  $\rho_{RA},\omega_R, \sigma_A$ on finite-dimensional systems of arbitrary dimensions. The same supremum can be approached with $\sigma_A=\rho_A$. For the channel analogue, fix $0\le\lambda\le1$ and take the $A$-reference to be $\u_A$. We vary the states $\rho_{RA},\omega_R$ and the channel $\mE:A\to B$ over arbitrary finite dimensions. We require that $\mE$ admit the following implementation.
With probability $1-\lambda$, we discard the input on $A$ and prepare
$\tau_B=\mE(\u_A)$ on $B$. With probability $\lambda$, we apply a channel
that maps $\u_A$ to $\tau_B$. We retain only the output on $B$
(see~\eqref{eq:replacer-decomposition}). Proposition~\ref{prop:review-replacer} gives
\be
\sup_{\substack{\Power_\alpha(\rho_{RA}\|\omega_R\otimes\u_A)=a\\
   \Power_\alpha(\rho_R\|\omega_R)=b}}
 \Power_\alpha\!\left(
   \mE_{A\to B}(\rho_{RA})\,\middle\|\,\omega_R\otimes\tau_B
 \right)
 = b+\lambda^\alpha(a-b).
\ee
The supremum has the same value if we average the output quantity over Haar-random unitaries applied to $A$ before the channel.

We develop two types of consequences of the quadratic identities. The first concerns smooth trace-distance bounds. Following the Hermitian variational formulation of Regula and Tomamichel~\cite{RegulaTomamichel2026}, the smoothing permits operators $X\leq\rho$ with $\tr[\rho-X]\leq\varepsilon$, without requiring $X$ to be positive semidefinite. For decoupling, we apply the measured quadratic form to the centered output
$Z_U(X)=\mE_{A\to B}(U_{\!A}X_{RA}U_{\!A}^*)-X_R\otimes\tau_B$.
The identity evaluates the average of this quadratic form. Optimizing over the Hermitian approximation and an auxiliary reference state defines $V_{\mE}^\varepsilon(\rho)$ in~\eqref{eq:general_smoothed_V_optimized}. Section~\ref{subsec:decoupling:trace_distance} then gives
\be\label{eq:intro:smooth_decoupling}
\int_{\mfu(A)}dU\;\frac12
\left\|\mE_{A\to B}(U_{\!A}\rho_{RA}U_{\!A}^*)-\rho_R\otimes\tau_B\right\|_1
\leq\varepsilon+\frac12\sqrt{V_{\mE}^\varepsilon(\rho)},
\qquad 0\leq\varepsilon<1.
\ee
The reference state $\omega_{RB}$, optimized over in the definition of $V_{\mE}^\varepsilon(\rho)$, is auxiliary: the decoupling target remains $\rho_R\otimes\tau_B$. For $A=A_1A_2$ and $\mE=\tr_{A_2}$, our general-channel bound recovers the centered estimate of~\cite[Theorem~17, Eq.~(118)]{RegulaTomamichel2026} for every reference state $\sigma_R$. After smoothing, \eqref{eq:partial_trace_smoothed} retains the coefficient $|A|(|A_1|^2-1)/(|A|^2-1)$ under the square root. Replacing this coefficient by $|A_1|/|A_2|$ recovers the first inequality in~\cite[Eq.~(119)]{RegulaTomamichel2026}.

For convex splitting, the analogous argument yields
\be\label{eq:intro:smooth_convex_split}
\frac12\left\|\tau_{RA^n}(\rho)-\rho_R\otimes\sigma_A^{\otimes n}\right\|_1
\leq\varepsilon+\frac{\|\p\|}{2}
\sqrt{\inf_{\omega_R\in\md(R)}
\Q_2^{\varepsilon,\M}(\rho_{RA}\|\omega_R\otimes\sigma_A)},
\ee
where $\Q_2^{\varepsilon,\M}$ is the smooth measured collision quantity defined in~\eqref{eq:RT_Hermitian_smoothing}. For measured R\'enyi divergences of orders $1<\alpha\le2$, Corollary~\ref{cor:renyi-convex} bounds the trace distance with the weight factor $\|\p\|_\alpha$. In both trace-distance applications, regularization of the reference operators allows us to use the measured quadratic form on its full Hermitian domain. In particular, the bounds do not require additional support assumptions on the smoothing candidates and remain valid for singular reference states, including singular $\sigma_A$ in~\eqref{eq:intro:smooth_convex_split}.

The second type of consequence concerns the purified distance. For states, the sharp conversion $P^2\leq f(\bchi)$, where $f(x)=x/(1+x)$, allows us to bound the squared purified distance directly. Specializing~\eqref{bchi} to the sandwiched quantity gives
\be\label{eq:P2_new}
\int_{\mfu(A)}dU\;
P^2\left(\mE_{A\to B}(U_{\!A}\rho_{RA}U_{\!A}^*),\rho_R\otimes\tau_B\right)
\leq f\!\left(2^{-\tH_2(A|R)_\rho-\tH_2(A|B)_\tau}\right),
\ee
where $\tH_2(A|B)_\eta\eqdef-\widetilde D_2(\eta_{AB}\|I_A\otimes\eta_B)$ is the non-optimized sandwiched conditional R\'enyi entropy. When $\tau_B=\u_B$, both entropies can be replaced by the corresponding measured conditional entropies $H_2^\M$. Since $H_2^\M\geq\tH_2$, this gives a bound at least as strong as~\eqref{eq:P2_new}. The exact finite-dimensional bounds preceding this entropic simplification are given in Section~\ref{subsec:decoupling:purified_distance}.

For convex splitting, the measured member of the family gives
\be\label{eq:intro:purified_convex_split}
P^2\left(\tau_{RA^n}(\rho),\rho_R\otimes\sigma_A^{\otimes n}\right)
\leq f\!\left(\|\p\|^2
\left(2^{D_2^\M(\rho_{RA}\|\rho_R\otimes\sigma_A)}-1\right)\right),
\ee
provided $\rho_{RA}\ll\rho_R\otimes\sigma_A$; see Section~\ref{subsec:csl:purified_distance}. For uniform weights $\|\p\|^2=1/n$. These direct estimates avoid the square-root loss that arises when a bound on the same quadratic quantity is first converted to trace distance and then to purified distance: a quadratic bound $x$ gives $P^2\leq f(x)$, whereas the indirect route gives $P^2\leq\sqrt{x}$, with the corresponding averaged statements in the decoupling setting.

The paper is organized as follows. Section~\ref{sec:bchi} introduces the quadratic quantum $\bchi$-distances and their basic properties. Section~\ref{sec:identities} gives the exact identities for decoupling and convex splitting. Section~\ref{sec:review-powers} gives the sharp sandwiched R\'enyi bounds for convex splitting and for channels with a replacer component. Section~\ref{sec:distance-applications} returns to the two quadratic identities and derives their trace- and purified-distance consequences.

\section{Quadratic quantum \bchiheading-divergences}\label{sec:bchi}

All Hilbert spaces are finite-dimensional, and $|A|$ denotes
the dimension of system $A$. We write $\mL(A)$, $\mfu(A)$, $\herm(A)$,
$\pos(A)$, $\posd(A)$, and $\md(A)$ for the sets of linear, unitary,
Hermitian, positive semidefinite, positive definite,
and density operators on $A$, respectively.
Furthermore, $\herm(A\to B)$ denotes the space of
Hermiticity-preserving linear maps, and
$\cptp(A\to B)$ the set of quantum channels. We denote by $I_A$ the identity operator on $A$ and
by $\u_A\eqdef I_A/|A|$ the maximally mixed state. For an operator $X$, we denote its adjoint
(conjugate transpose) by $X^*$.

A tilde denotes a copy of a system, and
$\Phi_{A\tA}$ denotes the normalized maximally
entangled state on $A\tA$, with
$\ket{\Phi}_{A\tA}
=|A|^{-1/2}\sum_i\ket{i}_A\ket{i}_{\tA}$.
We write $F_{A\tA}$ for the swap operator on
$A\tA$. Identity maps and canonical relabelings
of tensor factors are left implicit.
For density operators $\rho,\sigma$, we use the
root fidelity $F(\rho,\sigma)
=\|\sqrt{\rho}\sqrt{\sigma}\|_1$ and the
purified distance
$P(\rho,\sigma)=\sqrt{1-F(\rho,\sigma)^2}$ \cite{Tomamichel-2010a}.
All logarithms are to base $2$.

We first recall the relation between the R\'enyi divergence and the
corresponding R\'enyi quantity. For probability distributions
$\p$ and $\q>0$, and $\alpha>0$, $\alpha\neq1$,
the classical R\'enyi divergence of order $\alpha$ is defined
as follows~\cite{Renyi_1961,Erven_2014}:
\be
D_\alpha(\p\|\q)
\eqdef
\frac{1}{\alpha-1}
\log\left(\sum_x p_x^\alpha q_x^{1-\alpha}\right)
\qquad \text{and}\qquad
\Q_\alpha(\p\|\q)
\eqdef
\sum_x p_x^\alpha q_x^{1-\alpha}.
\ee
We can equivalently write
\be
D_\alpha(\p\|\q)
=
\frac{1}{\alpha-1}\log\Q_\alpha(\p\|\q).
\ee
Given a quantum extension of the classical R\'enyi quantity, the associated quantum R\'enyi divergence is defined as
\be\label{eq:Dalpha}
D_\alpha(\rho\|\sigma)
\eqdef
\frac{1}{\alpha-1}\log\Q_\alpha(\rho\|\sigma).
\ee
The R\'enyi relative entropy of order $\alpha = 2$, often referred to as the \emph{collision relative entropy}~\cite{BG2014}, for two $d$-dimensional probability vectors $\p,\q\in\prob(d)$ (with $\q>0$) is defined as
	\be\label{eq:classicalQ2}
	D_2(\p\|\q)\eqdef\log\, \Q_2(\p\|\q)\;,\qquad \Q_2(\p\|\q)\eqdef\sum_{x\in[d]}\frac{p_x^2}{q_x}\;.
	\ee
	It is closely related to the $\bchi$-distance,
	\be
	\bchi(\p\|\q)\eqdef\sum_{x\in[d]}\frac{(p_x-q_x)^2}{q_x}=\Q_2(\p\|\q)-1\;.
	\ee
	Like all divergences, the extension of the $\bchi$-distance to the quantum domain is not unique. While several constructions (e.g., based on $\alpha$-$z$ divergences~\cite{AD2015}) satisfy the data-processing inequality (DPI), they generally do not preserve the characteristic quadratic dependence on the first argument. Since this quadratic structure is central to many applications, we restrict our attention to quantum extensions that retain it.
	
	The following family of quadratic quantum $\bchi$-divergences uses the weights from Petz's monotone-metric classification~\cite{PetzMonotone1996} and was studied in~\cite{TKR+2010}, which also shows that these divergences admit a simple bilinear representation and satisfy the DPI even for arbitrary $\rho\in\herm(A)$ and $\sigma\in\pos(A)$. 

    Following \cite[Eq.~(8)]{TKR+2010},  we call $g : (0,\infty)\to (0,\infty)$ \emph{admissible} if
\begin{align}\label{eq:admissible}
  \text{(i)}\ g(1)=1,\qquad
  \text{(ii)}\ g(r^{-1})=r\,g(r), \qquad
  \text{(iii)}\ -g \text{ is operator monotone.}
\end{align}
These are the defining properties of the class $\mathcal{K}$ in
\cite[Eq.~(8)]{TKR+2010} with $k=g$.

    Now let $\sigma=\sum_{x\in[d]}q_x|x\rangle\langle x|$, and let $g:(0,\infty)\to (0, \infty)$ be admissible. 
    We define the operator $\Gamma^\sigma\in\herm(A\otimes A)$, which we call the \emph{generator} of the quadratic $\bchi$-divergence, by
    \be\label{generator}
	\Gamma^\sigma
	\eqdef
	\sum_{x,y\in[d]}
	\frac1{q_x}\,
	g\!\left(\frac {q_y}{q_x}\right)
	|x\rangle\langle y|\otimes|y\rangle\langle x|\;.
	\ee
    When $\sigma$ is not positive definite, the expression above is understood on the reduced Hilbert space $\hat{A} \eqdef \supp(\sigma)$, where $\sigma > 0$. Equivalently, when regarded on the original Hilbert space, the generator is extended by zero outside $\hat{A}\otimes\hat{A}$:
    \be\label{+generator}
	\Gamma^\sigma
	\eqdef
	\sum_{\substack{x,y\in[d]: \\ q_x, q_y > 0}}
	\frac1{q_x}\,
	g\!\left(\frac {q_y}{q_x}\right)
	|x\rangle\langle y|\otimes|y\rangle\langle x|\;.
	\ee
    For the sake of simplicity, we restrict our attention to positive definite operators. The identities below can be generalized to positive semidefinite operators by restricting to their support spaces. A careful treatment of these generalizations can be found in Appendix~\ref{appendix:positivity}.
    
	\noindent\textbf{Properties of the Generator:}
    
    \ben
	\item Taking $\sigma_A=I_A$ gives
	\be
	\Gamma^I_{\!\!A\tA}=F_{A\tA}\;.
	\ee
	\item For every $\sigma\in\posd(A)$ and $r>0$
	\be\label{eq:rsigma}
	\Gamma^{r\sigma}=\frac1r\Gamma^{\sigma}.
	\ee
	\item For $\sigma\in\md(B), \sigma > 0$
	\be\label{tensor}
\Gamma^{I_A\otimes\sigma_B}_{\!\!AB\tA\tB}=F_{A\tA}\otimes\Gamma^{\sigma_B}_{\!\!B\tB}\;.
	\ee
\item For $\rho\in\posd(A)$ and $\sigma\in\posd(B)$ we have
	\be\label{58}
	\tr_{\tB}\left[(I_{AB\tA}\otimes\sigma_{\tB})\Gamma^{\rho\otimes\sigma}_{\!\!AB\tA\tB}\right]=\Gamma_{\!\!A\tA}^{\rho}\otimes I_B\;.
	\ee
	\begin{proof} Let $\rho_A=\sum_x p_x|x\rangle\langle x|$
and $\sigma_B=\sum_y q_y|y\rangle\langle y|$
be the spectral decompositions of $\rho_A$ and $\sigma_B$,
respectively.
		\ba
		\tr_{\tB}\left[(I_{AB\tA}\otimes\sigma_{\tB})\Gamma^{\rho\otimes\sigma}_{\!\!AB\tA\tB}\right]&=\sum_{\substack{x,x'\in[|A|]\\ y,y'\in[|B|]}}
		\frac1{p_xq_y}\,
		g\!\left(\frac {p_{x'}q_{y'}}{p_xq_{y}}\right)
		|x\rangle\langle x'|_{A}\otimes|y\lr y'|_{B}\otimes|x'\rangle\langle x|_{\tA}\,\tr\left[\sigma_{\tB}|y'\lr y|_{\tB}\right]\\
		&=\sum_{\substack{x,x'\in[|A|]\\ y\in[|B|]}}
		\frac1{p_x}\,
		g\!\left(\frac {p_{x'}}{p_x}\right)
		|x\rangle\langle x'|_{A}\otimes|y\lr y|_{B}\otimes|x'\rangle\langle x|_{\tA}\\
		&=\Gamma_{\!\!A\tA}^{\rho}\otimes I_B.
		\ea
	\end{proof}
    \een
     
	For $\rho\in\herm(A)$ and $\sigma\in\pos(A)$ we set
	\be\label{newdefq2}
	\Q_2(\rho\|\sigma)\eqdef\begin{cases}\tr\big[(\rho\otimes\rho)\Gamma^\sigma\big], \text{ if } \rho \ll \sigma;\\
    +\infty, \text{ otherwise}\end{cases},
	\qquad
	\bchi(\rho\|\sigma)\eqdef\begin{cases}\Q_2(\rho\|\sigma)-2\tr[\rho]+\tr[\sigma], \text{ if } \rho \ll \sigma;\\
    +\infty, \text{ otherwise}\end{cases},
	\ee
    where $\rho \ll\sigma$ denotes the inclusion $\supp(\rho) \subseteq \supp(\sigma)$. This representation will be particularly useful for decoupling arguments and will be used throughout the paper. Equivalently, when $\rho \ll \sigma$, expanding $\rho=\sum_{x,y}\langle x|\rho|y\rangle |x\rangle\langle y|$ yields the component form
	\be\label{newdefq3}
	\Q_2(\rho\|\sigma)
	=\sum_{\substack{x,y\in[d]: \\ q_x, q_y > 0}}
	\frac{1}{q_x}\,
	g\!\left(\frac{q_y}{q_x}\right)
	\big|\langle x|\rho|y\rangle\big|^2,
	\ee
	which makes the quadratic dependence on $\rho$ explicit.

The trace distance and the squared purified distance admit the following bounds in terms of $\bchi$~\cite{TKR+2010,Gour2025}.
	\ben
	\item For every $\rho\in\herm(A)$ and $\sigma\in\md(A)$\footnote{Although the bound in~\cite[Lemma~5]{TKR+2010} is stated for density operators, its proof extends directly to arbitrary Hermitian $\rho$, since the Cauchy--Schwarz argument applies to $\rho-\sigma$ without requiring $\rho$ to be a state.}
	\be\label{bb1}
	\bchi(\rho\|\sigma)\geq \|\rho-\sigma\|_1^2\;.
	\ee
	\item For every $\rho,\sigma\in\md(A)$
	\be\label{bb2}
	P^2(\rho,\sigma)\leq f\bigl(\bchi(\rho\|\sigma)\bigr),\qquad f(x)=\frac{x}{1+x},\quad f(+\infty)=1.
	\ee
	\een

In order to prove~\eqref{bb2}, recall that for $\rho \in \md(A)$, a nonzero $\eta \in \pos(A)$, and $\alpha\in(0,1)\cup(1,\infty)$
\be
 D_\alpha^\M(\rho\|\eta)
 :=\sup_{\mathcal M}
 D_\alpha\bigl(\mathcal M(\rho)\|\mathcal M(\eta)\bigr),
\ee
where the supremum is taken over POVM channels, and the classical R\'enyi divergence is understood
with the usual support conventions, allowing
nonnormalized reference operators.

The fidelity-attaining measurement
of Fuchs and Caves~\cite{FuchsCaves1995} gives
$-\log F^2=D_{1/2}^{\M}\leq D_2^{\M}$
for density operators. The inequality follows from
classical R\'enyi monotonicity under each measurement.
Moreover, data processing of $\Q_2$ under measurements
gives $2^{D_2^{\M}}\leq\Q_2=1+\bchi$.
Since $P^2=1-F^2$, these inequalities prove
\eqref{bb2}, including the trivial case $\bchi=+\infty$.
The bound is sharp for every member of the family,
as witnessed by the commuting distributions
$(1,0)$ and $(t,1-t)$, $0<t\leq1$.
The corresponding inequality for the sandwiched
quadratic quantity appears in~\cite[Eq.~(11)]{Gour2025b} and was used there
to obtain the convex-split bound
\cite[Eq.~(24)]{Gour2025b}.

    \noindent\textbf{Examples.} Several familiar quantum divergences of order $2$ belong to the class above. For \be
    g_{P}(r) = \frac{1 + r^{-1}}{2},
    \ee Equation~\eqref{newdefq3} gives
    \be\label{eq:Q_Petz}
    \Q_2^{(g_P)}(\rho\|\sigma) = \tr[\rho^2 \sigma^{-1}]
    \ee
    so that $D_2(\rho\|\sigma)= \log \Q_2^{(g_P)}(\rho\|\sigma)$ is the Petz R\'enyi relative entropy of order $2$ \cite{Petz-1986a}. Similarly,
    \be\label{eq:g_S}
    g_{S}(r) = r^\frac{-1}{2}
    \ee gives
    \be\label{eq:Q_g_S}
    \Q_2^{(g_S)}(\rho\|\sigma) = \widetilde\Q_2(\rho\|\sigma) = \tr[\sigma^\frac{-1}{2}\rho\sigma^\frac{-1}{2}\rho]
    \ee
    corresponding to the sandwiched R\'enyi relative entropy of order $2$ \cite{MDS+2013,WWY2014}; see \eqref{eq:E:tQ2}. The minimal (measured) quantum extension corresponds to\be\label{eq:g_M} g_{M}(r) = \frac{2}{1+r}; \ee
    see Appendix \ref{App1:min}.

    All weight functions above are admissible: $-g_P$ and $-g_M$ are operator monotone because $r\mapsto -r^{-1}$ and $r\mapsto -(1+r)^{-1}$ are, and $-g_S$ is operator monotone because $r^{-1/2}=(r^{-1})^{1/2}$ is operator decreasing, being the composition of the operator decreasing map $r\mapsto r^{-1}$ with the operator monotone map $t\mapsto t^{1/2}$.
    
    Not all quantum extensions of $\Q_2$ are multiplicative under tensor products; in particular, the minimal (measured) extension $\QMg$ is not. Indeed, $D_2^{\mathbb{M}}=\log\QMg$ satisfies the data-processing inequality and reduces to the classical R\'enyi divergence on commuting states, so if $\QMg$ were multiplicative then $D_2^{\mathbb{M}}$ would be additive, and hence $D_2^{\mathbb{M}}\geq \widetilde D_2$, since the sandwiched R\'enyi divergence is the smallest quantum generalization that is both additive and satisfies data processing~\cite[Sec.~4.2.2]{Tomamichel2015}. This contradicts the strict inequality $D_2^{\mathbb{M}}(\rho \| \sigma) < \widetilde D_2(\rho \| \sigma)$ valid for positive definite noncommuting states~\cite[Thm.~6]{Berta:2017}. Nevertheless, every quadratic quantity $\Q_2$ in this family is \emph{partially multiplicative}, in the sense that
    \be\label{multiplicativity}
 \Q_2(\rho_1\otimes\rho_2\|\sigma_1\otimes\sigma_2)=\Q_2(\rho_1\|\sigma_1)\Q_2(\rho_2\|\sigma_2)
	\ee
	whenever $\sigma_1$ or $\sigma_2$ is proportional to the identity. In terms of the generator~\eqref{generator}, this property follows from
	\be\label{tensor1}
 \Gamma^{I_{\!A}\otimes\sigma_{2}}_{\!\!AB\tA\tB}=F_{\!\!A\tA}\otimes\Gamma^{\sigma_{2}}_{\!\!B\tB}\quad\text{and}\quad\Gamma^{\sigma_{1}\otimes I_{\!B}}_{\!\!AB\tA\tB}=\Gamma^{\sigma_{1}}_{\!\!A\tA}\otimes F_{\!\!B\tB}\;.
	\ee

    Additionally, $\Q_2$ defined in \eqref{newdefq2} satisfies \emph{common factor multiplicativity}: Let $\rho \in \herm(A)$, $\sigma \in \posd(A)$, $\eta \in \posd(B)$. Then
    \be \label{CF:multiplicativity}
    \Q_2(\rho_A \otimes \eta_B \| \sigma_A \otimes \eta_B) = \Q_2(\rho_A \| \sigma_A ) \tr\left[\eta_B\right].
    \ee
    Indeed, \ba
				\Q_2(\rho_A \otimes \eta_B \| \sigma_A \otimes \eta_B)&= \tr\left[(\rho_A \otimes \eta_B \otimes \rho_{\tA} \otimes \eta_{\tB}) \Gamma^{\sigma\otimes \eta}_{AB\tA\tB} \right]\\
                &= \tr\left[(\rho_A \otimes \eta_B \otimes \rho_{\tA}) \tr_{\tB}\left[(I_{AB\tA} \otimes \eta_{\tB})\Gamma^{\sigma\otimes \eta}_{AB\tA\tB}\right]\right]\\
				\eqref{58}\to&= \tr\left[(\rho_A \otimes \eta_B \otimes \rho_{\tA}) (\Gamma^{\sigma}_{A\tA} \otimes I_{B})\right]\\
				&= \tr\left[(\rho_A \otimes \rho_{\tA}) \Gamma^{\sigma}_{A\tA}\right] \tr\left[\eta_B\right] = \Q_2(\rho_A \| \sigma_A ) \tr\left[\eta_B\right].
				\ea
    \section{Exact quadratic identities}\label{sec:identities}
	\subsection{Decoupling with \bchiheading-Distance}\label{subsec:decoupling}
	
	Let $\bchi$ and $\Q_2$ be as in~\eqref{newdefq2},
	$\rho\in\herm(RA)$, $\omega\in\pos(RB)$, $\mE\in\herm(A\to B)$, and set $\tau_{AB}\eqdef\mE_{\tA\to B}\big(\Phi_{A\tA}\big)$. Throughout this subsection, we assume that $|A| > 1$. Moreover, set 
	\be \label{eq:kappa_1}
	\kappa_1\eqdef \bchi\left(\rho_{RA}\otimes\tau_{\tA B}\|\omega_{RB}\otimes\u_{A\tA}\right)-\bchi\left(\rho_{RA}\otimes\tau_{B}\|\omega_{RB}\otimes\u_{A}\right)
	\ee
	and
	\be \label{eq:kappa_2}
	\kappa_2\eqdef \bchi\left(\rho_{R}\otimes\tau_{A B}\|\omega_{RB}\otimes\u_{A}\right)-\bchi\left(\rho_{R}\otimes\tau_{B}\|\omega_{RB}\right)\;.
    \ee
	\bmyt\label{thmchi2}
	If \be\label{eq:thmchi2_supports} \rho_{RA} \otimes \tau_{\tA B} \ll \omega_{RB} \otimes \u_{A\tA},
    \ee then
	\be\label{eq:thmchi2}
	\int_{\mfu(A)} dU\;\bchi\left(\mE_{A\to B}(U_{\!A}\rho_{RA}U_{\!A}^*)\big\|\omega_{RB}\right)-\bchi(\rho_{R}\otimes\tau_B\|\omega_{RB})
	=\frac{
		\kappa_1-\kappa_2}{|A|^2-1}\;.
	\ee
	Moreover, relation~\eqref{eq:thmchi2} still holds  if we replace everywhere $\bchi$ with $\Q_2$.
	\emyt
    The proof can be found in Appendix~\ref{appendix:thm1}. Condition~\eqref{eq:thmchi2_supports} ensures that every $\bchi$ in~\eqref{eq:thmchi2} is finite; see Appendix~\ref{appendix:positivity_thm1}. Exact second-moment calculations already appear in collision-entropy
decoupling proofs~\cite[Section~3.3]{DBWR2014}. Our proof uses only the two-copy twirl~\eqref{twirling010} and the first-moment identity~\eqref{eq:Haar_first_moment}, both of which are reproduced by any exact unitary 2-design on $A$ \cite[Definition~3]{SDTR2013}. Consequently, \eqref{eq:thmchi2} holds with Haar averaging replaced by averaging over the design, and the trace- and purified-distance decoupling bounds in Sections \ref{subsec:decoupling:trace_distance} and \ref{subsec:decoupling:purified_distance} hold with the same right-hand sides.

    \bigskip
    The choice $\omega_{RB} = \rho_R \otimes \tau_B$ is the most natural reference operator for the decoupling problem, as it corresponds to the output being uncorrelated with the reference system $R$. For this special case, we obtain
    \begin{myt}{} If
    \ba\label{eq:thmchi2_special_case_supports}
\rho_R\in\pos(R)&, \quad \tau_B \in \pos(B);\\
\rho_{RA} \ll \rho_R\otimes \u_{A}&, \quad
\tau_{AB} \ll \u_{A} \otimes \tau_{B},
\ea
    then
	\be\label{eq:thmchi2_special_case}
	\int_{\mfu(A)} dU\;\bchi\left(\mE_{A\to B}\left(U_{\!A}\rho_{RA}U_{\!A}^*\right)\big\|\rho_R\otimes \tau_B\right)=
	\frac {\bchi\left(\tau_{AB}\|\u_A\otimes\tau_B\right)\bchi\left(\rho_{AR}\|\u_A\otimes\rho_R\right)+\Delta}{|A|^2-1},
	\ee
	where
	\be\label{eq:delta_definition}
	\Delta\eqdef \Q_2\left(\rho_{RA}\otimes\tau_{\tA B}\big\|(\rho_{R}\otimes \u_{A})\otimes(\u_{\tA}\otimes\tau_{B})\right)-\Q_2\left(\rho_{RA}\big\|\rho_{R}\otimes \u_{A}\right)\Q_2\left(\tau_{A B}\big\| \u_{A}\otimes\tau_{B}\right)\;.
	\ee
    \end{myt}
	Interestingly,  $\Delta=0$ if either $\Q_2$ is multiplicative under tensor products or $\tau_B$ is proportional to the identity matrix.
    
	The proof can be found in Appendix~\ref{appendix:thm1_special_case}. Condition~\eqref{eq:thmchi2_special_case_supports} ensures that every $\bchi$ in~\eqref{eq:thmchi2_special_case} is finite and well-defined. Moreover, if $\rho_{RA}, \tau_{AB}\geq 0$, then~\eqref{eq:thmchi2_special_case_supports} is automatically satisfied; see Appendix~\ref{appendix:positivity_thm1_special_case}.

	\subsection{Weighted convex split}\label{subsec:csl}
	
	Let $\p\in\prob(n)$ and
	\be\label{fo0}
	\tau_{RA^n}\eqdef\sum_{x\in[n]}p_x\rho_{RA_x}\otimes\bigotimes_{\substack{i\in[n]\\i\neq x}}\sigma_{A_i}.
	\ee

	Let $n\in\mbb{N}$, $\rho\in\herm(RA)$, $\sigma\in\md(A)$, $\omega\in\md(R)$, $\bchi$ as in~\eqref{newdefq2}, and $\tau_{RA^n}$ as in Eq.~(\ref{fo0}).
	\bmyt\label{csl}
	If \be\label{eq:thm2:support_condition}\rho_{RA}\ll\omega_R\otimes\sigma_A, \ee then \be\label{0gmain0}
\bchi\left(\tau_{RA^n}\big\|\omega_R\otimes\sigma_{A}^{\otimes n}\right)= \left(1-\|\p\|^2\right)\bchi(\rho_{R}\|\omega_R)+\|\p\|^2\bchi(\rho_{RA}\|\omega_R\otimes\sigma_A)\;.
	\ee
	\emyt
    For density operators and the sandwiched weight function~\eqref{eq:g_S}, \eqref{0gmain0} is precisely the weighted identity of~\cite[Eq.~(58)]{Gour2025b}, since $\bchi=\Q_2-1$. The uniform-weight case is Lemma~1 of that work, which also allows arbitrary $\omega_R$. The proof for the full quadratic family can be found in Appendix~\ref{appendix:thm2}. The support condition~\eqref{eq:thm2:support_condition} ensures that both sides of \eqref{0gmain0} are finite. If the support condition fails, then $\bchi\left(\tau_{RA^n}\big\|\omega_R\otimes\sigma_{A}^{\otimes n}\right)=\bchi(\rho_{RA}\|\omega_R\otimes\sigma_A) = +\infty$; see Appendix~\ref{appendix:positivity_thm2}.

\section{Sharp bounds for sandwiched R\'enyi quantities}\label{sec:review-powers}

For the sandwiched quantity of order two, Theorem~\ref{csl} determines
the R\'enyi quantity of the convex-split output for each input from the joint and
marginal input quantities. We ask how large the output quantity can be when
these two numbers are prescribed at an order $1<\alpha<2$.

For $\alpha>1$, if $\supp\rho\subseteq\supp\xi$, the sandwiched R\'enyi quantity is
\be\label{eq:def:power}
 \Power_\alpha(\rho\|\xi)
 =\tr\!\left[\left(\xi^{\frac{1-\alpha}{2\alpha}}\rho\,
                        \xi^{\frac{1-\alpha}{2\alpha}}\right)^\alpha\right]
 =2^{(\alpha-1)\widetilde D_\alpha(\rho\|\xi)}.
\ee
All systems are finite-dimensional. The inverse powers are
taken on $\supp\xi$. If $\supp\rho\not\subseteq\supp\xi$, we set $\Power_\alpha(\rho\|\xi)=+\infty$. At $\alpha=2$, \eqref{eq:def:power} is the
quadratic quantity $\Q_2^{(g_S)}$ in~\eqref{eq:Q_g_S}.

\subsection{Weighted convex splitting}

Let $\p=(p_1,\ldots,p_n)$ be a probability vector and write
$\|\p\|_\alpha^\alpha=\sum_i p_i^\alpha$. In the notation of~\eqref{eq:intro:convex_split_state}, the term with the input in position $i$ and the resulting mixture are
\be
 \tau^i_{RA^n}(\rho)=\rho_{RA_i}\otimes\bigotimes_{j\ne i}\sigma_{A_j},
 \qquad
 \tau_{RA^n}(\rho)=\sum_{i=1}^n p_i\tau^i_{RA^n}(\rho).
\ee
The reference $\omega_R$ may differ from $\rho_R$. Data processing
under $\tr_A$ and then $\tr_R$ gives
\be
 \Power_\alpha(\rho_{RA}\|\omega_R\otimes\sigma_A)
 \ge \Power_\alpha(\rho_R\|\omega_R)
 \ge \Power_\alpha(1\|1)=1.
\ee
We prescribe the values of the first two quantities. The corresponding
classical problem for sums of independent nonnegative random variables
was studied in~\cite{IbragimovSharakhmetov2001}. Here the
$n$ terms share the system $R$ and need not commute.

\bmyt[Exact upper bound for weighted convex-splitting]\label{th:review-split}
Fix $1<\alpha\le2$, a probability vector $\p=(p_1,\ldots,p_n)$,
and real numbers $a\ge b\ge1$. Then
\be\label{eq:review-envelope}
 \sup_{\substack{\Power_\alpha(\rho_{RA}\|\omega_R\otimes\sigma_A)=a\\
   \Power_\alpha(\rho_R\|\omega_R)=b}}
 \Power_\alpha\!\left(\tau_{RA^n}(\rho)\,\middle\|\,
                          \omega_R\otimes\sigma_A^{\otimes n}\right)
 =b+\|\p\|_\alpha^\alpha(a-b),
\ee
where the supremum ranges over states  $\rho_{RA},\omega_R, \sigma_A$ on finite-dimensional systems of
arbitrary dimensions. The supremum has the same value if one also
requires $\sigma_A=\rho_A$. At $\alpha=2$, every triple of states
satisfying the two displayed constraints attains the stated value.
\emyt

The proof is in Appendix~\ref{app:sharp-split}. At $\alpha=2$, formula~\eqref{eq:review-envelope} is the sandwiched instance of Theorem~\ref{csl}. For $1<\alpha<2$, the upper bound holds for each input, and sharpness is obtained by varying the states and their dimensions.
For $\omega_R=\rho_R$, we have $\Power_\alpha(\rho_R\|\rho_R)=1$.
Taking the logarithm
of the pointwise upper bound from Theorem~\ref{th:review-split} gives
\be
 \widetilde D_\alpha\!\left(\tau_{RA^n}(\rho)\,\middle\|\,
                        \rho_R\otimes\sigma_A^{\otimes n}\right)\le \frac{1}{\alpha-1}\log_2\!\left[
 1+\|\p\|_\alpha^\alpha
 \left(2^{(\alpha-1)\widetilde D_\alpha(\rho_{RA}\|\rho_R\otimes\sigma_A)}
 -1\right)\right].
\ee
For the same pair of states, the root fidelity satisfies
$-\log_2 F^2=\widetilde D_{1/2}\le\widetilde D_\alpha$ by order
monotonicity. Together with the preceding inequality this gives
\be
 P^2\!\left(\tau_{RA^n}(\rho),\rho_R\otimes\sigma_A^{\otimes n}\right)\le 1-2^{-\widetilde D_\alpha(\tau_{RA^n}(\rho)\|
                                       \rho_R\otimes\sigma_A^{\otimes n})}\le 1-\left[1+\|\p\|_\alpha^\alpha
        \big(\Power_\alpha(\rho_{RA}\|\rho_R\otimes\sigma_A)-1\big)
                \right]^{-1/(\alpha-1)} .
\ee

\subsection{Channels with a replacer component}

Fix a channel $\mE:A\to B$ and let $\tau_B=\mE(\u_A)$.
The replacer channel with output $\tau_B$ is
$\mathcal R_{\tau_B}(X)=(\tr X)\tau_B$. On one part of a bipartite
state its action is
\be
 (\id_R\otimes\mathcal R_{\tau_B})(\rho_{RA})
 =\rho_R\otimes\tau_B.
\ee
Suppose $\mE$ admits the decomposition
\be\label{eq:replacer-decomposition}
 \mE=(1-\lambda)\mathcal R_{\tau_B}+\lambda\mathcal N,
 \qquad 0\le\lambda\le1,\qquad \mathcal N(\u_A)=\tau_B ,
\ee
where $\mathcal N:A\to B$ is a channel. The coefficients $1-\lambda$
and $\lambda$ are the probabilities of applying the replacer and
$\mathcal N$, respectively, and the choice of channel is discarded.
For $\lambda>0$, applying the decomposition to $\u_A$ gives
$\tau_B=(1-\lambda)\tau_B+\lambda\mathcal N(\u_A)$, which implies
the last equality in~\eqref{eq:replacer-decomposition}. For $\lambda=0$
we may take $\mathcal N=\mathcal R_{\tau_B}$.
A given $\mE$ may admit several values of $\lambda$.
We denote the smallest by $\lambda_{\min}(\mE)$, keeping the
replacer output fixed to $\tau_B=\mE(\u_A)$.

Let $\omega_R$ be a reference state. Applying a unitary $U$ on $A$
followed by $\mE$ sends the input and its reference to
\ba\label{eq:replacer-powers}
 \mE_{A\to B}(U_A\rho_{RA}U_A^*)
   &=(1-\lambda)\rho_R\otimes\tau_B
      +\lambda\mathcal N_{A\to B}(U_A\rho_{RA}U_A^*),\\
 \mE_{A\to B}\!\left(U_A(\omega_R\otimes\u_A)U_A^*\right)
   &=\omega_R\otimes\tau_B .
\ea
We compare the two outputs in
\eqref{eq:replacer-powers} using the sandwiched R\'enyi quantities of order $\alpha$.

\bmyp[Exact upper bound for a replacer mixture]\label{prop:review-replacer}
Fix $1<\alpha\le2$ and $0\le\lambda\le1$.
Let $\mE:A\to B$ admit~\eqref{eq:replacer-decomposition} at this
$\lambda$ and put $\tau_B=\mE(\u_A)$. For every pair of states
$\rho_{RA},\omega_R$ with
$\Power_\alpha(\rho_{RA}\|\omega_R\otimes\u_A)<\infty$,
and every $U \in \mfu(A)$,
\be\label{eq:replacer-upper}
 \Power_\alpha\!\left(
   \mE_{A\to B}(U_A\rho_{RA}U_A^*)\,\middle\|\,\omega_R\otimes\tau_B
 \right)\le (1-\lambda^\alpha)\Power_\alpha(\rho_R\|\omega_R)
       +\lambda^\alpha\Power_\alpha(\rho_{RA}\|\omega_R\otimes\u_A).
\ee

Moreover, for any real numbers $a\ge b\ge1$,
\be\label{eq:replacer-sup}
 \sup_{\substack{\Power_\alpha(\rho_{RA}\|\omega_R\otimes\u_A)=a\\
   \Power_\alpha(\rho_R\|\omega_R)=b}}
 \Power_\alpha\!\left(
   \mE_{A\to B}(\rho_{RA})\,\middle\|\,\omega_R\otimes\tau_B
 \right)
 = b+\lambda^\alpha(a-b),
\ee
where $\tau_B=\mE(\u_A)$ and the supremum ranges over states  $\rho_{RA},\omega_R$ on finite-dimensional systems of
arbitrary dimensions and channels $\mE:A\to B$ admitting \eqref{eq:replacer-decomposition}. Under the same constraints, one also has
\be\label{eq:replacer-haar}
 \sup_{\substack{\Power_\alpha(\rho_{RA}\|\omega_R\otimes\u_A)=a\\
   \Power_\alpha(\rho_R\|\omega_R)=b}}
 \int_{\mfu(A)}
 \Power_\alpha\!\left(
   \mE_{A\to B}(U_A\rho_{RA}U_A^*)\,\middle\|\,\omega_R\otimes\tau_B
 \right)dU =b+\lambda^\alpha(a-b),
\ee
where $dU$ is normalized Haar measure. Both suprema can be approached
by channels satisfying $\lambda_{\min}(\mE)=\lambda$, and for these
examples the integrand in~\eqref{eq:replacer-haar} is constant in $U$.
\emyp

To see the connection with Theorem~\ref{th:review-split}, take a convex split with filler $\u_A$ and give the first position probability $\lambda$. Keeping only that position gives $\lambda\rho_{RA}+(1-\lambda)\rho_R\otimes\u_A$. Applying $U$ and then $\mathcal N$ to $A$ gives exactly the first output in~\eqref{eq:replacer-powers}. Appendix~\ref{app:sharp-replacer} uses this observation to prove the bound and constructs channels and states approaching it.

\section{Applications to trace distance and purified distance}\label{sec:distance-applications}

We return to the exact identities of Theorems~\ref{thmchi2} and~\ref{csl}. For trace distance we apply the measured quadratic form to the difference between the output and its target. For purified distance we apply~\eqref{bb2} directly to the output divergence. In the two decoupling applications we assume $|A|>1$.

 \subsection{Trace-distance decoupling}\label{subsec:decoupling:trace_distance}

We now specialize Theorem~\ref{thmchi2} to the minimal (measured) quantum
$\bchi$-divergence and combine it with the Hermitian smoothing
approach of Regula and Tomamichel~\cite{RegulaTomamichel2026}.
As explained in Appendix~\ref{App1:min}, the resulting quantity
$\QMg$ agrees with the measured quantity $\QMsup$
for strictly positive reference operators, and also whenever the
support condition in~\eqref{newdefq2} holds. For singular references
and general Hermitian first arguments, however, the measured quantity
can be finite on a larger domain. We accommodate this domain by
regularizing the reference operators in  Appendix~\ref{app:distance-decoupling}.

The measured representation~\eqref{eq:A:mindef} gives the following
trace-norm bound, proved in~\eqref{eq:proof:trace_QM}.
For every $Y\in\herm(A)$ with $\tr Y=0$ and every $\sigma\in\md(A)$
\be\label{eq:trace_QM}
\|Y\|_1^2\leq \QMsup(Y\|\sigma).
\ee

\medskip

We now consider Theorem~\ref{thmchi2} for arbitrary $X\in \herm(RA)$ and $\mE_{A\to B}\in\cptp(A\to B)$ with $\tau_{AB}$ denoting its normalized
Choi state. For every $U\in\mfu(A)$, define
\be\label{eq:decoupling_deviation}
Z_U(X)\eqdef
\mE_{A\to B}(U_{\!A}X_{RA}U_{\!A}^*)
-X_R\otimes\tau_B.
\ee
Trace preservation and the Haar average give
\begin{gather}
\tr[Z_U(X)]=0;\label{eq:decoupling_deviation_trace}\\
\int_{\mfu(A)}dU\;
\mE_{A\to B}(U_{\!A}X_{RA}U_{\!A}^*)
=
X_R\otimes\tau_B.
\label{eq:decoupling_deviation_average}
\end{gather}
Initially take $\omega_{RB}\in\md(RB)$ to be strictly positive.
All the support conditions of Theorem~\ref{thmchi2} are then automatic.

Let $\kappa_1^\M(X,\omega)$ and $\kappa_2^\M(X,\omega)$ denote the
quantities in~\eqref{eq:kappa_1} and~\eqref{eq:kappa_2}, with $\bchi$
replaced by $\QMg$. As is shown in Appendix~\ref{app:distance-decoupling}, the $\Q_2$ version of Theorem~\ref{thmchi2}
therefore yields
\begin{myt}{}
\be\label{eq:centered_QM_exact}
\int_{\mfu(A)}dU\,
\QMg(Z_U(X)\|\omega_{RB})
=\frac{\kappa_1^\M(X,\omega)-\kappa_2^\M(X,\omega)}{|A|^2-1},
\ee
\end{myt}
For an arbitrary reference state $\omega_{RB}$, define
\be\label{eq:general_V}
V_{\mE}(X\|\omega)
\eqdef\int_{\mfu(A)}dU\,
\QMsup(Z_U(X)\|\omega_{RB}).
\ee
This nonnegative, possibly infinite quantity agrees with the
right-hand side of~\eqref{eq:centered_QM_exact} whenever the support
condition of Theorem~\ref{thmchi2} holds. More generally,
with $\omega_{RB,\delta}$ defined as in~\eqref{eq:measured_regularization},
\be\label{eq:general_V_regularization}
V_{\mE}(X\|\omega)
=\lim_{\delta\downarrow0}
\frac{\kappa_1^\M(X,\omega_\delta)-\kappa_2^\M(X,\omega_\delta)}
{|A|^2-1}.
\ee
To justify interchanging the limit and the Haar integral,
observe that, after dividing
$\QMg(Z_U(X)\|\omega_{RB,\delta})$
by the normalization factor
$1+\delta|R||B|$, the resulting nonnegative
integrand increases monotonically as
$\delta\downarrow0$. The monotone convergence
theorem therefore allows us to exchange the
limit and the integral. Since the normalization
factor tends to one, this establishes
\eqref{eq:general_V_regularization}, including
when the limit is infinite. Importantly, we
take the limit of the entire difference
$\kappa_1^\M-\kappa_2^\M$, avoiding an
undefined difference of potentially infinite
quantities at the singular reference.

Combining~\eqref{eq:trace_QM} with Jensen's inequality gives, for every
$X_{RA}\in\herm(RA)$ and every $\omega_{RB}\in\md(RB)$,
\be\label{eq:trace_decoupling_unsmoothed}
\int_{\mfu(A)}dU\,\frac12\|Z_U(X)\|_1
\leq\frac12\int_{\mfu(A)}dU\,
\sqrt{\QMsup(Z_U(X)\|\omega_{RB})}\leq\frac12\sqrt{V_{\mE}(X\|\omega)}.
\ee

Recall the generalized trace norm
\be
\|Y\|_+\eqdef\frac12\bigl(\|Y\|_1+|\tr[Y]|\bigr).
\ee
For $\rho\in\md(A)$, $\sigma\in\pos(A)$, and $\varepsilon\in[0,1)$,
let $\Q_2^{\varepsilon,\M}(\rho\|\sigma)$ denote the measured smooth
collision quantity introduced in~\cite{RegulaTomamichel2026}. Exponentiating the Hermitian variational representation in
 \cite[Theorem 2]{RegulaTomamichel2026} yields 
\be\label{eq:RT_Hermitian_smoothing}
\Q_2^{\varepsilon,\M}(\rho\|\sigma)
=
\inf\left\{
\QMsup(X\|\sigma): \,
X\in\herm(A),\quad X\leq\rho,\quad \|\rho-X\|_+\leq\varepsilon
\right\}.
\ee
In particular, the smoothing allows Hermitian approximations which
are not positive semidefinite. Since $X\leq\rho$, the operator $\rho-X$ is positive, and hence the
constraint $\|\rho-X\|_+\leq\varepsilon$ in~\eqref{eq:RT_Hermitian_smoothing} is equivalent to
$\tr[\rho-X]\leq\varepsilon$. 

For $\rho_{RA}\in\md(RA)$, define
\begin{myt}{} \be\label{eq:general_smoothed_V}
V_{\mE}^\varepsilon(\rho\|\omega)
\eqdef\inf_{\substack{X\in\herm(RA),\\ X\leq\rho, \quad \|\rho-X\|_+\leq \varepsilon}}
V_{\mE}(X\|\omega).
\ee
\end{myt}
Let $X$ be any such candidate and set $D_{RA}=\rho_{RA}-X_{RA}\geq0$.
The two operators
$\mE_{A\to B}(U_{\!A}D_{RA}U_{\!A}^*)$ and $D_R\otimes\tau_B$
are positive semidefinite and have the same trace
$\tr[D_{RA}]\leq\varepsilon$. Consequently,
\be\label{eq:general_smoothing_triangle}
\frac12\|Z_U(\rho)\|_1
\leq\frac12\|Z_U(X)\|_1+\frac12\|Z_U(D)\|_1
\leq\frac12\|Z_U(X)\|_1+\varepsilon.
\ee
Averaging, applying~\eqref{eq:trace_decoupling_unsmoothed}, and
then taking the infimum over $X$ proves the following.

\bmyp[Smooth trace-distance decoupling]\label{prop:smooth-trace-decoupling}
Let $\rho_{RA}\in\md(RA)$, let $\mE_{A\to B}\in\cptp(A\to B)$
have normalized Choi state $\tau_{AB}$, and let
$\omega_{RB}\in\md(RB)$ and $\varepsilon\in[0,1)$. Then
\be\label{eq:general_smoothed_trace_decoupling}
\int_{\mfu(A)}dU\,\frac12
\left\|\mE_{A\to B}(U_{\!A}\rho_{RA}U_{\!A}^*)
-\rho_R\otimes\tau_B\right\|_1
\leq\varepsilon+\frac12\sqrt{V_{\mE}^\varepsilon(\rho\|\omega)}.
\ee
\emyp

The reference $\omega_{RB}$ is auxiliary; the decoupling target
remains $\rho_R\otimes\tau_B$. We may therefore define
\begin{myt}{}
\be\label{eq:general_smoothed_V_optimized}
V_{\mE}^\varepsilon(\rho)
\eqdef\inf_{\omega_{RB}\in\md(RB)}
V_{\mE}^\varepsilon(\rho\|\omega)
=\inf_{\substack{\omega_{RB}\in\md(RB)\\\omega_{RB}>0}}
V_{\mE}^\varepsilon(\rho\|\omega).
\ee
\end{myt}
For the second equality,~\eqref{eq:measured_regularization_bound} gives
$V_{\mE}(X\|\omega_\delta)
\leq(1+\delta|R||B|)V_{\mE}(X\|\omega)$.
Every finite candidate value can thus be approached using strictly
positive reference states. The reverse inequality follows from
inclusion of the optimization domains.
Thus we obtain
\bmyc[Optimized smooth trace-distance decoupling]\label{cor:optimized-smooth-trace-decoupling}
Let $\rho_{RA}\in\md(RA)$, let
$\mE_{A\to B}\in\cptp(A\to B)$ have normalized Choi state
$\tau_{AB}$, and let $\varepsilon\in[0,1)$. Then, with
$V_{\mE}^\varepsilon(\rho)$ defined in~\eqref{eq:general_smoothed_V_optimized},
\be\label{eq:general_smoothed_trace_decoupling_optimized}
\int_{\mfu(A)}dU\,\frac12
\left\|\mE_{A\to B}(U_{\!A}\rho_{RA}U_{\!A}^*)
-\rho_R\otimes\tau_B\right\|_1
\leq\varepsilon+\frac12\sqrt{V_{\mE}^\varepsilon(\rho)}.
\ee
\emyc
The optimized quantity retains the full dependence on the channel
through~\eqref{eq:centered_QM_exact}. For example, if $\mE$ is
completely depolarizing, then $Z_U(X)=0$ for every $X$ and $U$,
and hence $V_{\mE}^\varepsilon(\rho)=0$.

\subsubsection*{Partial-trace decoupling}

We next specialize to partial-trace decoupling. Let $A=A_1A_2$, $|A_1| > 1$,
$B\simeq A_1$, and $\mE_{A\to B}=\tr_{A_2}$. Its normalized Choi state is
\be\label{eq:partial_trace_choi}
\tau_{AB}=\Phi_{A_1B}\otimes \u_{A_2},
\qquad \tau_B=\u_B.
\ee
For any reference state $\sigma_R$, specializing~\eqref{eq:general_smoothed_trace_decoupling} to $\omega_{RB}=\sigma_R\otimes\u_B$ gives the following bound; see Appendix~\ref{app:partial-trace}.
\begin{myt}{}
\be\label{eq:partial_trace_smoothed}
\int_{\mfu(A)}dU\,\frac12
\left\|\tr_{A_2}(U_{\!A}\rho_{RA}U_{\!A}^*)
-\rho_R\otimes \u_B\right\|_1
\leq\varepsilon+\frac12
\sqrt{\frac{|A|(|A_1|^2-1)}{|A|^2-1}
\Q_2^{\varepsilon,\M}(\rho_{RA}\|\sigma_R\otimes I_A)}.
\ee
\end{myt}
 Its dimension factor is at most $|A_1|/|A_2|$, recovering the smooth trace-distance bound of~\cite[Theorem~17]{RegulaTomamichel2026} for every $\sigma_R$.
Equation~\eqref{eq:partial_trace_smoothed_V} retains the centered quadratic quantity.
 
\subsubsection*{From smoothing to measured R\'enyi bounds}

We now convert the smooth measured collision bounds
into bounds involving measured R\'enyi divergences $D_\alpha^\M(\rho\|\eta)$
of orders $1<\alpha\leq 2$.
The reference operator $\eta$ need not have unit trace.
Both $D_\alpha^\M$ and
$\log\Q_2^{\varepsilon,\M}$ shift by $-\log s$
when $\eta$ is replaced by $s\eta$, $s>0$.

Appendix~\ref{app:distance-transfer} proves the following scalar
bound, which we use for both trace-distance applications.

\bmyc[Trace-distance bound via measured R\'enyi divergence]
\label{cor:renyi-transfer}
Let $\rho\in\md(S)$, let $\eta\geq0$ be a nonzero
reference operator on $S$, and let $c>0$.
Suppose that a quantity $T_0\in[0,1]$ satisfies
\be\label{eq:original_bound}
 T_0\leq\varepsilon+
 \frac12\sqrt{c\,\Q_2^{\varepsilon,\M}(\rho\|\eta)}
 \qquad (0\leq\varepsilon<1).
\ee
Then, for every $1<\alpha\leq2$,
\be\label{eq:renyi-transfer}
 T_0\leq\left(\frac{c\,2^{D_\alpha^\M(\rho\|\eta)}}4
 \right)^{(\alpha-1)/\alpha}.
\ee
\emyc
In the setting of privacy amplification, Regula and Cheng independently
derived the measured R\'enyi bound~\eqref{eq:renyi-transfer} by a
different argument; see Eq.~(70) and the proof of Corollary~9
in~\cite{RegulaCheng2026}.

\subsubsection*{Factorized bounds for general channels}

We now combine the R\'enyi bound with
the product-reference estimate \eqref{eq:mixed-variance-after_discarding} of Appendix~\ref{app:mixed-product}
to obtain an explicit decoupling bound for arbitrary quantum
channels.

Let $\tau_{AB}$ be the normalized Choi
state of the channel $\mE_{A\to B}$. Define
\be
 c_{\mE}^{P}
 =\frac{|A|}{|A|^2-1}
 \bchiP(\tau_{AB}\|\u_A\otimes\tau_B),
\ee
where $\bchiP$ denotes the quadratic $\chi^2$-divergence associated with the Petz R\'enyi quantity \eqref{eq:Q_Petz}.
We also introduce the optimized measured conditional
R\'enyi entropy
\be
 H_\alpha^{\M,\uparrow}(A|R)_\rho
 :=-\inf_{\omega_R\in\md(R)}
 D_\alpha^\M(\rho_{RA}\|\omega_R\otimes I_A).
\ee
We will prove the following.
\bmyc[Factorized R\'enyi trace-distance decoupling]
\label{cor:factorized-renyi-decoupling}
Let $\rho_{RA}\in\md(RA)$, and let
$\mE_{A\to B}\in\cptp(A\to B)$, with $|A|>1$,
have normalized Choi state $\tau_{AB}$.
For every $1<\alpha\leq2$,
\be\label{eq:renyi-channel}
\int_{\mfu(A)}dU\,\frac12
\left\|\mE_{A\to B}(U_{\!A}\rho_{RA}U_{\!A}^*)
-\rho_R\otimes\tau_B\right\|_1
\leq
\left(\frac{c_{\mE}^{P}}4\,
2^{-H_\alpha^{\M,\uparrow}(A|R)_\rho}
\right)^{(\alpha-1)/\alpha}.
\ee
\emyc

The proof can be found in Appendix \ref{app:factorized-renyi-decoupling}. The bound separates the input and channel contributions:
the input is characterized by a measured R\'enyi entropy of
order $\alpha$, while the channel factor involves the Petz
quadratic divergence of order two. Cheng, Dupuis, and
Gao~\cite{ChengDupuisGao2026} obtain a different
general-channel decoupling bound involving sandwiched
R\'enyi entropies of both the input and channel at order
$\alpha$.

For $\mE=\tr_{A_2}$, Equation~
\eqref{eq:partial_trace_choi} gives
\be\label{eq:c^P_mE}
 c_{\mE}^{P}
 =\frac{|A|(|A_1|^2-1)}{|A|^2-1}.
\ee
More generally, whenever $\tau_B=\u_B$, the channel reference $\u_A\otimes\tau_B$ is proportional to the identity. Consequently, all quadratic quantities coincide on the channel term. Moreover, partial multiplicativity~\eqref{multiplicativity} implies equality in~\eqref{eq:mixed-tensor} and thus the estimate~\eqref{eq:mixed-variance} holds with equality, although discarding the marginal subtraction still yields an inequality in \eqref{eq:mixed-variance-after_discarding}.

Substituting the coefficient \eqref{eq:c^P_mE} into
\eqref{eq:renyi-channel} gives the corresponding
measured R\'enyi bound for partial-trace decoupling.
Replacing it by $|A_1|/|A_2|$ using
\eqref{eq:RT_dimension_relaxation} recovers
\cite[Corollary~20]{RegulaTomamichel2026}.
Our bound retains the sharper
coefficient, which is also present in \cite[Eq.~(118)]{RegulaTomamichel2026}.

\subsection{Purified-distance decoupling}\label{subsec:decoupling:purified_distance}

We now consider another consequence of Theorem~\ref{thmchi2}. The preceding application concerns trace-distance decoupling. A
different consequence of the same quadratic equality is obtained by
bounding the purified distance directly, without first passing through
the trace distance.

Let $\rho_{RA}\in\md(RA)$ and
$\mE_{A\to B}\in\cptp(A\to B)$. Then the normalized Choi operator
$\tau_{AB}$ is a state, and the support conditions in
\eqref{eq:thmchi2_special_case_supports} are automatically satisfied; see
Appendix~\ref{appendix:positivity_thm1_special_case}. Let
$a_g=\bchi(\rho_{RA}\|\rho_R\otimes\u_A)$ and
$b_g=\bchi(\tau_{AB}\|\u_A\otimes\tau_B)$ for the chosen weight function $g$.
By \eqref{eq:thmchi2_special_case}, the exact average of the output
divergence is $C_g=(a_g b_g+\Delta)/(|A|^2-1)$, and hence $C_g\geq0$.
Applying \eqref{bb2} for each $U$ and then Jensen's inequality for the
increasing concave function $f(x)=x/(1+x)$ gives
\begin{equation}\label{eq:purified_chi_bound}
 \int dU\,P^2\bigl(\mE(U_A\rho_{RA}U_A^*),\rho_R\otimes\tau_B\bigr)
 \leq f(C_g)=\frac{a_g b_g+\Delta}{|A|^2-1+a_g b_g+\Delta}.
\end{equation}
When $\Delta=0$, this becomes
\begin{myt}{}
\begin{equation}\label{eq:purified_chi_product}
 \int dU\,P^2\bigl(\mE(U_A\rho_{RA}U_A^*),\rho_R\otimes\tau_B\bigr)
 \leq\frac{a_g b_g}{|A|^2-1+a_g b_g}.
\end{equation}
\end{myt}

For the sandwiched quadratic quantity, corresponding to the weight
function~\eqref{eq:g_S}, full multiplicativity implies
$\Delta=0$. As shown in Appendix~\ref{App:proof:eq:P2_new},
\eqref{eq:purified_chi_product} then yields the purified-distance bound \eqref{eq:P2_new} stated in the introduction:
\begin{myt}{}
\be\label{eq:purified_sandwiched_entropy}
\int_{\mfu(A)}dU\;
P^2\left(
\mE_{A\to B}(U_{\!A}\rho_{RA}U_{\!A}^*),
\rho_R\otimes\tau_B
\right)
\leq
 f\!\left(2^{-\tilde H_2(A|R)_\rho-\tilde H_2(A|B)_\tau}\right).
\ee
\end{myt}

The measured quadratic divergence can lead to a further improvement in
the important case in which $\tau_B$ is proportional to the identity.
Indeed, in this case partial multiplicativity implies that
$\Delta=0$ also for $\QMg$. Define the corresponding
non-optimized measured conditional entropy by
\be\label{eq:measured_conditional_entropy}
H_2^\M(A|B)_\eta
\eqdef
-D_2^\M\left(
\eta_{AB}\big\|I_A\otimes\eta_B
\right).
\ee
The argument of Appendix~\ref{App:proof:eq:P2_new}, after the vanishing of
the correction term, uses only the homogeneity of $\Q_2$ in its second
argument, data processing, and the bound~\eqref{bb2}, and therefore applies
equally to $\QMg$. Hence, whenever $\tau_B\propto I_B$,
\begin{myt}{}
\be\label{eq:purified_measured_entropy}
\int_{\mfu(A)}dU\;
P^2\left(
\mE_{A\to B}(U_{\!A}\rho_{RA}U_{\!A}^*),
\rho_R\otimes\tau_B
\right)
\leq f\!\left(2^{-H_2^\M(A|R)_\rho-H_2^\M(A|B)_\tau}\right).
\ee
\end{myt}
Applying Lemma~\ref{lem:A:min} to the sandwiched weight function \eqref{eq:g_S} gives
$D_2^\M\leq\widetilde D_2$ and therefore
\be
H_2^\M(A|B)_\eta\geq\widetilde H_2(A|B)_\eta.
\ee
Thus, in this setting~\eqref{eq:purified_measured_entropy} strengthens
the sandwiched bound~\eqref{eq:purified_sandwiched_entropy}.

The direct purified-distance estimate above has a qualitative
advantage over obtaining a purified-distance bound indirectly from
the corresponding trace-distance estimate. To see this, suppose that the exact averaged divergence in \eqref{eq:purified_chi_bound} is $x=C_g$. The direct application of~\eqref{bb2} gives
\be\label{eq:purified_direct_x}
\int_{\mfu(A)}dU\;
P^2\left(
\mE_{A\to B}(U_{\!A}\rho_{RA}U_{\!A}^*),
\rho_R\otimes\tau_B
\right) \leq f(x).
\ee
By contrast, applying the trace-norm bound to the same quadratic
estimate and using Jensen's inequality gives
\be
\int_{\mfu(A)}dU\;
\frac12
\left\|
\mE_{A\to B}(U_{\!A}\rho_{RA}U_{\!A}^*)
-
\rho_R\otimes\tau_B
\right\|_1
\leq
\frac12\sqrt{x}.
\ee
Using $P^2(\rho,\sigma)\leq\|\rho-\sigma\|_1$ (see \cite[Theorem 1]{Fuchs-1999a}) would then yield only
\be\label{eq:purified_indirect_x}
\int_{\mfu(A)}dU\;
P^2\left(
\mE_{A\to B}(U_{\!A}\rho_{RA}U_{\!A}^*),
\rho_R\otimes\tau_B
\right)
\leq\sqrt{x}.
\ee
Thus, in the small-error regime $0\leq x\leq 1$, a direct analysis in $\bchi$ avoids the square-root loss
introduced by passing through trace distance. In particular, if in an
asymptotic setting
\be
x_n=\exp[-nE+o(n)],
\ee
then for $E>0$ the right-hand sides of~\eqref{eq:purified_direct_x}
and~\eqref{eq:purified_indirect_x} are $\exp[-nE+o(n)]$ and
$\exp[-nE/2+o(n)]$, respectively. These are the decay rates of the
two upper bounds obtained from the same $x_n$. Relative-entropy decoupling bounds also yield
direct estimates of squared purified distance through
$P^2(\rho,\sigma)\leq 1-2^{-D(\rho\|\sigma)}$,
and thus can avoid the same square-root loss;
see~\cite{BertaChengYao2026,ChengEtAlCovering2025}.

 \subsection{Trace-distance convex splitting}\label{subsec:csl:trace_distance}

We next combine Theorem~\ref{csl} with the measured quadratic quantity
and Hermitian smoothing. Let $\sigma_A\in\md(A)$ and $\p\in\prob(n)$.
For $X_{RA}\in\herm(RA)$, define
\be\label{eq:csl_tau_X}
\tau_{RA^n}(X)\eqdef
\sum_{x\in[n]}p_x X_{RA_x}\otimes
\bigotimes_{\substack{i\in[n]\\i\neq x}}\sigma_{A_i},
\ee
so that $\tau_{RA^n}(\rho)=\tau_{RA^n}$ in~\eqref{fo0}, and set
\be\label{eq:csl_deviation}
Z(X)\eqdef\tau_{RA^n}(X)-X_R\otimes\sigma_A^{\otimes n}.
\ee
Since $\sum_xp_x=\tr[\sigma_A]=1$, we have
\be\label{eq:csl_deviation_trace}
\tr[Z(X)]=0.
\ee

For strictly positive $\omega_R$ and $\sigma_A$, expand the quadratic form of $Z(X)$ to obtain the centered version of Theorem~\ref{csl}. Appendix~\ref{app:distance-split} calculates the cross term explicitly.

\begin{myt}{}
\be\label{eq:csl_centered_Q}
\Q_2(Z(X)\|\omega_R\otimes\sigma_A^{\otimes n})
=\|\p\|^2
\left(\Q_2(X_{RA}\|\omega_R\otimes\sigma_A)
-\Q_2(X_R\|\omega_R)\right).
\ee
\end{myt}

Under the support condition of Theorem~\ref{csl}, the same identity holds for singular references. For the measured quantity, the trace-distance estimate extends to any Hermitian $X$ with $\QMsup(X_{RA}\|\omega_R\otimes\sigma_A)<\infty$, as shown in~\eqref{eq:csl_trace_unsmoothed}. Hermitian smoothing and omission of the nonnegative marginal term give the following result. Retaining that term gives the stronger bound~\eqref{eq:csl_smoothed_trace_centered}.

\bmyp[Smooth trace-distance convex split]\label{prop:smooth-trace-convex-split}
Let $n\geq1$ be an integer, let $\p\in\prob(n)$, and let
$\rho_{RA}\in\md(RA)$, $\sigma_A\in\md(A)$, and
$\omega_R\in\md(R)$. For $\varepsilon\in[0,1)$ and the convex-split
state $\tau_{RA^n}(\rho)$ defined in~\eqref{eq:csl_tau_X},
\be\label{eq:csl_smoothed_trace}
\frac12\left\|\tau_{RA^n}(\rho)-\rho_R\otimes\sigma_A^{\otimes n}\right\|_1
\leq\varepsilon+\frac{\|\p\|}{2}
\sqrt{\Q_2^{\varepsilon,\M}(\rho_{RA}\|\omega_R\otimes\sigma_A)}.
\ee
\emyp
Appendix~\ref{app:distance-split} proves~\eqref{eq:csl_smoothed_trace}
for arbitrary reference states, including singular $\omega_R$ or $\sigma_A$. If the smooth quantity is finite, only candidates with finite
measured objective are needed to approach its infimum; otherwise the
bound is immediate. In particular, candidates outside the support
of $\omega_R\otimes\sigma_A$ are not excluded.

The state $\omega_R$ is auxiliary, whereas $\sigma_A$ specifies the
convex-split construction and its target. Optimizing over $\omega_R$
thus gives the following.

\bmyc[Optimized smooth trace-distance convex split]\label{cor:optimized-smooth-trace-convex-split}
Let $n\geq1$ be an integer, let $\p\in\prob(n)$, and let
$\rho_{RA}\in\md(RA)$ and $\sigma_A\in\md(A)$.
For $\varepsilon\in[0,1)$ and the convex-split state
$\tau_{RA^n}(\rho)$ defined in~\eqref{eq:csl_tau_X},
\be\label{eq:csl_smoothed_trace_optimized}
\frac12\left\|\tau_{RA^n}(\rho)-\rho_R\otimes\sigma_A^{\otimes n}\right\|_1
\leq\varepsilon+\frac{\|\p\|}{2}
\sqrt{\inf_{\omega_R\in\md(R)}
\Q_2^{\varepsilon,\M}(\rho_{RA}\|\omega_R\otimes\sigma_A)}.
\ee
\emyc
The same optimization may be restricted to strictly positive
$\omega_R$; see Appendix~\ref{app:distance-split}. 

\subsubsection*{Measured R\'enyi bounds for convex splitting}

For $1<\alpha<2$, applying Corollary~\ref{cor:renyi-transfer}
directly to~\eqref{eq:csl_smoothed_trace} gives the weight factor $\|\p\|_2^{2(\alpha-1)/\alpha}$. To obtain $\|\p\|_\alpha$ for nonuniform weights, Appendix~\ref{app:proof_cor:renyi-convex}
smooths each position separately before using the scalar minimization from the proof of Corollary~\ref{cor:renyi-transfer}. For
\be
 J_\alpha^\M(\rho\|\sigma_A)
 :=\inf_{\omega_R\in\md(R)}
 D_\alpha^\M(\rho_{RA}\|\omega_R\otimes\sigma_A)
\ee
we obtain
\bmyc[Measured R\'enyi convex-split bound]
\label{cor:renyi-convex}
Let $\rho_{RA}\in\md(RA)$, let
$\sigma_A\in\md(A)$, and let $\p$ be a probability
distribution on $\{1,\ldots,n\}$.
Then, for every $1<\alpha\leq2$,
\be\label{eq:renyi-convex}
 \frac12\|\tau_{RA^n}(\rho)-\rho_R\otimes\sigma_A^{\otimes n}\|_1
 \leq \left(\frac{2^{J_\alpha^\M(\rho\|\sigma_A)}}4\right)^{(\alpha-1)/\alpha}\|\p\|_\alpha.
\ee
\emyc

For $1<\alpha<2$, H\"older's inequality yields $\|\p\|_\alpha\leq\|\p\|_2^{2(\alpha-1)/\alpha}$. Equality in H\"older's inequality requires the vectors $(p_i)_i$ and $(p_i^2)_i$ to be proportional, so the inequality is strict whenever the positive weights are unequal.

For uniform weights, $\|\p\|^2=1/n$, and the bound can
be further optimized over $\alpha$. At each order,
the prefactor is
$2^{-2(\alpha-1)/\alpha}$, as in the convex-split
bound of Cheng and Gao~\cite[Eq.~(106)]{ChengGao2025ConvexSplit},
but with the optimized measured R\'enyi divergence
in place of the optimized sandwiched divergence.
Since $D_\alpha^\M\leq\widetilde D_\alpha$
by data processing under measurements,
\eqref{eq:renyi-convex} is at least as strong
at each order.

A further refinement is possible by retaining part
of the marginal subtraction in the centered convex-split
estimate~\eqref{eq:csl_smoothed_trace_centered}. This is particularly convenient at $\alpha=2$, where no smoothing optimization is needed. Indeed, at
$\varepsilon=0$, the one-outcome measurement gives
$\QMsup(\rho_R\|\omega_R)\geq(\tr\rho_R)^2=1$. Consequently, optimizing over $\omega_R$ yields
\be
\frac12\|\tau_{RA^n}(\rho) - 
\rho_R\otimes\sigma_A^{\otimes n}\|_1
\leq
\frac{\|\p\|}{2}
\sqrt{2^{J_2^\M(\rho\|\sigma_A)}-1}.
\ee
This improves the corresponding uncentered bound
and vanishes when $\rho_{RA}=\rho_R\otimes\sigma_A$.

\subsection{Purified-distance convex splitting}\label{subsec:csl:purified_distance}

The
preceding applications of Theorem~\ref{csl} concern the trace distance. A
different consequence of the same quadratic equality is obtained by
bounding the purified distance directly, without first passing
through the trace distance.

Let $\rho_{RA}\in\md(RA)$ and $\sigma_A\in\md(A)$, and assume that
\be\label{eq:csl_purified_support}
\rho_{RA}\ll\rho_R\otimes\sigma_A.
\ee
Thus, the support condition~\eqref{eq:thm2:support_condition} is
satisfied for the choice $\omega_R=\rho_R$. Moreover,
$\tau_{RA^n}$ and $\rho_R\otimes\sigma_A^{\otimes n}$ are both
states. Theorem~\ref{csl} at $\omega_R=\rho_R$
gives $\bchi(\tau_{RA^n}\|\rho_R\otimes\sigma_A^{\otimes n})
=\|\p\|^2\bchi(\rho_{RA}\|\rho_R\otimes\sigma_A)$. Thus \eqref{bb2} gives
\begin{myt}{}
\be\label{eq:csl_purified_chi}
P^2(\tau_{RA^n},\rho_R\otimes\sigma_A^{\otimes n})
 \leq f\bigl(\|\p\|^2\bchi(\rho_{RA}\|\rho_R\otimes\sigma_A)\bigr).
\ee
\end{myt}

We may in particular specialize~\eqref{eq:csl_purified_chi} to the
minimal measured quadratic divergence. Define
\be\label{eq:csl_mu_M}
\mu_{\M}
\eqdef
\bchimin\left(
\rho_{RA}\big\|\rho_R\otimes\sigma_A
\right)
=
\QMg\left(
\rho_{RA}\big\|\rho_R\otimes\sigma_A
\right)-1.
\ee
The second equality follows because both arguments are normalized
states. Equation~\eqref{eq:csl_purified_chi} then yields
\begin{myt}{}
\be\label{eq:csl_purified_measured}
P^2\left(
\tau_{RA^n},
\rho_R\otimes\sigma_A^{\otimes n}
\right)
\leq \frac{\|\p\|^2\mu_{\M}}{1+\|\p\|^2\mu_{\M}}.
\ee
\end{myt}
Equivalently, since
$D_2^\M=\log\QMg$,
\be\label{eq:csl_purified_measured_entropy}
P^2\left(
\tau_{RA^n},
\rho_R\otimes\sigma_A^{\otimes n}
\right)
\leq f\!\left(\|\p\|^2
\left(2^{D_2^\M(\rho_{RA}\|\rho_R\otimes\sigma_A)}-1\right)\right).
\ee

For the standard convex-split construction with the uniform
distribution $p_x=1/n$, we have $\|\p\|^2=1/n$, and therefore
\begin{myt}{}
\be\label{eq:csl_purified_uniform}
P^2\left(
\tau_{RA^n},
\rho_R\otimes\sigma_A^{\otimes n}
\right)
\leq \frac{\mu_{\M}}{n+\mu_{\M}}.
\ee
\end{myt}
Gour~\cite[Eq.~(24)]{Gour2025b} obtained this rational bound for uniform weights
with the sandwiched quantity $\mu_S$. Since $\mu_\M\leq\mu_S$ and $f$ is
increasing, \eqref{eq:csl_purified_uniform} is at least as tight as that
explicit estimate. Note that ~\cite[Eq.~(24)]{Gour2025b} follows from Corollary~1 of that paper by fixing the reference state, whereas the latter allows further optimization and is not directly comparable to our bound.
More generally, for every $\p\in\prob(n)$,
\be
1
=
\left(\sum_{x=1}^n p_x\right)^2
\leq
n\sum_{x=1}^n p_x^2
=
n\|\p\|^2,
\ee
so that $\|\p\|^2\geq1/n$, with equality for the uniform
distribution. Thus, among probability distributions on a fixed
number of positions, the uniform distribution gives the strongest
bound obtained from~\eqref{eq:csl_purified_measured}.

\bigskip

As in the decoupling setting, the direct purified-distance estimate avoids the square-root loss introduced by passing through trace distance. Indeed, with $x:=\|\p\|^2\mu_\M$, the direct bound~\eqref{eq:csl_purified_measured} gives $P^2\leq f(x)$, whereas applying the trace-distance estimate~\eqref{eq:csl_trace_unsmoothed} and then using \(P^2(\rho,\sigma)\leq\|\rho-\sigma\|_1\) yields only \(P^2\leq\sqrt{x}\). If $x_n=\exp[-nE+o(n)]$ with $E>0$, then the direct upper bound $f(x_n)=x_n/(1+x_n)$ decays as $\exp[-nE+o(n)]$, while the indirect upper bound $\sqrt{x_n}$ decays as $\exp[-nE/2+o(n)]$.

\bigskip\noindent\textbf{Acknowledgments.} This research was supported by the Israel Science Foundation under Grant No. 1192/24.

\smallskip\noindent\textbf{Use of AI.} The quadratic identities of Theorems \ref{thmchi2} and \ref{csl} were established two years ago. At that stage, the
authors used AI only for editorial assistance and discussion. More recently, the authors used GPT-6 Astra via Codex
for substantial assistance in exploring and refining applications of the main results, namely Corollaries \ref{cor:renyi-transfer}, \ref{cor:factorized-renyi-decoupling}, and \ref{cor:renyi-convex},
as well as in preparing the manuscript and organizing references. The sandwiched R\'enyi results of Theorem~\ref{th:review-split} and Proposition~\ref{prop:review-replacer} also arose from discussions with AI. The authors independently verified the mathematical
arguments and references and take responsibility for all claims and the final manuscript.

	\bibliography{QRT}
	
	\begin{appendix}
\renewcommand{\thesubsection}{\thesection.\arabic{subsection}}

\section{Data Processing for Quadratic \bchiheading-Divergences with Hermitian Inputs}\label{App1}

In this appendix, we show that the data-processing inequality (DPI) for quadratic quantum $\bchi$-divergences extends to arbitrary Hermitian inputs, and not only to density operators. The argument follows directly from~\cite{TKR+2010}, after identifying
our generator~\eqref{generator} with the superoperator used there.

Let $\sigma\in\posd(A)$, and let $L_\sigma$ and $R_\sigma$ denote left and right multiplication by $\sigma$,
\be\label{eq:A:LRdef}
L_\sigma(X)\eqdef\sigma X\;,\qquad R_\sigma(X)\eqdef X\sigma\;,\qquad X\in\mL(A)\;.
\ee
These two superoperators commute, and in the eigen-basis $\sigma=\sum_xq_x|x\rl x|$ they act diagonally on the operator basis $\{|x\rl y|\}$:
\be\label{eq:A:LR}
L_\sigma\big(|x\rl y|\big)=q_x\,|x\rl y|\;,\qquad R_\sigma\big(|x\rl y|\big)=q_y\,|x\rl y|\;.
\ee
Consequently, any function of $L_\sigma$ and $R_\sigma$ is diagonal in the same basis. Given
$g$ as in Section~\ref{sec:bchi}, define
\be\label{eq:A:Omega}
\Omega_\sigma^g\eqdef L_\sigma^{-1}\,g\big(L_\sigma^{-1}R_\sigma\big)\;,
\ee
so that using~\eqref{eq:A:LR}
\be\label{eq:A:Omegadiag}
\Omega_\sigma^g\big(|x\rl y|\big)=\frac{1}{q_x}\,g\!\left(\frac{q_y}{q_x}\right)|x\rl y|\;.
\ee
The following lemma shows that the definition~\eqref{newdefq2} of $\Q_2$ through the generator $\Gamma^\sigma$ agrees with the superoperator expression used in~\cite{TKR+2010}.

\bmyl\label{lem:A:rep}
Let $\rho\in\herm(A)$ and let $\sigma\in\posd(A)$. Then
\be\label{eq:A:rep}
\Q_2(\rho\|\sigma)=\tr\big[(\rho\otimes\rho)\,\Gamma^\sigma\big]=\tr\big[\rho\,\Omega_\sigma^g(\rho)\big]\;.
\ee
\emyl
\begin{proof}
Let $\rho=\sum_{x,y}\rho_{xy}|x\rl y|$ in the eigenbasis of $\sigma$, where
$\rho_{xy}\eqdef\langle x|\rho|y\rangle$. By Definition~\eqref{newdefq2}, $\Q_2(\rho\|\sigma)=\tr[(\rho\otimes\rho)\Gamma^\sigma]$. The
trace factorizes over the two tensor factors,
\be\label{eq:A:onepair}
\tr\Big[(\rho\otimes\rho)\big(|x\rl y|\otimes|y\rl x|\big)\Big]
=\tr\big[\rho\,|x\rl y|\big]\,\tr\big[\rho\,|y\rl x|\big]=\rho_{yx}\,\rho_{xy}\;,
\ee
so summing against the coefficients of~\eqref{generator} gives
\be\label{eq:A:gen}
\Q_2(\rho\|\sigma)=\sum_{x,y}\frac{1}{q_x}\,g\!\left(\frac{q_y}{q_x}\right)\rho_{xy}\rho_{yx}\;.
\ee
On the other hand $\Omega^g_\sigma$ is linear and each $|x\rl y|$ is one of its eigenvectors
by~\eqref{eq:A:Omegadiag}, so
$\Omega^g_\sigma(\rho)=\sum_{x,y}\frac{1}{q_x}g\big(\frac{q_y}{q_x}\big)\rho_{xy}|x\rl y|$; taking the
trace against $\rho$ gives the right-hand side of~\eqref{eq:A:gen}. This proves Lemma~\ref{lem:A:rep}.
\end{proof}

In~\cite{TKR+2010} the quadratic form is built from a function $k : (0,\infty)\to(0,\infty)$ belonging to the class $\mK$ of~\cite[Eq.~(8)]{TKR+2010}, through
\be\label{eq:A:TKRform}
\Omega_\sigma^k\eqdef R_\sigma^{-1}\,k\big(L_\sigma R_\sigma^{-1}\big)\;,
\qquad
M_\sigma^k(X,Y)\eqdef\big\langle X,\Omega_\sigma^k(Y)\big\rangle=\tr\big[X^*\,\Omega_\sigma^k(Y)\big]\;.
\ee
Take $k\eqdef g$. The two superoperators then coincide. Indeed, by~\eqref{eq:A:LR} the operator $L_\sigma R_\sigma^{-1}$ acts on $|x\rl y|$ by the factor $q_x/q_y$, so
\be
\Omega^k_\sigma\big(|x\rl y|\big)=\frac{1}{q_y}\,g\!\left(\frac{q_x}{q_y}\right)|x\rl y|\;,
\ee
and applying the symmetry $g(r^{-1})=r\,g(r)$ with $r=q_y/q_x$,
\be\label{eq:A:same}
\frac{1}{q_y}\,g\!\left(\frac{q_x}{q_y}\right)
=\frac{1}{q_y}\cdot\frac{q_y}{q_x}\,g\!\left(\frac{q_y}{q_x}\right)
=\frac{1}{q_x}\,g\!\left(\frac{q_y}{q_x}\right)\;,
\ee
which is~\eqref{eq:A:Omegadiag}. Hence $\Omega^g_\sigma=\Omega^k_\sigma$, and Lemma~\ref{lem:A:rep} gives
\be\label{eq:A:MQ}
M^k_\sigma(\rho,\rho)=\Q_2(\rho\|\sigma)\qquad\text{for every }\rho\in\herm(A)\;.
\ee

\subsection{Data processing}\label{sec:dpi}

Theorem~4 of~\cite{TKR+2010} states that for every $\mE\in\cptp(A\to B)$, every $\sigma>0$, every $k\in\mK$ and every $X\in\mL(A)$,
\be\label{eq:A:TKRDPI}
M_\sigma^k(X,X)\;\geq\;M_{\mE(\sigma)}^k\big(\mE(X),\mE(X)\big)\;.
\ee
As emphasized in its proof (see Appendix~B of~\cite{TKR+2010}), \eqref{eq:A:TKRDPI} holds for an arbitrary matrix $X$, and not only for positive operators or for tangent vectors to the state space. This is the only point at which the extension beyond density operators is used.
\bmyl\label{lem:A:dpi}
Let $g$ be admissible, let $\rho\in\herm(A)$, $\sigma\in\posd(A)$, and let $\mathcal{E}\in\mathrm{CPTP}(A\to B)$. Then
\begin{equation}\label{LBL:A13}
  \Q_2(\rho\|\sigma)\geqslant \Q_2\big(\mathcal{E}(\rho)\big\|\mathcal{E}(\sigma)\big)
  \qquad\text{and}\qquad
  \bchi(\rho\|\sigma)\geqslant \bchi\big(\mathcal{E}(\rho)\big\|\mathcal{E}(\sigma)\big).
\end{equation}
\emyl
\begin{proof}
We set $X = \rho$ in~\eqref{eq:A:TKRDPI}, which is permissible as $\rho \in \herm(A)$. Although $\mathcal{E}(\sigma)$ need not be strictly positive, the strict positivity assumption $\sigma > 0$ ensures that there exists $c > 0$ such that $-c\sigma \leq \rho \leq c\sigma$. By positivity of $\mE$ this implies the support inclusion
\be\label{eq:A:supp_inclusion}
\mathrm{supp}\big(\mathcal{E}(\rho)\big) \;\subseteq\; \mathrm{supp}\big(\mathcal{E}(\sigma)\big) \;\eqdef\; B' \;\subseteq\; B\;.
\ee
Let $\Pi$ be the orthogonal projector onto $B'$. The compressed operator $\mathcal{E}(\sigma)|_{B'} \eqdef \Pi \mathcal{E}(\sigma) \Pi$ is strictly positive ($\mathcal{E}(\sigma)|_{B'} > 0$). Consequently, equation~\eqref{eq:A:MQ} applies to operators on $B'$, establishing the first inequality. For the second inequality, since $\mathcal{E}$ is trace-preserving, $\mathrm{Tr}[\mathcal{E}(\rho)]=\mathrm{Tr}[\rho]$ and $\mathrm{Tr}[\mathcal{E}(\sigma)]=\mathrm{Tr}[\sigma]$; the two additive terms in the definition~\eqref{newdefq2} of $\bchi$ are therefore invariant under $\mathcal{E}$, and the claim follows directly from the first inequality.
\end{proof}

The restriction $\sigma>0$ is inessential. If $\sigma$ is only positive semidefinite and
$\rho\ll\sigma$, one restricts to $\supp(\sigma)$ as described in Appendix~\ref{appendix:positivity}; and if $\rho\not\ll\sigma$ then $\Q_2(\rho\|\sigma)=+\infty$.

\subsection{The measured quadratic form and quantum Fisher information}\label{App1:min}

On states, the identification with the Bures quadratic divergence and the optimal projective measurement are due to Temme and Verstraete~\cite[Lemma~5]{TV2015}. Regula and Tomamichel~\cite[Eqs.~(33)--(35)]{RegulaTomamichel2026} give the Hermitian formula with its singular-reference convention. We include the derivation to distinguish this measured extension from the support-restricted quantity in \eqref{newdefq2}.

For $\rho\in\herm(A)$ and $\sigma\in\pos(A)$, define the measured
quadratic quantity by
\be\label{eq:A:mindef}
\QMsup(\rho\|\sigma)\eqdef\sup_{\mathcal{E}}\;\Q_2\big(\mathcal{E}(\rho)\big\|\mathcal{E}(\sigma)\big)\;,
\qquad
\bchimin(\rho\|\sigma)\eqdef\QMsup(\rho\|\sigma)-2\mathrm{Tr}[\rho]+\mathrm{Tr}[\sigma]\;,
\ee
where the supremum is taken over all POVM channels $\mathcal{E}\in\mathrm{CPTP}(A\to X)$ with a classical output system $X$. Since the outputs
commute, the quadratic quantity on the
right-hand side is independent of the choice
of the weight function $g$, as verified
in~\eqref{eq:A:classred}. 

The measured quantity $\QMsup$ satisfies the data-processing inequality for arbitrary Hermitian first arguments and positive semidefinite reference operators, including singular ones. Indeed, every POVM on the output of a CPTP map can be pulled back to a POVM on the input via the adjoint map.

\bmyl\label{lem:A:min}
Let $\rho\in\herm(A)$ and let $\sigma=\sum_x q_x |x\rangle\langle x|\in\posd(A)$.
\begin{enumerate}
    \item For every admissible \eqref{eq:admissible} function $g$,
    \be\label{eq:A:min-i}
    \QMsup(\rho\|\sigma)\;\leq\;\Q_2(\rho\|\sigma)\;,
    \ee
    where the right-hand side is the quadratic quantity associated with $g$ in~\eqref{newdefq2}.
    \item Equality holds for
$g_{M}(r)=2/(1+r)$. In this case,
    \be\label{eq:A:closed}
    \QMsup(\rho\|\sigma)=\QMg(\rho\|\sigma)=2\sum_{x,y}\frac{\big|\langle x|\rho|y\rangle\big|^2}{q_x+q_y}
    =\mathrm{Tr}\big[\rho\,\omega\big]\;,
    \ee
    where $\omega\in\herm(A)$ has matrix elements
    \be\label{eq:A:omdef}
    \langle x|\omega|y\rangle\eqdef\frac{2\,\langle x|\rho|y\rangle}{q_x+q_y}\;,
    \ee
    or equivalently, $\omega$ is the unique solution of the Sylvester equation
    \be\label{eq:A:sylv}
    \sigma\,\omega+\omega\,\sigma=2\rho\;.
    \ee
\end{enumerate}
\emyl

\begin{proof}
Let $\mathcal{E}$ be a POVM channel with elements $\{\Lambda_x\}_x$, and set
\begin{equation}\label{LBL:outcome-stats}
  p_x:=\operatorname{Tr}[\rho\Lambda_x]\in\mathbb{R},
  \qquad
  q'_x:=\operatorname{Tr}[\sigma\Lambda_x].
\end{equation}
These are outcome statistics and not probability distributions: $p_x$ may be
negative, since $\rho$ is only Hermitian, and
$\sum_x p_x=\operatorname{Tr}[\rho]$,
$\sum_x q'_x=\operatorname{Tr}[\sigma]$, neither of which equals $1$ in general.
Indices with $\Lambda_x=0$ yield $p_x=q'_x=0$ and are discarded; for all
remaining indices $q'_x>0$, since $\Lambda_x\geqslant 0$, $\Lambda_x\neq 0$ and
$\sigma>0$. Because the output operators on the classical system $X$ are diagonal, the off-diagonal
operator terms vanish, and $g(1)=1$ reduces the weights $q'^{-1}_x g(1)$ to
$q'^{-1}_x$. Hence,
\be\label{eq:A:classred}
\Q_2\big(\mathcal{E}(\rho)\big\|\mathcal{E}(\sigma)\big)=\sum_x\frac{p_x^2}{q'_x}\;,
\ee
an expression independent of $g$.\\

\emph{Proof of (i).} By Lemma~\ref{lem:A:dpi},
$\Q_2\big(\mathcal{E}(\rho)\big\|\mathcal{E}(\sigma)\big)\leqslant \Q_2(\rho\|\sigma)$
for every POVM channel $\mathcal{E}$. Taking the supremum over all POVM channels $\mathcal{E}$ yields \eqref{eq:A:min-i}.\\

\emph{Proof of (ii).} The weight function $g_M(r)=\frac{2}{1+r}$ is admissible:
$-g$ is operator monotone since $r\mapsto-(1+r)^{-1}$ is, $g(1)=1$, and
$g(r^{-1})=\frac{2r}{1+r}=r\,g(r)$. Substituting the eigenvalue ratios $q_y/q_x$ into $g_M$
yields
\be\label{eq:A:w-eval}
\frac{1}{q_x}\,g\!\left(\frac{q_y}{q_x}\right) = \frac{1}{q_x}\cdot\frac{2}{1 + \frac{q_y}{q_x}} = \frac{2}{q_x + q_y}\;.
\ee
Substituting \eqref{eq:A:w-eval} into \eqref{eq:A:Omegadiag} and applying the result to
$\rho=\sum_{x,y}\langle x|\rho|y\rangle\,|x\rangle\langle y|$ gives
\begin{equation}\label{eq:Omega}
  \Omega^{g_M}_{\sigma}(\rho)
  =\sum_{x,y}\frac{2\,\langle x|\rho|y\rangle}{q_x+q_y}\,|x\rangle\langle y|
  =\omega,
\end{equation}
with $\omega$ as in \eqref{eq:A:omdef}. The operator $\omega$ is Hermitian, since
$q_x+q_y\in\mathbb{R}$ and
$\overline{\langle x|\rho|y\rangle}=\langle y|\rho|x\rangle$. By
Lemma~\ref{lem:A:rep} and \eqref{eq:Omega}, expanding in the eigenbasis
of $\sigma$ gives the component form \eqref{eq:A:closed}:
\begin{equation}\label{eq:Q_and_Omega}
  \QMg(\rho\|\sigma)
  =\operatorname{Tr}\!\big[\rho\,\Omega^{g_M}_{\sigma}(\rho)\big]
  =\operatorname{Tr}[\rho\,\omega]
  =\sum_{x,y}\langle x|\rho|y\rangle\langle y|\omega|x\rangle
  =2\sum_{x,y}\frac{\big|\langle x|\rho|y\rangle\big|^{2}}{q_x+q_y}.
\end{equation}

To verify that $\omega$ uniquely satisfies the Sylvester equation~\eqref{eq:A:sylv}, we project $\sigma\omega + \omega\sigma$ onto the eigenbasis $\{|x\rangle\}$:
\be\label{eq:A:sylv-proj}
\langle x | (\sigma\omega + \omega\sigma) | y \rangle = \langle x|\sigma\omega|y\rangle + \langle x|\omega\sigma|y\rangle = (q_x + q_y)\langle x|\omega|y\rangle = (q_x + q_y)\!\left( \frac{2\,\langle x|\rho|y\rangle}{q_x+q_y} \right) = 2\,\langle x|\rho|y\rangle\;.
\ee
Because $\sigma > 0$, all eigenvalues satisfy $q_x > 0$, implying $q_x + q_y > 0$ for all $x,y$. Hence, $(q_x + q_y)\langle x|\omega|y\rangle = 2\langle x|\rho|y\rangle$ has a unique matrix solution, establishing that $\omega$ is the unique solution to $\sigma\omega + \omega\sigma = 2\rho$.

To complete the proof of (ii), it remains to exhibit an optimal
POVM channel attaining $\tr[\rho\omega]$.
Let $\omega=\sum_x\lambda_x\Pi_x$ be the spectral decomposition
of $\omega$, and let $\mathcal E_\star$ be the projective
measurement $\{\Pi_x\}_x$.
Taking the trace of the Sylvester equation
$\sigma\omega+\omega\sigma=2\rho$ against $\Pi_x$ gives
\be
\tr[\rho\Pi_x]=\lambda_x\tr[\sigma\Pi_x].
\ee
Consequently,
\ba\label{eq:A:attain}
\Q_2\big(\mathcal E_\star(\rho)\big\|
\mathcal E_\star(\sigma)\big)
&=\sum_x\frac{\tr[\rho\Pi_x]^2}{\tr[\sigma\Pi_x]}\\
&=\sum_x\lambda_x^2\tr[\sigma\Pi_x]\\
&=\tr[\sigma\omega^2]=\tr[\rho\omega],
\ea
where the last equality follows from the Sylvester equation
and cyclicity of the trace.
Thus $\QMsup(\rho\|\sigma)\geq\tr[\rho\omega]$, which,
combined with the upper bound (i), completes the proof of (ii).
\end{proof}

We next extend the spectral representation to singular
reference operators. Let $Y\in\herm(A)$ and
$\sigma\in\operatorname{Pos}(A)$, and consider
$\sigma+\delta I_A$ for $\delta>0$.
For every POVM $\mathcal M=\{\Lambda_x\}_x$, we have
\be
\Q_2\bigl(\mathcal M(Y)\|
              \mathcal M(\sigma+\delta I_A)\bigr)
=
\sum_x
\frac{\bigl(\operatorname{Tr}[Y\Lambda_x]\bigr)^2}
{\operatorname{Tr}[\sigma\Lambda_x]
 +\delta\operatorname{Tr}[\Lambda_x]}.
\ee
The expression is nonnegative and increases monotonically
as $\delta\downarrow0$ to the corresponding classical
quadratic quantity for the reference $\sigma$, allowing
the value $+\infty$. Taking the supremum over POVMs
commutes with this monotone limit. Consequently,
\be
\begin{aligned}
\QMsup(Y\|\sigma)
&=\lim_{\delta\downarrow0}
  \QMsup(Y\|\sigma+\delta I_A)\\
&=\lim_{\delta\downarrow0}
  \QMg(Y\|\sigma+\delta I_A),
\end{aligned}
\ee
where the second equality follows from Lemma~\ref{lem:A:min},
since $\sigma+\delta I_A>0$.

Writing $\sigma=\sum_i q_i|i\rangle\langle i|$
and using~\eqref{eq:A:closed}, we obtain
\be\label{eq:QM:spectral}
\QMsup(Y\|\sigma)
=
\begin{cases}
\displaystyle
2\sum_{q_i+q_j>0}
\frac{|\langle i|Y|j\rangle|^2}{q_i+q_j},
&
\Pi_{\ker(\sigma)}Y\Pi_{\ker(\sigma)}=0,
\\
+\infty,&\text{otherwise}.
\end{cases}
\ee
This is the squared Bures seminorm, in agreement
with~\cite[Eqs.~(33)--(35)]{RegulaTomamichel2026}.

The distinction between
$\QMsup$ and
$\QMg$ becomes relevant when
$\sigma$ is singular and the first argument
is Hermitian. If $\rho\ll\sigma$, however, the two quantities
still coincide. Indeed, both $\rho$ and $\sigma$
can be restricted to $\supp(\sigma)$,
where the reference operator is strictly positive.
Every POVM on the original space induces a POVM
on this support with the same measurement
statistics, and conversely every POVM on the
support can be extended to the original space.
Lemma~\ref{lem:A:min} therefore gives
\be
\QMsup(\rho\|\sigma)
=
\QMg(\rho\|\sigma)
\qquad\text{whenever }\rho\ll\sigma.
\ee

For general Hermitian $\rho$ and singular $\sigma$,
the domains may differ. The measured quantity
$\QMsup$ is finite if and only if
\be
\Pi_{\ker(\sigma)}\rho\Pi_{\ker(\sigma)}=0,
\ee
(see~\cite[Equations (34), (35)]{RegulaTomamichel2026}), whereas the support-restricted quantity
$\QMg$ is finite only when
$\rho\ll\sigma$. Note that in case $\rho \in \pos(A)$, in particular, when $\rho$ is a quantum state, the two conditions are equivalent.

For example, take
\be
\sigma=
\begin{pmatrix}
1&0\\
0&0
\end{pmatrix},
\qquad
\rho=
\begin{pmatrix}
0&1\\
1&0
\end{pmatrix}.
\ee
Then $\rho\not\ll\sigma$, so the definition
in~\eqref{newdefq2} gives
\be
\QMg(\rho\|\sigma)=+\infty.
\ee
On the other hand, the Bures representation
of the measured quantity gives
\be
\QMsup(\rho\|\sigma)
=
2\sum_{\substack{i,j\\q_i+q_j>0}}
\frac{|\langle i|\rho|j\rangle|^2}{q_i+q_j}
=4.
\ee
Thus the two extensions need not coincide
for Hermitian inputs and singular references.

The Sylvester equation~\eqref{eq:A:sylv} defines the symmetric logarithmic derivative (SLD) operator. Lemma~\ref{lem:A:min}(ii) thus explicitly identifies $\QMg$ with the quantum Fisher information. Specifically, let $\{\sigma_\theta\}$ be a differentiable parametric family of states with $\sigma_0=\sigma>0$, and define the tangent vector $\dot\sigma\eqdef\partial_\theta\sigma_\theta\big|_{\theta=0}$. The SLD operator $L$ at $\theta=0$ is defined by $\sigma L + L \sigma = 2\dot\sigma$, and its corresponding quantum Fisher information is $F_Q(\sigma;\dot\sigma) = \mathrm{Tr}[\dot\sigma\,L]$~\cite{BC1994,PG2011}. Comparing this with~\eqref{eq:A:sylv} identifies $L$ directly with $\omega$ evaluated at $\rho=\dot\sigma$, yielding
\be\label{eq:A:fisher}
\QMsup(\dot\sigma\|\sigma) = \QMg(\dot\sigma\|\sigma) = \mathrm{Tr}\big[\dot\sigma\,L\big] = F_Q(\sigma;\dot\sigma)\;.
\ee
Applying data processing to the tangent $\dot\sigma$ and reference $\sigma$ gives $\QMsup(\mE(\dot\sigma)\|\mE(\sigma))\leq\QMsup(\dot\sigma\|\sigma)$ for every channel $\mE$. By~\eqref{eq:A:fisher}, this is the monotonicity of the SLD Fisher information under $\mE$, with the output family restricted to $\supp\mE(\sigma)$ as in~\eqref{eq:A:supp_inclusion}.

\section{Proof of Theorem~\ref{thmchi2}}\label{appendix:thm1}
		
		\noindent\textbf{Theorem 1.\;}{\it Let $\bchi$ and $\Q_2$ be as in~\eqref{newdefq2},
			$\rho\in\herm(RA)$, $|A| > 1$, $\omega\in\pos(RB)$, $\mE\in\herm(A\to B)$, and set $\tau_{AB}\eqdef\mE_{\tA\to B}\big(\Phi_{A\tA}\big)$. Moreover, set 
			\be
			\kappa_1\eqdef \bchi\left(\rho_{RA}\otimes\tau_{\tA B}\|\omega_{RB}\otimes\u_{A\tA}\right)-\bchi\left(\rho_{RA}\otimes\tau_{B}\|\omega_{RB}\otimes\u_{A}\right)
			\ee
			and
			\be
			\kappa_2\eqdef \bchi\left(\rho_{R}\otimes\tau_{A B}\|\omega_{RB}\otimes\u_{A}\right)-\bchi\left(\rho_{R}\otimes\tau_{B}\|\omega_{RB}\right)\;.
			\ee
            If \be\label{eq:proof_thmchi2_supports} \rho_{RA} \otimes \tau_{\tA B} \ll \omega_{RB} \otimes \u_{A\tA},
    \ee then
			\be\label{chi21}
			\int_{\mfu(A)} dU\;\bchi\left(\mE_{A\to B}(U_{\!A}\rho_{RA}U_{\!A}^*)\big\|\omega_{RB}\right)-\bchi(\rho_{R}\otimes\tau_B\|\omega_{RB})
			=\frac{
				\kappa_1-\kappa_2}{|A|^2-1}\;.
			\ee
			Moreover, relation~\eqref{chi21} still holds  if we replace everywhere $\bchi$ with $\Q_2$.
		}
		
		\begin{proof}
            Note that Condition \eqref{eq:proof_thmchi2_supports} is necessary for $\kappa_1$ to be finite and well-defined. Moreover, in this proof we assume that $\omega_{RB} > 0$. In this case every $\bchi$ in~\eqref{chi21} is finite. The transition to arbitrary positive semidefinite $\omega_{RB}$ is discussed in detail in Appendix~\ref{appendix:positivity_thm1}.
            
			We first prove the $\Q_2$-version; the $\bchi$-version then follows from the relation $\bchi(\rho\|\sigma)=\Q_2(\rho\|\sigma)-2\tr[\rho]+\tr[\sigma]$ \eqref{newdefq2} at the final steps of the proof.
			\begin{itemize}
				\item[\textbf{Step 1:}] Let
				\ba \label{eq:star}
				\star&\eqdef\int_{\mfu(A)} dU\;\Q_2\left(\mE_{A\to B}\left(U_A\rho_{RA}U_A^*\right)\big\|\omega_{RB}\right).
				\ea
				Using the definition~\eqref{newdefq2} of $\Q_2$, we obtain
				\ba
				\star&=\int_{\mfu(A)} dU\;\tr\left[\Big(\mE_{A\to B}(U_A\rho_{RA}U_A^*)\otimes \mE_{\tA\to \tB}\left(U_{\tA}\rho_{\tR\tA}U_{\tA}^*\right)\Big)\Gamma^{\omega}_{\!\!RB\tR\tB}\right].
				\ea
				Applying the dual identity $\tr[\mathcal{E}(X)Y]=\tr[X\,\mathcal{E}^*(Y)]$, we obtain
				\ba\label{eq:star_change}
				\star&=\int_{\mfu(A)} dU\;\tr\left[\left(U_A\rho_{RA}U_A^*\otimes U_{\tA}\rho_{\tR\tA}U_{\tA}^*\right)\xi_{R\tR A\tA}\right],
				\ea
				where
				\be
				\xi_{R\tR A\tA}\eqdef\left(\mE^*_{B\to A}\otimes\mE^*_{\tB\to\tA}\right)\left(\Gamma^{\omega}_{\!\!RB\tR\tB}\right).
				\ee
				Hence, 
				\ba\label{eq:star_cyclic}
				\star&=\int_{\mfu(A)} dU\;\tr\left[\left(U_A\otimes U_{\tA}\right)\left(\rho_{RA}\otimes\rho_{\tR\tA}\right)\left(U_A\otimes U_{\tA}\right)^*\xi_{R\tR A\tA}\right]\\
				&=\int_{\mfu(A)} dU\;\tr\left[\left(\rho_{RA}\otimes\rho_{\tR\tA}\right)\left(U_A\otimes U_{\tA}\right)^*\xi_{R\tR A\tA}\left(U_A\otimes U_{\tA}\right)\right],
				\ea
				where we applied the cyclicity of the trace.
				
				\item[\textbf{Step 2:}] We apply the Haar twirling formula. For every matrix $X\in\mL(A\tA)$ with $m\eqdef|A|$, the twirling channel $\mathcal{G}$ is defined as
				\ba\label{twirling010}
				\mG(X)\eqdef&\int_{\mfu(A)}dU\;(U\otimes U)^*(X)(U\otimes U)=\frac{m\tr[X]-\tr\left[XF_{\!\!A\tA}\right]}{m(m^2-1)}I_{\!A\tA}+\frac{m\tr\left[X F_{\!\!A\tA}\right]-\tr[X]}{m(m^2-1)}F_{\!A\tA},
				\ea
				where $F_{A\tilde{A}}$ is the swap operator on $A \otimes \tilde{A}$ and the integral is taken over the Haar measure on $\mfu(A)$; see \cite[Equation (3.247)]{Gour2025}. Using~\eqref{twirling010}, we obtain
				\be\label{eq:star2}
				\star=\tr\left[\left(\rho_{RA}\otimes \rho_{\tR\tA}\right)\mG_{A\tA\to A\tA}\left(\xi_{R\tR A\tA}\right)\right].
				\ee
   
    \item[\textbf{Step 3:}] 
    Substituting the explicit form of $\mG$ from Eq.~\eqref{twirling010} into Eq.~\eqref{eq:star2} produces four terms:
				\ba\label{eq:star2->4G_i}
				\star=\frac1{m^2-1}\Big(\tr\left[\left(\rho_{RA}\otimes \rho_{\tR\tA}\right)\mG_1\left(\xi_{R\tR A\tA}\right)\right] 
                &- \frac1m\tr\left[\left(\rho_{RA}\otimes \rho_{\tR\tA}\right)\mG_2\left(\xi_{R\tR A\tA}\right)\right]\\
				+\tr\left[\left(\rho_{RA}\otimes \rho_{\tR\tA}\right)\mG_3\left(\xi_{R\tR A\tA}\right)\right] 
                &- \frac1m\tr\left[\left(\rho_{RA}\otimes \rho_{\tR\tA}\right)\mG_4\left(\xi_{R\tR A\tA}\right)\right]\Big).
				\ea
                We define each $\mG_i$ and evaluate each term below. In the computations, we frequently utilize the standard partial trace identity \be\label{eq:partial_trace_property}
    \tr\left[X_{AB}(Z_A \otimes I_B)\right]= \tr\left[\tr_{B}\left[X_{AB}\right]Z_A\right]
    \ee
    for any $X\in\mL(AB), Z \in \mL(A)$.
    \ben
		\item[\textbf{First term.}]
    Let $\mG_1(X_{A\tA}) \coloneqq \tr[X_{A\tA}] I_{A\tA}$. Then one can verify that
            \be
                \mG_1\left(\xi_{R\tR A\tA}\right) \coloneqq \left(\id_{R\tR}\otimes\mG_1\right)\left(\xi_{R\tR A\tA}\right) = \tr_{A\tA}\left[\xi_{R\tR A\tA}\right] \otimes I_{A\tA}=\xi_{R\tR} \otimes I_{A\tA}.
            \ee
    Therefore
                \ba\label{eq:in_first_term}
                \tr\left[\left(\rho_{RA}\otimes \rho_{\tR\tA}\right)\mG_1\left(\xi_{R\tR A\tA}\right)\right] &= \tr\left[\left(\rho_{RA}\otimes \rho_{\tR\tA}\right)\left(\xi_{R\tR} \otimes I_{A\tA} \right)\right]\\
                \eqref{eq:partial_trace_property}\to &= \tr\big[\tr_{A\tA}\left[\rho_{RA}\otimes \rho_{\tR\tA}\right] \xi_{R\tR} \big]=\tr[(\rho_R\otimes\rho_{\tR})\xi_{R\tR}].
                \ea
    Using \eqref{eq:partial_trace_property}, the definition of $\xi_{R\tR A\tA}$, the adjoint identity and the identity $\mE(I_A) = m\tau_B$, we obtain \ba\label{eq:first_term}
    \tr[(\rho_R\otimes\rho_{\tR})\xi_{R\tR}]&=\tr[(\rho_R\otimes\rho_{\tR}\otimes I_{A\tA})\xi_{R\tR A\tA}]\\
				&=\tr\left[(\rho_R\otimes\rho_{\tR}\otimes I_{A\tA})\left(\mE_{B\to A}^*\otimes\mE_{\tB\to \tA}^*\right)\Gamma^{\omega}_{\!\!RB\tR\tB}\right]\\
				&=\tr\left[\left(\rho_R\otimes\rho_{\tR}\otimes \mE_{A\to B}(I_{A})\otimes \mE_{\tA\to\tB}(I_{\tA})\right)\Gamma^{\omega}_{\!\!R\tR B\tB}\right]\\
				&=m^2\tr\left[\left(\rho_{R}\otimes\tau_B\otimes \rho_{\tR}\otimes\tau_{\tB}\right)\Gamma^{\omega}_{\!\!RB\tR\tB}\right]\\
                \eqref{newdefq2}\to&=m^2\Q_2(\rho_{R}\otimes\tau_B\|\omega_{RB}).
				\ea
        \item[\textbf{Second term.}] Let $\mG_2(X_{A\tA}) \coloneqq \tr[X_{A\tA} F_{A\tA}] I_{A\tA}$. Then one can verify that
            \be\label{eq:G2}
                \mG_2\left(\xi_{R\tR A\tA}\right) \coloneqq \left(\id_{R\tR}\otimes\mG_2\right)\left(\xi_{R\tR A\tA}\right) = \underbrace{\tr_{A\tA}\left[\xi_{R\tR A\tA}(I_{R\tR} \otimes F_{A\tA})\right]}_{\coloneqq \eta_{R\tR}} \otimes I_{A\tA}=\eta_{R\tR} \otimes I_{A\tA}.
            \ee
    Analogously to \eqref{eq:in_first_term} we obtain
                \ba
                \tr\left[\left(\rho_{RA}\otimes \rho_{\tR\tA}\right)\mG_2\left(\xi_{R\tR A\tA}\right)\right] &=\tr[(\rho_R\otimes\rho_{\tR})\eta_{R\tR}]\\
                &=\tr\big[(\rho_R\otimes\rho_{\tR})\tr_{A\tA}\left[\xi_{R\tR A\tA}(I_{R\tR} \otimes F_{A\tA})\right]\big]\\
                \eqref{eq:partial_trace_property}\to &= \tr\left[(\rho_R\otimes\rho_{\tR}\otimes I_{A\tA})\xi_{R\tR A\tA}(I_{R\tR}\otimes F_{A\tA})\right]\\
                \text{trace cyclicity }\to &= \tr\left[(\rho_R\otimes\rho_{\tR}\otimes F_{A\tA})\xi_{R\tR A\tA}\right].
                \ea
    Recall that $m\tau_{AB}$ is the Choi matrix of $\mE_{A\to B}$, so that the joint action of the two channel copies on the swap operator is
				\ba\label{zetabb}
			\zeta_{B\tB}&\eqdef\left(\mE_{A\to B}\otimes\mE_{\tA\to\tB}\right)(F_{A\tA})\\
	        &=m^2\tr_{A\tA}\left[(\tau_{AB}\otimes \tau_{\tA\tB})(F_{A\tA}\otimes I_{B\tB})\right].
				\ea
				Substituting $\xi_{R\tR A\tA}$ and using the adjoint channel identity, we obtain
				\ba\label{eq:second_term}
			\tr[(\rho_R\otimes\rho_{\tR}\otimes F_{A\tA})\xi_{R\tR A\tA}]&=\tr\big[(\rho_R\otimes\rho_{\tR}\otimes \zeta_{B\tB})\Gamma^{\omega}_{\!\!RB\tR \tB}\big]\\
				\eqref{zetabb} \to &=m^2\tr\left[(\rho_R\otimes\rho_{\tR}\otimes \tau_{AB}\otimes\tau_{\tA\tB})\left(\Gamma^{\omega}_{\!\!RB\tR \tB}\otimes F_{A\tA}\right)\right]\\
				\eqref{tensor1}\to &=m^2\tr\left[(\rho_R\otimes\rho_{\tR}\otimes \tau_{AB}\otimes\tau_{\tA\tB})\Gamma^{\omega_{RB}\otimes I_A}_{\!\!(RAB)(\tR\tA\tB)}\right]\\
				\eqref{newdefq2}\to &=m^2\Q_2(\rho_R\otimes \tau_{AB}\|\omega_{RB}\otimes I_A)\\
                \eqref{eq:rsigma}\to &=m\Q_2(\rho_R\otimes \tau_{AB}\|\omega_{RB}\otimes \u_A).
				\ea
        \item[\textbf{Third term.}] Let $\mG_3(X_{A\tA}) \coloneqq \tr[X_{A\tA}F_{A\tA}] F_{A\tA}$. Then one can verify similarly to \eqref{eq:G2} that
            \be
                \mG_3\left(\xi_{R\tR A\tA}\right) \coloneqq \left(\id_{R\tR}\otimes\mG_3\right)\left(\xi_{R\tR A\tA}\right) = \eta_{R\tR} \otimes F_{A\tA},
            \ee
        where $\eta_{R\tR}$ is defined in \eqref{eq:G2}. It follows that
            \ba\label{eq:in_third_term}
                \tr\left[\left(\rho_{RA}\otimes \rho_{\tR\tA}\right)\mG_3\left(\xi_{R\tR A\tA}\right)\right] &= \tr\left[\left(\rho_{RA}\otimes \rho_{\tR\tA}\right)\left(\eta_{R\tR} \otimes F_{A\tA} \right)\right]\\
                &= \tr\left[\left(\rho_{RA}\otimes \rho_{\tR\tA}\right)\left(I_{R\tR} \otimes F_{A\tA} \right)\left(\eta_{R\tR} \otimes I_{A\tA} \right)\right]\\
                &=\tr\left[\left(\eta_{R\tR} \otimes I_{A\tA} \right)\left(\rho_{RA}\otimes \rho_{\tR\tA}\right)\left(I_{R\tR} \otimes F_{A\tA} \right)\right]\\
                \eqref{eq:partial_trace_property}\to &= \tr\left[\eta_{R\tR}\sigma_{R\tR}\right],
            \ea where
            \ba\label{srr}
            \sigma_{R\tR}\eqdef\tr_{A\tA}\left[(\rho_{RA}\otimes\rho_{\tR\tA})(I_{R\tR}\otimes F_{A\tA})\right].
			\ea
        Now, inserting the definition of $\eta_{R\tR}$ \eqref{eq:G2}, we obtain
            \ba
            \tr\left[\eta_{R\tR}\sigma_{R\tR}\right] &= \tr\big[\sigma_{R\tR}\tr_{A\tA}\left[\xi_{R\tR A\tA}(I_{R\tR}\otimes F_{A\tA})\right]\big]\\
            \eqref{eq:partial_trace_property} \to &= \tr\big[\left(\sigma_{R\tR}\otimes I_{A\tA}\right)\xi_{R\tR A\tA}\left(I_{R\tR}\otimes F_{A\tA}\right)\big]\\
            &= \tr\big[\left(\sigma_{R\tR}\otimes F_{A\tA}\right)\xi_{R\tR A\tA}\big].
            \ea
        Analogously to the first equality of \eqref{eq:second_term} we conclude:
				\be\label{2se}
				\tr[\left(\sigma_{R\tR}\otimes F_{A\tA}\right)\xi_{R\tR A\tA}]=\tr[(\sigma_{R\tR}\otimes \zeta_{B\tB})\Gamma^{\omega}_{\!\!RB\tR \tB}].
				\ee
				Since both $\sigma_{R\tR}$ and $\zeta_{B\tB}$ are defined via a partial trace over $A$ and $\tA$, we introduce an auxiliary copy of $A$, denoted $C$ (i.e., $C\cong A$), and write
				\be
				\zeta_{B\tB}=m^2\tr_{C\tC}\left[(\tau_{CB}\otimes \tau_{\tC\tB})(F_{C\tC}\otimes I_{B\tB})\right].
				\ee
				Substituting the explicit forms of $\sigma_{R\tR}$ and $\zeta_{B\tB}$ into~\eqref{2se} yields
				\ba\label{eq:third_term}
				\tr[\left(\sigma_{R\tR}\otimes F_{A\tA}\right)\xi_{R\tR A\tA}]&=m^2\tr\left[(\rho_{RA}\otimes\rho_{\tR\tA}\otimes\tau_{CB}\otimes\tau_{\tC\tB})\left(\Gamma^{\omega}_{\!\!RB\tR \tB}\otimes F_{A\tA}\otimes F_{C\tC}\right)\right]\\
				\eqref{tensor1}\to&=m^2\tr\left[(\rho_{RA}\otimes\rho_{\tR\tA}\otimes\tau_{CB}\otimes\tau_{\tC\tB})\Gamma^{\omega_{RB}\otimes I_{AC}}_{\!\!(RABC)(\tR\tA\tB\tC)}\right]\\
				\eqref{newdefq2}\to &=m^2\Q_2\left(\rho_{RA}\otimes\tau_{CB}\big\|\omega_{RB}\otimes I_{AC}\right)\\
                \eqref{eq:rsigma}\to &=\Q_2\left(\rho_{RA}\otimes\tau_{CB}\big\|\omega_{RB}\otimes \u_{AC}\right).
				\ea
        
        \item[\textbf{Fourth term.}] Let $\mG_4(X_{A\tA}) \coloneqq \tr[X_{A\tA}] F_{A\tA}$. Then one can verify that
            \be
                \mG_4\left(\xi_{R\tR A\tA}\right) \coloneqq \left(\id_{R\tR}\otimes\mG_4\right)\left(\xi_{R\tR A\tA}\right) = \xi_{R\tR} \otimes F_{A\tA}.
            \ee
        Then analogously to \eqref{eq:in_third_term} we obtain
            \be
                \tr\left[\left(\rho_{RA}\otimes \rho_{\tR\tA}\right)\mG_4\left(\xi_{R\tR A\tA}\right)\right] =\tr\left[\xi_{R\tR}\sigma_{R\tR}\right].
             \ee
            Using \eqref{eq:partial_trace_property} and the channel identity as in the first term \eqref{eq:first_term}, we obtain
				\ba\label{eq:fourth_term}
				\tr[\sigma_{R\tR}\xi_{R\tR}]&=\tr\left[\left(\sigma_{R\tR}\otimes I_{A\tA}\right)\xi_{R\tR A\tA}\right]\\
				&=m^2\tr\left[(\sigma_{R\tR}\otimes\tau_{B}\otimes\tau_{\tB})\Gamma^{\omega}_{\!\!RB\tR \tB}\right]\\
				\eqref{srr}\to&=m^2\tr\left[(\rho_{RA}\otimes\rho_{\tR\tA}\otimes\tau_{B}\otimes\tau_{\tB})\left(\Gamma^{\omega}_{\!\!RB\tR \tB}\otimes F_{A\tA}\right)\right]\\
				\eqref{tensor1}\to &=m^2\tr\left[(\rho_{RA}\otimes\rho_{\tR\tA}\otimes\tau_{B}\otimes\tau_{\tB})\Gamma^{\omega_{RB}\otimes I_A}_{\!\!(RAB)(\tR\tA\tB)}\right]\\
				\eqref{newdefq2}\to &=m^2\Q_2(\rho_{RA}\otimes \tau_{B}\|\omega_{RB}\otimes I_A)\\
                \eqref{eq:rsigma}\to &=m\Q_2(\rho_{RA}\otimes \tau_{B}\|\omega_{RB}\otimes \u_A).
				\ea
    \een
				\item[\textbf{Step 4:}] 
                Combining all four terms \eqref{eq:first_term}, \eqref{eq:second_term}, \eqref{eq:third_term}, \eqref{eq:fourth_term}, we get
				\ba\label{eq:star_all}
				\int_{\mfu(A)} dU\;\Q_2\left(\mE_{A\to B}(U_A\rho_{RA}U_A^*)\big\|\omega_{RB}\right)=&\frac1{m^2-1}\Big(m^2\Q_2(\rho_{R}\otimes\tau_B\|\omega_{RB})-\Q_2(\rho_R\otimes \tau_{AB}\|\omega_{RB}\otimes \u_A)\\
                &+\Q_2\left(\rho_{RA}\otimes\tau_{CB}\big\|\omega_{RB}\otimes \u_{AC}\right)-\Q_2(\rho_{RA}\otimes \tau_{B}\|\omega_{RB}\otimes \u_A)\Big).
				\ea
				Finally, recall that 
				\ba \label{eq:star_Q_to_chi}
				\star&=\int_{\mfu(A)} dU\;\Q_2\left(\mE_{A\to B}\left(U_A\rho_{RA}U_A^*\right)\big\|\omega_{RB}\right)\\
				&=\int_{\mfu(A)} dU\;\Big(\bchi\left(\mE_{A\to B}\left(U_A\rho_{RA}U_A^*\right)\big\|\omega_{RB}\right)+2\tr\left[\mE_{A\to B}\left(U_A\rho_{RA}U_A^*\right)\right]\Big)-\tr\left[\omega_{RB}\right]\\
				&=\int_{\mfu(A)} dU\;\bchi\left(\mE_{A\to B}\left(U_A\rho_{RA}U_A^*\right)\big\|\omega_{RB}\right)+
                2\tr[\rho]\tr[\tau] - \tr\left[\omega_{RB}\right].
				\ea
				The second equality follows from~\eqref{newdefq2}. We verify the third equality below.
                
                First of all, observe that $\tau_B = \mE_{\tA\to B} (\u_{\tA})$. Indeed, \be
                \tr_A\left[\tau_{AB}\right] = \tr_A\left[\left(\id_{A} \otimes \mE_{\tA\to B}\right)\left(\Phi_{A\tA}\right)\right] = \mE_{\tA\to B}\left(\tr_A\left[\Phi_{A\tA}\right]\right) = \mE_{\tA\to B} (\u_{\tA}).
                \ee
                
                Taking the Haar average gives
                \ba\label{eq:Haar_first_moment}
                    \int_{\mfu(A)} dU\; U_A\rho_{RA}U_A^* &= \rho_R  \otimes \u_{A};\\
                    \int_{\mfu(A)} dU\;\mE_{A\to B}\left(U_A\rho_{RA}U_A^*\right) &= \rho_R  \otimes \mE_{A\to B} (\u_{A}) = \rho_R  \otimes\tau_B;\\
                    \int_{\mfu(A)} dU\;\tr\left[\mE_{A\to B}\left(U_A\rho_{RA}U_A^*\right)\right] &= \tr\left[\rho_R \right] \tr\left[\tau_B\right] = \tr[\rho]\tr[\tau].
                    \ea
                
                Now if we translate \eqref{eq:star_all} to $\bchi$ using \eqref{eq:star_Q_to_chi} for the left-hand side and \eqref{newdefq2} for the right-hand side, we obtain
				\ba\label{eq:from_Q_to_Chi}
				\int_{\mfu(A)} dU\;\bchi\left(\mE_{A\to B}(U_A\rho_{RA}U_A^*)\big\|\omega_{RB}\right) + 2\tr[\rho]\tr[\tau] - \tr[\omega]=\frac1{m^2-1}\Big(&m^2\bchi(\rho_{R}\otimes\tau_B\|\omega_{RB})\\
                &-\bchi(\rho_R\otimes \tau_{AB}\|\omega_{RB}\otimes \u_A)\\
				-&\bchi(\rho_{RA}\otimes \tau_{B}\|\omega_{RB}\otimes \u_A)\\
				&+\bchi\left(\rho_{RA}\otimes\tau_{CB}\big\|\omega_{RB}\otimes \u_{AC}\right)\\
                &+(m^2 - 1)(2\tr[\rho]\tr[\tau] - \tr[\omega])\Big).
				\ea
				The trace terms in~\eqref{eq:from_Q_to_Chi} cancel. Subtracting $\bchi(\rho_R\otimes\tau_B\|\omega_{RB})$ from  both sides of \eqref{eq:from_Q_to_Chi}, we obtain
				\ba\label{eq:star_chi_final}
				\int_{\mfu(A)} dU\;\bchi\left(\mE_{A\to B}(U_A\rho_{RA}U_A^*)\big\|\omega_{RB}\right)- \bchi(\rho_{R}\otimes\tau_B\|\omega_{RB})& =\frac1{m^2-1}\Big[\bchi(\rho_{R}\otimes\tau_B\|\omega_{RB})\\
				&-\bchi(\rho_R\otimes \tau_{AB}\|\omega_{RB}\otimes \u_A)\\
				&-\bchi(\rho_{RA}\otimes \tau_{B}\|\omega_{RB}\otimes \u_A) \\
				&+\bchi\left(\rho_{RA}\otimes\tau_{CB}\big\|\omega_{RB}\otimes \u_{AC}\right)\Big].
				\ea
				Relabeling the auxiliary copy $C$ as $\tA$ and substituting the values of $\kappa_1$ and $\kappa_2$ into~\eqref{eq:star_chi_final}, we obtain
				\ba
				\int_{\mfu(A)} dU\;\bchi\left(\mE_{A\to B}(U_A\rho_{RA}U_A^*)\big\|\omega_{RB}\right)- \bchi(\rho_{R}\otimes\tau_B\|\omega_{RB}) =\frac{
					\kappa_1-\kappa_2}{|A|^2-1},
				\ea
				where $m=|A|$. This completes the proof.
			\end{itemize}
		\end{proof}

		\section{Special Case of Theorem~\ref{thmchi2}: \texorpdfstring
    {$\omega_{RB}=\rho_R\otimes\tau_B$}
    {omega(RB) = rho(R) tensor tau(B)}}\label{appendix:thm1_special_case}

If
    \ba\label{eq:proof_thmchi2_special_case_supports}
\rho_R\in\pos(R)&, \quad \tau_B \in \pos(B);\\
\rho_{RA} \ll \rho_R\otimes \u_{A}&, \quad
\tau_{AB} \ll \u_{A} \otimes \tau_{B},
\ea
    then
	\be\label{eq:proof_thmchi2_special_case}
	\int_{\mfu(A)} dU\;\bchi\left(\mE_{A\to B}\left(U_{\!A}\rho_{RA}U_{\!A}^*\right)\big\|\rho_R\otimes \tau_B\right)=
	\frac {\bchi\left(\tau_{AB}\|\u_A\otimes\tau_B\right)\bchi\left(\rho_{AR}\|\u_A\otimes\rho_R\right)+\Delta}{|A|^2-1},
	\ee
	where
	\be
	\Delta\eqdef \Q_2\left(\rho_{RA}\otimes\tau_{\tA B}\big\|(\rho_{R}\otimes \u_{A})\otimes(\u_{\tA}\otimes\tau_{B})\right)-\Q_2\left(\rho_{RA}\big\|\rho_{R}\otimes \u_{A}\right)\Q_2\left(\tau_{A B}\big\| \u_{A}\otimes\tau_{B}\right)\;.
	\ee
	Moreover, $\Delta=0$ if either $\Q_2$ is multiplicative under tensor products or $\tau_B$ is proportional to the identity matrix.
        
		\begin{proof}
            Note that Condition \eqref{eq:proof_thmchi2_special_case_supports} is necessary for $\Delta$ to be finite and for ~\eqref{eq:proof_thmchi2_special_case} to be well-defined. Moreover, in this proof we assume that $\rho_R, \tau_B > 0$. In this case every $\Q_2$ and $\bchi$ in~\eqref{eq:proof_thmchi2_special_case} are finite. The transition to positive semidefinite $\rho_R, \tau_B$ is discussed in detail in Appendix~\ref{appendix:positivity_thm1_special_case}.
        
			The choice $\omega_{RB} = \rho_R \otimes \tau_B$ is the most natural reference operator for the decoupling problem, as it corresponds to the output being uncorrelated with the reference system $R$. For this special case, $\bchi(\rho_R \otimes \tau_B \| \omega_{RB}) = 0$, and Theorem~\ref{thmchi2} reduces to
			\ba
			\int_{\mfu(A)} dU\;\bchi\left(\mE_{A\to B}\left(U_{\!A}\rho_{RA}U_{\!A}^*\right)\big\|\rho_R\otimes \tau_B\right)=
			\frac{\kappa_1 - \kappa_2}{|A|^2-1}.
			\ea
			We compute $\kappa_2$ and $\kappa_1$ separately.
           
            \begin{itemize}
				\item[\textbf{Step 1:}] \textbf{Computation of $\kappa_2$.} Substituting $\omega_{RB} = \rho_R \otimes \tau_B$ into the definition of $\kappa_2$ gives
				\ba\label{new:eq:kappa_2_special}
				\kappa_2 = \bchi(\rho_R \otimes \tau_{AB} \| \rho_R \otimes \u_A \otimes \tau_B) - \underbrace{\bchi(\rho_R \otimes \tau_B \| \rho_R \otimes \tau_B)}_{=0}.
				\ea
				The second term vanishes since $\bchi(\eta\|\eta) = 0$ for any positive $\eta$. Applying the common factor multiplicativity ~\eqref{CF:multiplicativity} gives
				\begin{align}\label{new:eq:s1}
					\Q_2(\rho_R \otimes \tau_{AB} \| \rho_R \otimes \u_A \otimes \tau_B)
					= \Q_2(\tau_{AB} \| \u_A \otimes \tau_B) \tr[\rho].
				\end{align}
				Translating~\eqref{new:eq:kappa_2_special} from $\bchi$ to $\Q_2$ and back via \eqref{newdefq2}, we obtain
				\begin{align}\label{new:eq:simplified_kappa_2}
					\kappa_2=\Q_2(\tau_{AB} \| \u_A \otimes \tau_B) \tr[\rho] -2\tr[\tau]\tr[\rho] + \tr[\tau]\tr[\rho] = \bchi(\tau_{AB} \| \u_A \otimes \tau_B)\tr[\rho].
				\end{align}
				
				\item[\textbf{Step 2:}] \textbf{Computation of $\kappa_1$.} With $\omega_{RB}=\rho_R\otimes\tau_B$, the definition of $\kappa_1$ becomes
				\ba \label{new:eq:kappa_1_special}
				\kappa_1 = \underbrace{\bchi(\rho_{RA} \otimes \tau_{\tA B} \| \rho_R \otimes \u_A \otimes \u_{\tilde{A}} \otimes \tau_B)}_{\eqdef\kappa_{11}}
				- \underbrace{\bchi(\rho_{RA} \otimes \tau_B \| \rho_R \otimes \u_A \otimes \tau_B)}_{\eqdef \kappa_{12}}.
				\ea
                For the second term $\kappa_{12}$, the common factor multiplicativity \eqref{CF:multiplicativity} yields
				\ba\label{new:eq:second}
				\Q_2(\rho_{RA}\otimes\tau_B \| \rho_R\otimes \u_A\otimes\tau_B)
				=\Q_2(\rho_{RA}\|\rho_R\otimes \u_A) \tr[\tau], 
				\ea
				which translates to \be\label{new:eq:simplified_kappa_12} \kappa_{12} = \bchi(\rho_{RA}\|\rho_R\otimes \u_A)\tr[\tau].\ee
				For the first term, we introduce the correction $\Delta$, defined by
                \ba\label{eq:kappa_11_as_Q}
				\Q_2(\rho_{RA} \otimes \tau_{\tA B} \| \rho_R \otimes \u_A \otimes \u_{\tilde{A}} \otimes \tau_B) = \Delta + \Q_2(\rho_{RA} \| \rho_R \otimes \u_A) \Q_2(\tau_{\tA B} \| \u_{\tilde{A}} \otimes \tau_B).
				\ea
				Expanding \eqref{eq:kappa_11_as_Q} in terms of $\bchi$ via \eqref{newdefq2} yields
				\be
				\kappa_{11} + \tr[\rho]\tr[\tau] = \Big(\bchi(\rho_{RA}\|\rho_R\otimes \u_A)+\tr[\rho]\Big)\Big(\bchi(\tau_{AB}\| \u_A\otimes\tau_B)+\tr[\tau]\Big) + \Delta.
				\ee
				That is,
                \be\label{new:eq:simplified_kappa_11}
                \kappa_{11} = \bchi(\rho_{RA}\|\rho_R\otimes \u_A)\,\bchi(\tau_{AB}\| \u_A\otimes\tau_B)
				+ \bchi(\rho_{RA}\|\rho_R\otimes \u_A)\tr[\tau]
				+ \bchi(\tau_{AB}\| \u_A\otimes\tau_B)\tr[\rho] + \Delta.
                \ee
                \end{itemize}
    Equations \eqref{new:eq:simplified_kappa_11}, \eqref{new:eq:simplified_kappa_12} and \eqref{new:eq:simplified_kappa_2} together yield
    \be
    \kappa_1 - \kappa_2 = \bchi\left(\tau_{AB}\|\u_A\otimes\tau_B\right)\bchi\left(\rho_{AR}\|\u_A\otimes\rho_R\right)+\Delta.
    \ee
    Therefore Eq.~\eqref{eq:thmchi2} becomes
                \be
				\int_{\mfu(A)} dU\;\bchi\left(\mE_{A\to B}\left(U_{\!A}\rho_{RA}U_{\!A}^*\right)\big\|\rho_R\otimes \tau_B\right)=
				\frac {\bchi\left(\tau_{AB}\|\u_A\otimes\tau_B\right)\bchi\left(\rho_{AR}\|\u_A\otimes\rho_R\right)+\Delta}{|A|^2-1},
				\ee
            where the correction
    \be
		\Delta = \Q_2 \bigl(\rho_{RA}\otimes\tau_{\tA B}\big\|(\rho_R\otimes \u_A)\otimes(\u_{\tA}\otimes\tau_B)\bigr)- \Q_2(\rho_{RA}\|\rho_R\otimes \u_A)\,\Q_2(\tau_{A B}\| \u_{A}\otimes\tau_B)
	\ee
    vanishes if either $\Q_2$ satisfies full multiplicativity, or $\tau_B \propto I_B$. This completes the proof of the special case of Theorem~\ref{thmchi2}.
            
		\end{proof}

		\section{Proof of Theorem~\ref{csl}}\label{appendix:thm2}
		
		\begin{proof}
        In this proof we assume that $\omega_R \otimes \sigma_A > 0$. The transition to positive semidefinite $\omega_R \otimes \sigma_A$ is discussed in detail in Appendix~\ref{appendix:positivity_thm2}.
        
			Let $\p\in\prob(n)$ and
			\ba\label{Appendix:fo0}
			\tau_{RA^n}\eqdef\sum_{x\in[n]}p_x\tau_{RA^n}^x,
			\ea
			where, for every $x\in[n]$,
			\ba\label{eq:fo}
			\tau_{RA^n}^x\eqdef\rho_{RA_x}\otimes\bigotimes_{\substack{i\in[n]\\i\neq x}}\sigma_{A_i}.
			\ea
			Using the decomposition \eqref{eq:fo} and \eqref{newdefq2}, and suppressing the subscripts for simplicity, we obtain
			\ba
			\Q_2\left(\tau\big\|\omega\otimes\sigma^{\otimes n}\right)&=\tr\left[(\tau\otimes\tau)\Gamma^{\omega\otimes\sigma^{\otimes n}}\right]\\
			&=\tr\left[\left(\sum_{x=1}^{n} p_x\tau^x\otimes \sum_{y=1}^{n} p_y\tau^y \right) \Gamma^{\omega\otimes\sigma^{\otimes n}}
			\right]\\
			&=\sum_{x,y=1}^{n}
			p_xp_y
			\tr\left[(\tau^x\otimes\tau^y)
			\Gamma^{\omega\otimes\sigma^{\otimes n}}\right].
			\ea
			Separating the diagonal terms $(x=y)$ from the off-diagonal terms $(x\neq y)$ gives
			\ba\label{eq:thm2:two_terms}
			\Q_2\left(\tau\big\|\omega\otimes\sigma^{\otimes n}\right)& = \sum_{x\in[n]}p_x^2\tr\left[(\tau^x\otimes\tau^x)\Gamma^{\omega\otimes\sigma^{\otimes n}}\right]+\sum_{\substack{x,y\in[n]\\ x\neq y}}p_xp_y\tr\left[(\tau^x\otimes\tau^y)\Gamma^{\omega\otimes\sigma^{\otimes n}}\right].
			\ea
			We evaluate the two sums separately.
    \begin{itemize}
        \item[\textbf{Step 1:} ]       
            The first term on the right-hand side is given by
			\ba\label{eq:diagonal_terms}
			\sum_{x\in[n]}p_x^2\tr\left[(\tau^x\otimes\tau^x)\Gamma^{\omega\otimes\sigma^{\otimes n}}\right]&=\sum_{x\in[n]}p_x^2\Q_2\left(\tau_{RA^n}^x\big\|\omega_R\otimes\sigma_{A}^{\otimes n}\right)\\
			\eqref{CF:multiplicativity}\to &=\sum_{x\in[n]}p_x^2\Q_2\left(\rho_{RA_x}\big\|\omega_R\otimes\sigma_{A_x}\right)\\
			&=\Q_2\left(\rho_{RA}\big\|\omega_R\otimes\sigma_{A}\right)\sum_{x\in[n]}p_x^2.
			\ea
			Since all systems except the $x^{th}$ position are equal to $\sigma$ in both arguments, the corresponding factors contribute trivially through $\tr[\sigma]=1$. Hence, only the $RA_x$ contributions remain.
    \item[\textbf{Step 2:}] Before evaluating the second term of \eqref{eq:thm2:two_terms}, we need to investigate the bilinear form associated with $\Q_2$. Let $\rho, \tau \in \herm(A)$ and $\sigma \in \posd(A)$. We define
        \be\label{eq:bilinear}
        \mB_\sigma(\rho_A, \tau_{\tA}) \eqdef \tr\left[(\rho\otimes \tau) \Gamma^\sigma\right]. 
        \ee
        Then $\Q_2 (\rho \| \sigma) = \mB_\sigma(\rho, \rho)$. In addition, the bilinear form $\mB_\sigma$ is symmetric because $\Gamma^\sigma$ is not affected by a tensor flip, which in turn follows from \eqref{generator} and the property $g(r^{-1})=rg(r)$.
        
        We now prove an important property of $\mB$. Let $\rho \in \herm(AB)$, $\tau\in\herm(A)$, $\sigma \in \posd(A)$ and $\eta \in \posd(B)$. Then
        \be\label{eq:mB_right}
        \mB_{\sigma_A\otimes \eta_B} \left(\rho_{AB}, \tau_{\tA} \otimes \eta_{\tB}\right) = \mB_{\sigma_A} \left(\tr_{B}[\rho_{AB}], \tau_{\tA}\right).
        \ee
        Indeed, using the standard partial trace identity
        \be\label{eq:partial_trace_XYZ}
        \tr_{B}\left[(X_A\otimes Y_B) Z_{AB}\right] = X_A \tr_{B}\left[(I_A\otimes Y_B) Z_{AB}\right],
        \ee
        we obtain
        \ba
        \mB_{\sigma_A\otimes \eta_B} \left(\rho_{AB}, \tau_{\tA} \otimes \eta_{\tB}\right) &= \tr\left[ (\rho_{AB} \otimes \tau_{\tA} \otimes \eta_{\tB}) \Gamma^{\sigma_A\otimes \eta_B}\right]\\
        \eqref{eq:partial_trace_XYZ}\to &= \tr\big[ (\rho_{AB} \otimes \tau_{\tA}) \tr_{\tB}\left[(I_{AB\tA} \otimes \eta_{\tB})\Gamma^{\sigma_A\otimes \eta_B}\right]\big]\\
        \eqref{58}\to &=\tr\left[ (\rho_{AB} \otimes \tau_{\tA})(\Gamma^{\sigma_A}\otimes I_B)\right]\\
        \eqref{eq:partial_trace_property}\to &= \tr\big[\tr_{B}\left[\rho_{AB}\otimes \tau_{\tA}\right]\Gamma^{\sigma_A}\big]=\mB_{\sigma}(\tr_{B}\left[\rho_{AB}\right], \tau_{\tA}).
        \ea
        Due to the symmetry of $\mB$, we also obtain that
        \be\label{eq:mB_left}
        \mB_{\sigma_A\otimes \eta_B} \left(\tau_{A} \otimes \eta_{B}, \rho_{\tA \tB}\right) = \mB_{\sigma_A} \left(\tau_{A}, \tr_{\tB}[\rho_{\tA \tB}]\right).
        \ee
        In addition, we can derive an analogue of common-factor multiplicativity \eqref{CF:multiplicativity}:
        \be\label{CF:multiplicativity_B}
        \mB_{\sigma_A\otimes \eta_B} \left(\rho_{A} \otimes \eta_B, \tau_{\tA} \otimes \eta_{\tB}\right) = \mB_{\sigma_A} \left(\tr_{B}[\rho_{A}\otimes \eta_B], \tau_{\tA}\right) = \mB_{\sigma_A} \left(\rho_{A}, \tau_{\tA}\right) \tr[\eta_B].
        \ee

    \item[\textbf{Step 3:}] We are now ready to compute the second term of \eqref{eq:thm2:two_terms}. Observe first  that for $x \neq y$
        \ba \tr\left[(\tau^x\otimes\tau^y)\Gamma^{\omega\otimes\sigma^{\otimes n}}\right]&=\mB_{\omega_R\otimes\sigma_{A_x}\otimes\sigma_{A_y}\otimes\sigma^{\otimes n-2}}\left(\rho_{RA_x}\otimes\sigma_{A_y}\otimes\sigma^{\otimes(n-2)},\rho_{\tR\tA_y}\otimes\sigma_{\tA_x}\otimes\sigma^{\otimes(n-2)}\right)\\
        \eqref{CF:multiplicativity_B}\to &= \mB_{\omega_R\otimes\sigma_{A_x}\otimes\sigma_{A_y}}\left(\rho_{RA_x}\otimes\sigma_{A_y},\rho_{\tR\tA_y}\otimes\sigma_{\tA_x}\right)\\
        \eqref{eq:mB_right}\to &= \mB_{\omega_R\otimes\sigma_{A_y}}\left(\rho_{R}\otimes\sigma_{A_y},\rho_{\tR\tA_y}\right)\\
        \eqref{eq:mB_left}\to &= \mB_{\omega_R}\left(\rho_{R},\rho_{\tR}\right)=\Q_2(\rho_R \| \omega_R).
        \ea

    \end{itemize}
		\noindent Combining both terms of \eqref{eq:thm2:two_terms}, we obtain
			\ba\label{eq:thm2:Q} \Q_2\left(\tau\|\omega\otimes\sigma^{\otimes n} \right)= \|\p\|^2 \ \Q_2(\rho_{RA}\|\omega_R\otimes\sigma_A) +
			\Bigl(1-\|\p\|^2\Bigr) \ \Q_2(\rho_R\|\omega_R), 
			\ea
			where we used
			\ba
			\sum_{x=1}^{n} p_x^2  + \sum_{\substack{x,y=1\\x\neq y}}^{n} p_x p_y = \left(\sum_{x=1}^n p_x \right)^2 =  1,  \qquad \|\p\|^2 = \sum_{x=1}^{n} p_x^2 \quad\text{and}\quad 1-\|\p\|^2=\sum_{\substack{x,y=1\\x\neq y}}^{n}
			p_xp_y.
			\ea
			Finally, using~\eqref{newdefq2} it is easy to verify that \eqref{eq:thm2:Q} implies
			\ba
			\bchi\left(\tau_{RA^n}\big\|\omega_R\otimes\sigma_{A}^{\otimes n}\right)= \left(1-\|\p\|^2\right)\bchi(\rho_{R}\|\omega_R)+\|\p\|^2\bchi(\rho_{RA}\|\omega_R\otimes\sigma_A)\;.
			\ea
			This proves Theorem~\ref{csl}.
		\end{proof}
   
\section{Singular reference operators and support conditions}\label{appendix:positivity}
As mentioned above, when $\sigma$ is not positive definite, we can consider the definition of $\Gamma^\sigma$ restricted to the Hilbert space $\hat{A} \eqdef \supp(\sigma)$. On this subspace $\sigma$ is positive definite. Equivalently, when regarded on the original Hilbert space, the generator is extended by zero outside $\hat{A}\otimes\hat{A}$:
    \be\label{eq:appendix:+generator}
	\Gamma^\sigma
	\eqdef
	\sum_{\substack{x,y\in[d]: \\ q_x, q_y > 0}}
	\frac1{q_x}\,
	g\!\left(\frac {q_y}{q_x}\right)
	|x\rangle\langle y|\otimes|y\rangle\langle x|\;.
	\ee

    The first 3 properties of a generator from Section~\ref{sec:bchi} remain the same:

    \ben
	\item Taking $\sigma_A=I_A$ gives
	\be
	\Gamma^I_{\!\!A\tA}=F_{A\tA}\;.
	\ee
	\item For every $\sigma\in\pos(A)$ and $r>0$
	\be\label{+eq:rsigma}
	\Gamma^{r\sigma}=\frac1r\Gamma^{\sigma}.
	\ee
	\item For $\sigma\in\md(B)$
	\be\label{+tensor}
	\Gamma^{I_A\otimes\sigma_B}_{\!\!AB\tA\tB}=F_{A\tA}\otimes\Gamma^{\sigma_B}_{\!\!B\tB}\;.
	\ee

    \een
     
     In the fourth property instead of $I_B$ we get a projection onto $\supp(\sigma)$. One can easily verify that for $\rho\in\pos(A)$ and $\sigma\in\pos(B)$ we have
	\be\label{+58}
	\tr_{\tB}\left[(I_{AB\tA}\otimes\sigma_{\tB})\Gamma^{\rho\otimes\sigma}_{\!\!AB\tA\tB}\right]=\Gamma_{\!\!A\tA}^{\rho}\otimes \Pi_{\supp(\sigma)}\;.
	\ee

For $\rho\in\herm(A)$ and $\sigma\in\pos(A)$ we set
	\be\label{+newdefq2}
	\Q_2(\rho\|\sigma)\eqdef\begin{cases}\tr\big[(\rho\otimes\rho)\Gamma^\sigma\big], \text{ if } \rho \ll \sigma;\\
    +\infty, \text{ otherwise}\end{cases},
	\qquad
	\bchi(\rho\|\sigma)\eqdef\begin{cases}\Q_2(\rho\|\sigma)-2\tr[\rho]+\tr[\sigma], \text{ if } \rho \ll \sigma;\\
    +\infty, \text{ otherwise.}\end{cases}
	\ee

If $\rho \ll \sigma$, then we can always assume that $\sigma$ is positive definite. One standard way is to restrict the Hilbert space to $\supp(\sigma)$. Another way is constructive. The next lemma gives a criterion for $\rho \ll \sigma$. For $\sigma \in \pos(A)$ we denote the projection onto $\supp(\sigma)$ by $\Pi_\sigma \eqdef \Pi_{\supp(\sigma)}$.
\begin{lemma}\label{lem:supports}
    Let $\rho \in \herm(A)$ and $\sigma \in \pos(A)$. Then $\rho \ll \sigma$ if and only if $\rho = \Pi_\sigma \rho \Pi_\sigma$.
\end{lemma}
\begin{proof}
    Assume $\rho \ll \sigma$. Then $\ker(\sigma)\subseteq \ker(\rho)$. Then, since $I - \Pi_\sigma$ is the projection onto $\ker(\sigma)$, we obtain $\rho(I - \Pi_\sigma) = 0$, which implies $\rho = \rho \Pi_\sigma$. Since $\rho, \Pi_\sigma$ are Hermitian, we also obtain that $\rho = \Pi_\sigma\rho$. Finally, $\rho = \Pi_\sigma\rho\Pi_\sigma$.

    Now assume $\rho = \Pi_\sigma\rho\Pi_\sigma$. Then for any $\ket{v}\in \ker(\sigma)$ we obtain \be\rho\ket{v}=\Pi_\sigma\rho\Pi_\sigma\ket{v}=0 \Longrightarrow \ker(\sigma) \subseteq \ker(\rho) \Longrightarrow \supp(\rho) \subseteq \supp(\sigma). \ee
\end{proof}

Let $\sigma_\varepsilon \eqdef \sigma + \varepsilon(I - \Pi_\sigma)$ for some $\varepsilon > 0$. Then $\sigma_\varepsilon > 0$. Moreover, if $\rho \ll \sigma$, then \be \Q_2(\rho \| \sigma) = \Q_2(\rho \| \sigma_\varepsilon)\ee
and 
\be\label{eq:bchi_eps}\bchi(\rho \| \sigma) = \bchi(\rho \| \sigma_\varepsilon) - \varepsilon\dim\ker(\sigma).\ee
Indeed, $\varepsilon$ only affects the eigenvectors of $\sigma$ that are in $\ker \sigma$. Since $\rho = \Pi_\sigma\rho\Pi_\sigma$, the eigenvectors outside of $\supp \sigma$ vanish from \eqref{+newdefq2}. The $\bchi$ identity follows from $\tr[\sigma_\varepsilon] = \tr[\sigma] + \varepsilon\dim\ker(\sigma)$ in \eqref{newdefq2}.

These approaches allow us to avoid the positive semidefinite case in Theorems \ref{thmchi2} and \ref{csl}. It remains to verify that the assumed support conditions are sufficient to conclude that $\rho' \ll \sigma'$ for every $\Q_2(\rho' \| \sigma')$ that appears in the proofs and statements. In the rest of this appendix, we check these conditions for every theorem. 

Before that, however, we consider several useful properties of the supports.

\begin{lemma}\label{lem:positive->support}
    If $X \in \pos(ST)$, then $X_{ST} \ll X_S \otimes I_T$.
\end{lemma}
\begin{proof}
We are going to show that $\ker(X_S \otimes I_T) \subseteq \ker(X_{ST})$. 

Take $\ket{s} \in \ker(X_S)$, and choose an orthonormal basis $\{\ket{t_j}\}$ of $T$. Then \be
\sum_{j}\bra{s,t_j}X_{ST}\ket{s,t_j}=\bra{s}X_{S}\ket{s}=0.\ee
Since $X_{ST}\geq 0$, this implies that $\bra{s,t_j}X_{ST}\ket{s,t_j}=0$ for any $j$. For a positive semidefinite operator this means that
\be
X_{ST}\ket{s,t_j}=0 \text{ for any }j.
\ee
Thus
\be
\ker(X_{ST}) \supseteq \ker(X_S)\otimes T = \ker(X_S \otimes I_T).
\ee
\end{proof}
The next lemma shows that the support inclusion is preserved under partial traces.
\begin{lemma}\label{lem:supports_partial_trace}
    Let $X \in \herm(ST)$ and $Y \in \pos(ST)$. If \be X_{ST} \ll Y_{ST},\ee then \be X_{S} \ll Y_{S}.\ee
\end{lemma}
\begin{proof}
    By Lemma~\ref{lem:positive->support}, we obtain that $Y_{ST} \ll Y_S \otimes I_T$. Thus \be X_{ST} \ll Y_S \otimes I_T.\ee
    By Lemma \ref{lem:supports} this is equivalent to
    \be\label{+eq:before_partial_trace}
    X_{ST} = (\Pi_{Y_S} \otimes I_T)X_{ST}(\Pi_{Y_S} \otimes I_T).
    \ee
    Applying $\tr_T$ to both sides of \eqref{+eq:before_partial_trace}, we obtain
    \ba
    X_{S} &= \tr_T\left[(\Pi_{Y_S} \otimes I_T)X_{ST}(\Pi_{Y_S} \otimes I_T)\right] \\
    &= \Pi_{Y_S}X_S \Pi_{Y_S}.
    \ea
    Finally, $X_{S} \ll Y_{S}$ by Lemma~\ref{lem:supports}.
\end{proof}

\subsection{Support conditions for Theorem~\ref{thmchi2}.}\label{appendix:positivity_thm1}
For all quantities in Theorem~\ref{thmchi2} to be finite, it is necessary and sufficient to require
\be\label{+eq:main_thm1}
\rho_{RA} \otimes \tau_{CB} \ll \omega_{RB} \otimes \u_{AC},
\ee
where $C$ is a copy of $A$. This is exactly Condition \eqref{eq:thmchi2_supports} and it corresponds to the first term of $\kappa_1$. We need to ensure that the support conditions are satisfied for all remaining $\Q_2$ appearing in the proof. Namely,
\ben
\item $\rho_{RA}\otimes\tau_{B} \ll \omega_{RB}\otimes\u_{A}$;
\item $\rho_{R}\otimes\tau_{A B} \ll \omega_{RB}\otimes\u_{A}$;
\item $\rho_{R}\otimes\tau_{B} \ll \omega_{RB}$;
\item $\mE_{A\to B}(U_{\!A}\rho_{RA}U_{\!A}^*) \ll \omega_{RB}$ for any $U$.
\een

 By Lemma \ref{lem:supports_partial_trace}, Conditions 1. -- 3. follow from \eqref{+eq:main_thm1}, after, respectively, tracing out $C$, tracing out $A$ followed by relabeling $C$ with $A$, and tracing out $AC$.

 It remains to show that \be\label{+eq:support_E}\mE_{A\to B}(U_{\!A}\rho_{RA}U_{\!A}^*) \ll \omega_{RB}\ee for any $U$.
 First of all note that $\Pi_{\omega_{RB} \otimes \u_{AC}} = \Pi_{\omega_{RB}} \otimes I_{AC}$. Then \eqref{+eq:main_thm1} is equivalent to 
\be\label{+eq:main_thm1_Pi}
\rho_{RA} \otimes \tau_{CB} = (\Pi_{\omega_{RB}} \otimes I_{AC}) (\rho_{RA} \otimes \tau_{CB}) (\Pi_{\omega_{RB}} \otimes I_{AC}).
\ee
 Observe that \eqref{+eq:main_thm1_Pi} remains invariant under conjugation with $U_A$. Indeed, because $(U_A\otimes I_{RBC})$ commutes with $(\Pi_{\omega_{RB}}\otimes I_{AC})$, we obtain
 \ba\label{+eq:UrhoU_x_tau} (\Pi_{\omega_{RB}}\otimes I_{AC})(U_{\!A}\rho_{RA}U_{\!A}^* \otimes \tau_{CB})&(\Pi_{\omega_{RB}}\otimes I_{AC})=\\ &= (\Pi_{\omega_{RB}}\otimes I_{AC})(U_{\!A} \otimes I_{RCB}) (\rho_{RA}\otimes \tau_{CB})(U_{\!A}^* \otimes I_{RCB})(\Pi_{\omega_{RB}}\otimes I_{AC})\\
 &=(U_{\!A} \otimes I_{RCB})(\Pi_{\omega_{RB}}\otimes I_{AC}) (\rho_{RA}\otimes \tau_{CB})(\Pi_{\omega_{RB}}\otimes I_{AC})(U_{\!A}^* \otimes I_{RCB})\\
 \eqref{+eq:main_thm1_Pi}\to &=(U_{\!A} \otimes I_{RCB})(\rho_{RA}\otimes \tau_{CB})(U_{\!A}^* \otimes I_{RCB})\\
 &= U_{\!A}\rho_{RA}U_{\!A}^* \otimes \tau_{CB}.
 \ea
 Using the Choi identity
\be\label{+eq:thm1_Choi}
\mE_{A\to B}(X_{RA}) = m^2 \tr_{AC}\left[(X_{RA}\otimes \tau_{CB})(I_R\otimes \Phi_{AC}\otimes I_B)\right],
\ee
 which we will derive later, we obtain:
\ba
\Pi_{\omega_{RB}}&\mE_{A\to B}(U_{\!A}\rho_{RA}U_{\!A}^*)\Pi_{\omega_{RB}}=\\
\eqref{+eq:thm1_Choi}\to &=m^2\tr_{AC}\left[(\Pi_{\omega_{RB}} \otimes I_{AC}) (U_{\!A}\rho_{RA}U_{\!A}^*\otimes \tau_{CB})(I_R\otimes \Phi_{AC}\otimes I_B)(\Pi_{\omega_{RB}} \otimes I_{AC})\right]\\
&= m^2\tr_{AC}\left[(\Pi_{\omega_{RB}} \otimes I_{AC}) (U_{\!A}\rho_{RA}U_{\!A}^*\otimes \tau_{CB})(\Pi_{\omega_{RB}} \otimes I_{AC})(I_R\otimes \Phi_{AC}\otimes I_B)\right]\\
\eqref{+eq:UrhoU_x_tau}\to &= m^2\tr_{AC}\left[ (U_{\!A}\rho_{RA}U_{\!A}^*\otimes \tau_{CB})(I_R\otimes \Phi_{AC}\otimes I_B)\right]\\
\eqref{+eq:thm1_Choi}\to &=\mE_{A\to B}(U_{\!A}\rho_{RA}U_{\!A}^*).
\ea
Since $\mE_{A\to B}(U_{\!A}\rho_{RA}U_{\!A}^*)$ is Hermitian, we conclude that \eqref{+eq:support_E} holds.

We now justify the Choi identity \eqref{+eq:thm1_Choi} in detail. Write basis decompositions
\ba
X_{RA} = \sum_{i, j} X^{i, j}_R \otimes \ket{i}\bra{j}_A;\\
\Phi_{AC} = \frac{1}{m}\sum_{a, b} \ket{a}\bra{b}_A \otimes \ket{a}\bra{b}_C;\\
\tau_{CB} = (\id_{C}\otimes \mE_{A\to B})(\Phi_{CA}) = \frac{1}{m}\sum_{k, l} \ket{k}\bra{l}_C \otimes \mE(\ket{k}\bra{l}_A)_B.
\ea
Then 
\ba
m^2 \tr_{AC}&\left[(X_{RA}\otimes \tau_{CB})(I_R\otimes \Phi_{AC}\otimes I_B)\right]=\\
\tau_{CB}\to &= m \tr_{AC}\left[\left(\sum_{i,j,k,l} X^{i,j}_{R}\otimes \ket{i}\bra{j}_A \otimes \ket{k}\bra{l}_C \otimes \mE(\ket{k}\bra{l}_A)_B\right)(I_R\otimes \Phi_{AC}\otimes I_B)\right]\\
&= m \sum_{i,j,k,l} X^{i,j}_{R}\otimes \mE(\ket{k}\bra{l}_A)_B \tr\left[(\ket{i}\bra{j}_A \otimes \ket{k}\bra{l}_C)\Phi_{AC}\right]\\
\eqref{+eq:tr_ijklPhi}\to &= \sum_{i,j} X^{i,j}_{R}\otimes \mE(\ket{i}\bra{j}_A)_B= (\id_{R} \otimes \mE_{A\to B})(X_{RA})=\mE_{A\to B}(X_{RA}),
\ea
where we used
\be\label{+eq:tr_ijklPhi}
\tr\left[(\ket{i}\bra{j}_A \otimes \ket{k}\bra{l}_C)\Phi_{AC}\right] = \frac{1}{m}\tr\left[\sum_{a,b}(\ket{i}\bra{j}_A \otimes \ket{k}\bra{l}_C)(\ket{a}\bra{b}_A \otimes \ket{a}\bra{b}_C)\right] = \frac{1}{m}\delta_{ik}\delta_{jl}.
\ee

\textbf{Conclusion.}
Given a positive semidefinite $\omega$ with $\rho_{RA} \otimes \tau_{CB} \ll \omega_{RB} \otimes \u_{AC}$, we consider $\omega_\varepsilon>0$. Theorem \ref{thmchi2} for $\omega_\varepsilon$ implies that the $\Q_2$-version of \eqref{chi21} holds for $\omega$. Moreover, since the terms involving $\tr[\omega_\varepsilon]$ cancel on both sides of \eqref{chi21}, the equation \eqref{chi21} itself also holds for $\omega$.

\subsection{Support conditions for the special case of Theorem~\ref{thmchi2}.}\label{appendix:positivity_thm1_special_case}
The special case formula \eqref{eq:thmchi2_special_case} features two quantities, $\bchi\left(\tau_{AB}\|\u_A\otimes\tau_B\right)$ and $\bchi\left(\rho_{AR}\|\u_A\otimes\rho_R\right)$, that do not appear in the general case of Theorem \ref{thmchi2}. They impose
\ba\label{eq:appendix:thmchi2_special_case_supports}
\rho_R\in\pos(R)&, \quad \tau_B \in \pos(B);\\
\rho_{RA} \ll \rho_R\otimes \u_{A}&, \quad
\tau_{AB} \ll \u_{A} \otimes \tau_{B},
\ea
which is precisely \eqref{eq:thmchi2_special_case_supports}.
Then the support condition \eqref{eq:thmchi2_supports} in the special case becomes $\rho_{RA} \otimes \tau_{CB} \ll \rho_R\otimes\tau_B \otimes \u_{AC},$
and is satisfied by Assumption~\eqref{eq:appendix:thmchi2_special_case_supports}. By Lemma~\ref{lem:positive->support}, the condition $\rho_{RA}, \tau_{CB}\geq 0$ is sufficient for~\eqref{eq:thmchi2_special_case_supports} to hold (in particular, when $\rho$ and $\tau$ are states). 

To extend the proof in Appendix~\ref{appendix:thm1_special_case} to positive semidefinite $\rho_R$ and $\tau_B$, we restrict the Hilbert spaces to
$\hat R \eqdef \supp(\rho_R)$ and $\hat B \eqdef \supp(\tau_B)$. The support condition~\eqref{eq:appendix:thmchi2_special_case_supports} ensures that all operators appearing in the first arguments of the $\Q_2$ and $\bchi$ quantities in Appendix~\ref{appendix:thm1_special_case} are supported on the corresponding reduced spaces. On $\hat{R}$ and $\hat{B}$, the operators $\rho_R$ and $\tau_B$ are positive definite\footnote{If $\rho_R = 0$, then $\rho_{RA}=0$ by \eqref{eq:appendix:thmchi2_special_case_supports} and \eqref{eq:thmchi2_special_case} is trivial. Similarly for $\tau_B$. Thus we may assume that $\rho_R$ and $\tau_B$ are nonzero.}, so the proof of Appendix~\ref{appendix:thm1_special_case} applies without modification. Restricting to these support spaces does not change any of the relevant $\Q_2$ quantities or traces, and hence does not change the corresponding $\bchi$ quantities. Therefore, the special case of Theorem \ref{thmchi2} remains valid for arbitrary positive semidefinite $\rho_R$ and $\tau_B$ satisfying the support condition above.

\subsection{Support conditions for Theorem~\ref{csl}.}\label{appendix:positivity_thm2}
In this subsection, we investigate the conditions for finiteness of the terms of~\eqref{0gmain0}.
\begin{lemma}
    Under the assumptions of Theorem~\ref{csl}, if \be\label{+eq:thm2:RA_condition}\rho_{RA} \ll \omega_{R} \otimes \sigma_{A},\ee then both sides of Equation~\eqref{0gmain0} are finite. Otherwise $\bchi\left(\tau_{RA^n}\big\|\omega_R\otimes\sigma_{A}^{\otimes n}\right)=\bchi(\rho_{RA}\|\omega_R\otimes\sigma_A) = +\infty$.
\end{lemma}
\begin{proof}
    Assume that $\rho_{RA} \ll \omega_{R} \otimes \sigma_{A}$. Then $\rho_R \ll \omega_{R}$ by Lemma~\ref{lem:supports_partial_trace}. It remains to show that
    \be\label{+eq:thm2:RA^n_condition}\tau_{RA^n} \ll \omega_R \otimes \sigma^{\otimes n}_A.
    \ee
Recall that $\rho_{RA} \ll \omega_{R} \otimes \sigma_{A}$ is equivalent to
\be\label{+eq:RA_projections}
\rho_{RA} = (\Pi_{\omega_R} \otimes \Pi_{\sigma_A})\rho_{RA}(\Pi_{\omega_R} \otimes \Pi_{\sigma_A}).
\ee

Now combining \eqref{+eq:RA_projections} with the trivial identity $\sigma_A = \Pi_{\sigma_A} \sigma \Pi_{\sigma_A}$, we obtain
\be\tau^x_{RA^n} = (\Pi_{\omega_R} \otimes \Pi_{\sigma_A}^{\otimes n})\tau^x_{RA^n}(\Pi_{\omega_R} \otimes \Pi_{\sigma_A}^{\otimes n}).\ee
It follows that 
\be\tau_{RA^n} = \sum_{x \in [n]} p_x\tau^x_{RA^n} = (\Pi_{\omega_R} \otimes \Pi_{\sigma_A}^{\otimes n})\tau_{RA^n}(\Pi_{\omega_R} \otimes \Pi_{\sigma_A}^{\otimes n}),\ee
which is equivalent to \eqref{+eq:thm2:RA^n_condition}. Therefore, in this case all terms of Equation~\eqref{0gmain0} are finite.

\medskip

 Now assume that $\tau_{RA^n} \ll \omega_R \otimes \sigma^{\otimes n}_A$. Tracing out (by Lemma \ref{lem:supports_partial_trace}) all $A_i$, we obtain $\rho_R \ll \omega_R$. Now let $x$ be such that $p_x > 0$. Tracing out all $A_i$, except $A_x$, we obtain 
 \be\label{+eq:thm2:p_x,1-p_x}
p_x\rho_{RA_x} + (1-p_x)(\rho_R \otimes \sigma_{A_x}) \ll \omega_R \otimes \sigma_{A_x}.
 \ee
Rewriting~\eqref{+eq:thm2:p_x,1-p_x} in terms of projections we obtain
 \be\label{+eq:thm2:p_x,1-p_x_projections}
 p_x\rho_{RA_x} + (1-p_x)(\rho_R \otimes \sigma_{A_x}) = (\Pi_{\omega_R} \otimes \Pi_{\sigma_{A_x}})(p_x\rho_{RA_x} + (1-p_x)(\rho_R \otimes \sigma_{A_x}))(\Pi_{\omega_R} \otimes \Pi_{\sigma_{A_x}}).
 \ee
 Note that $\rho_R \ll \omega_R$ implies $\rho_R\otimes \sigma_{A_x} \ll \omega_R \otimes \sigma_{A_x}$. Then the second terms on both sides of \eqref{+eq:thm2:p_x,1-p_x_projections} cancel out and we obtain
 \be
 \rho_{RA} \ll \omega_R \otimes \sigma_A.
 \ee
 Therefore, if \eqref{+eq:thm2:RA_condition} does not hold, then \eqref{+eq:thm2:RA^n_condition} also does not hold and $\bchi\left(\tau_{RA^n}\big\|\omega_R\otimes\sigma_{A}^{\otimes n}\right)=\bchi(\rho_{RA}\|\omega_R\otimes\sigma_A) = +\infty$.
\end{proof}

Since $\omega_R\in\md(R)$ and $\sigma_A\in\md(A)$,
both operators are nonzero and normalized.
If either operator is singular, we restrict
the corresponding Hilbert space to its support.
On these reduced spaces, $\omega_R$ and $\sigma_A$
are strictly positive density operators.

The support condition~\eqref{+eq:thm2:RA_condition}
ensures that $\rho_{RA}$ is supported on the
corresponding tensor-product space.
Consequently, restricting to these supports
does not change the operators appearing in
Theorem~\ref{csl} or any of the
relevant quadratic quantities and traces.

Thus, Theorem~\ref{csl} holds for
arbitrary density operators $\omega_R$ and
$\sigma_A$, including singular ones. Moreover, if the support condition holds, then all
quantities in~\eqref{0gmain0} are finite.
Otherwise, both
$\bchi(\tau_{RA^n}\|\omega_R\otimes\sigma_A^{\otimes n})$
and
$\bchi(\rho_{RA}\|\omega_R\otimes\sigma_A)$
are infinite.

\section{Purified-distance bounds in terms of conditional entropies}\label{App:proof:eq:P2_new}

Theorem~\ref{thmchi2} is stated for $\rho\in\herm(RA)$
and $\mE\in\herm(A\to B)$. For the purified-distance
application, we take $\rho_{RA}\in\md(RA)$ and
$\mE_{A\to B}\in\cptp(A\to B)$, so that both the output
and the reference operator are density operators.
Consequently, the bound~\eqref{bb2} and the identity
$\bchi=\Q_2-1$ apply. Throughout we assume $m\eqdef|A|>1$, and write $F$ and $P=\sqrt{1-F^2}\in[0,1]$ for the root fidelity and the purified distance, respectively.

For the choice
\be\label{eq:E:gsand}
g(r)=r^{-1/2}\;,
\ee
the coefficient in~\eqref{newdefq3} becomes $q_x^{-1}(q_y/q_x)^{-1/2}=(q_xq_y)^{-1/2}$, so that whenever $\rho\ll\sigma$,
\be\label{eq:E:tQ2}
\wt\Q_2(\rho\|\sigma)=\sum_{x,y}\frac{|\langle x|\rho|y\rangle|^2}{\sqrt{q_xq_y}}
=\tr\big[\sigma^{-1/2}\rho\,\sigma^{-1/2}\rho\big]\;,
\ee
which is the R\'enyi-$2$ quantity of the sandwiched divergence. The sum and inverse powers are restricted to $\supp \sigma$.\\

Recall from Appendix~\ref{appendix:thm1_special_case} that for $\omega_{RB}=\rho_R\otimes\tau_B$, subject to support conditions \eqref{eq:thmchi2_special_case_supports}, Theorem~\ref{thmchi2} reduces to
\be\label{eq:E:specialcase}
\int_{\mfu(A)}\!\!dU\;\bchi\Big(\mE_{A\to B}\big(U_{\!A}\rho_{RA}U_{\!A}^*\big)\Big\|\rho_R\otimes\tau_B\Big)
=\frac{\bchi\big(\tau_{AB}\|\u_A\otimes\tau_B\big)\,\bchi\big(\rho_{AR}\|\u_A\otimes\rho_R\big)+\Delta}{m^2-1}\;,
\ee
where
\be\label{eq:E:Delta}
\Delta\eqdef\Q_2\big(\rho_{RA}\otimes\tau_{\tA B}\big\|(\rho_R\otimes\u_A)\otimes(\u_{\tA}\otimes\tau_B)\big)
-\Q_2\big(\rho_{RA}\|\rho_R\otimes\u_A\big)\,\Q_2\big(\tau_{AB}\|\u_A\otimes\tau_B\big)\;.
\ee

\bmyl\label{lem:E:Delta}
The correction term $\Delta$ in~\eqref{eq:E:Delta} vanishes if either $\Q_2=\wt\Q_2$ or
$\tau_B\propto I_B$.
\emyl

\begin{proof}
Let $\rho_i\in\herm(A_i)$ and $\sigma_i\in\pos(A_i)$ with $\rho_i \ll \sigma_i$ for $i=1,2$. All inverse powers below are understood on the
respective supports. Since
$(\sigma_1\otimes\sigma_2)^{-1/2}=\sigma_1^{-1/2}\otimes\sigma_2^{-1/2}$, we obtain
from~\eqref{eq:E:tQ2}
\ba\label{eq:E:fullmult}
\wt\Q_2(\rho_1\otimes\rho_2\|\sigma_1\otimes\sigma_2)
&=\tr\Big[\big(\sigma_1^{-1/2}\otimes\sigma_2^{-1/2}\big)(\rho_1\otimes\rho_2)
\big(\sigma_1^{-1/2}\otimes\sigma_2^{-1/2}\big)(\rho_1\otimes\rho_2)\Big]\\
&=\tr\big[\sigma_1^{-1/2}\rho_1\sigma_1^{-1/2}\rho_1\big]\;
\tr\big[\sigma_2^{-1/2}\rho_2\sigma_2^{-1/2}\rho_2\big]\\
&=\wt\Q_2(\rho_1\|\sigma_1)\,\wt\Q_2(\rho_2\|\sigma_2)\;.
\ea
Applying~\eqref{eq:E:fullmult} with $\rho_1=\rho_{RA}$, $\sigma_1=\rho_R\otimes\u_A$ and
$\rho_2=\tau_{\tA B}$, $\sigma_2=\u_{\tA}\otimes\tau_B$ shows that the first term of~\eqref{eq:E:Delta} equals the second, whence $\Delta=0$. If instead $\tau_B\propto I_B$, then $\sigma_2\propto I_{\tA B}$ and partial multiplicativity~\eqref{tensor1} yields the same conclusion.
\end{proof}

For $\rho_{AB}\in\md(AB)$ with $\rho_B>0$, the non-optimized conditional R\'enyi entropy is
\be\label{eq:E:H2def}
H_2^{(g)}(A|B)_\rho\eqdef-D_2^{(g)}\big(\rho_{AB}\big\|I_A\otimes\rho_B\big)
=-\log\Q_2^{(g)}\big(\rho_{AB}\big\|I_A\otimes\rho_B\big)\;.
\ee
For $g(r)=r^{-1/2}$ this is the sandwiched entropy $\tH_2$ appearing in~\eqref{eq:P2_new}. Note that the reference on $A$ in~\eqref{eq:E:H2def} is the unnormalized identity $I_A$, whereas~\eqref{eq:E:specialcase} has $\u_A=I_A/m$. The following lemma expresses
$\Q_2^{(g)}(\rho_{AB}\|\u_A\otimes\rho_B)$ in terms of $H_2^{(g)}(A|B)_\rho$. The argument below is written for positive definite marginals. The
general positive semidefinite case follows by restricting to their
supports, as in Appendix~\ref{appendix:positivity}.
\bmyl\label{lem:E:norm}
For every $\rho_{AB}\in\md(AB)$ with $\rho_B>0$,
\be\label{eq:E:norm}
\Q_2^{(g)}\big(\rho_{AB}\big\|\u_A\otimes\rho_B\big)=2^{\,\log m-H_2^{(g)}(A|B)_\rho}\;,
\qquad
\bchi\big(\rho_{AB}\big\|\u_A\otimes\rho_B\big)=2^{\,\log m-H_2^{(g)}(A|B)_\rho}-1\geq0\;.
\ee
\emyl

\begin{proof}
By~\eqref{eq:rsigma}, $\Gamma^{r\sigma}=\frac1r\Gamma^\sigma$ for every $r>0$; hence, by~\eqref{newdefq2},
\be\label{eq:E:scaling}
\Q_2(\rho\|r\sigma)=\tr\big[(\rho\otimes\rho)\Gamma^{r\sigma}\big]=\frac1r\,\Q_2(\rho\|\sigma)\;.
\ee
With $\sigma=I_A\otimes\rho_B$ and $r=1/m$, so that $r\sigma=\u_A\otimes\rho_B$,
\eqref{eq:E:scaling} and~\eqref{eq:E:H2def} give the first identity of~\eqref{eq:E:norm}. Both $\rho_{AB}$ and $\u_A\otimes\rho_B$ have unit trace, so~\eqref{newdefq2} gives
$\bchi=\Q_2-2\tr[\rho_{AB}]+\tr[\u_A\otimes\rho_B]=\Q_2-1$, which is the second identity; it is non-negative because $\bchi\geq0$ for states by data processing to a one-outcome measurement.
\end{proof}

\noindent Let
\be\label{eq:E:ab}
a\eqdef\Q_2^{(g)}\big(\rho_{AR}\big\|\u_A\otimes\rho_R\big),
\qquad
b\eqdef\Q_2^{(g)}\big(\tau_{AB}\big\|\u_A\otimes\tau_B\big).
\ee
By Lemma~\ref{lem:E:norm}, $a,b\geq1$ and
\be\label{eq:E:abH}
\frac{ab}{m^2}=2^{-H_2^{(g)}(A|R)_\rho-H_2^{(g)}(A|B)_\tau}\;.
\ee
Assume now that $g=g_S$ or $\tau_B=\u_B$. Lemma~\ref{lem:E:Delta} then gives $\Delta=0$. Applying \eqref{bb2} pointwise and then Jensen's inequality
for the concave function $f$, we obtain
\be\label{eq:E:sharp}
\int_{\mfu(A)}\!\!dU\;P^2\Big(\mE_{A\to B}\big(U_{\!A}\rho_{RA}U_{\!A}^*\big),\rho_R\otimes\tau_B\Big)
\;\leq\;\frac{(a-1)(b-1)}{m^2-1+(a-1)(b-1)}\;.
\ee

Let us show that $a = \Q_2^{(g)}\big(\rho_{AR}\big\|\u_A\otimes\rho_R\big)\leq m^2$ for every member of the family.
Pinching $\rho_{AR}$ in an orthonormal basis of $A$ gives
$\rho_{AR}\leq m\sum_i |i\rangle\langle i|\otimes\rho_{ii}
\leq m I_A\otimes\rho_R$ since each diagonal block satisfies $\rho_{ii}\leq\rho_R$.
Thus $\eta=\u_A\otimes\rho_R$ is a mixture of $\rho_{AR}$ with weight
$m^{-2}$ and a residual state with weight $1-m^{-2}$. The preparation
channel for these two states sends $\p=(1,0)$ to $\rho_{AR}$ and
$\q=(m^{-2},1-m^{-2})$ to $\eta$. Data processing gives
$a\leq\Q_2(\p\|\q)=m^2$.
Since $a,b\geq1$, we have $ab\leq m^2 b\leq m^2(a+b-1)$, or
$(a-1)(b-1)/(m^2-1)\leq ab/m^2$. Monotonicity of $f$ and
\eqref{eq:E:sharp} therefore give
\begin{equation}\label{eq:E:final}
 \int dU\,P^2\bigl(\mE(U_A\rho_{RA}U_A^*),\rho_R\otimes\tau_B\bigr)
 \leq f(ab/m^2)
 =f\!\left(2^{-H_2^{(g)}(A|R)_\rho-H_2^{(g)}(A|B)_\tau}\right).
\end{equation}
Choosing $g=g_S$ proves \eqref{eq:P2_new}. The same calculation applies
for $g=g_M$ when $\tau_B=\u_B$.

\section{Proofs of the sharp sandwiched Rényi bounds}\label{app:sharp}
\subsection{Weighted convex splitting (Theorem~\ref{th:review-split})}\label{app:sharp-split}
\begin{proof}
\emph{The cancellation on one copy of $A$.}
Fix states satisfying the two constraints in~\eqref{eq:review-envelope}.
Throughout the upper-bound proof, write $\xi=\omega_R\otimes\sigma_A$
and $\eta=\omega_R\otimes\sigma_A^{\otimes n}$. We compare the split
output with $\rho_R\otimes\sigma_A^{\otimes n}$. To evaluate the sandwiched R\'enyi quantity relative to $\eta$,
\eqref{eq:def:power} places the factor
$\eta^{(1-\alpha)/(2\alpha)}$ on both sides of the state.
Doing this for the $i$th placement $\tau^i_{RA^n}(\rho)$ and for
the product state $\rho_R\otimes\sigma_A^{\otimes n}$ gives
$X_i$ and $Y$, respectively:
\ba\label{eq:split-sandwiched}
 X_i&=\eta^{\frac{1-\alpha}{2\alpha}}\tau^i_{RA^n}(\rho)
                            \eta^{\frac{1-\alpha}{2\alpha}}
   =\left(\xi^{\frac{1-\alpha}{2\alpha}}\rho_{RA}
                  \xi^{\frac{1-\alpha}{2\alpha}}\right)_{RA_i}
                  \otimes\bigotimes_{j\ne i}\sigma^{1/\alpha}_{A_j},\\
 Y&=\eta^{\frac{1-\alpha}{2\alpha}}
       (\rho_R\otimes\sigma_A^{\otimes n})\eta^{\frac{1-\alpha}{2\alpha}}
   =\left(\omega_R^{\frac{1-\alpha}{2\alpha}}\rho_R
                  \omega_R^{\frac{1-\alpha}{2\alpha}}\right)
                  \otimes(\sigma_A^{1/\alpha})^{\otimes n}.
\ea
Indeed, each copy carrying the reference state contributes
$\sigma_A^{(1-\alpha)/(2\alpha)}\sigma_A
 \sigma_A^{(1-\alpha)/(2\alpha)}=\sigma_A^{1/\alpha}$.
Set $X=\sum_i p_iX_i$. Since $\tr\sigma_A=1$, taking traces gives
\be\label{eq:split-placement-traces}
 \tr X_i^\alpha=\Power_\alpha(\rho_{RA}\|\xi)=a,\qquad
 \tr Y^\alpha=\Power_\alpha(\rho_R\|\omega_R)=b,\qquad
 \tr X^\alpha=\Power_\alpha(\tau_{RA^n}(\rho)\|\eta).
\ee

Before multiplication by $\eta^{(1-\alpha)/(2\alpha)}$, the two
states in~\eqref{eq:split-sandwiched} have the same marginal when $A_i$
is traced out. Indeed,
\be
 \tr_{A_i}\tau^i_{RA^n}(\rho)
 =\rho_R\otimes\bigotimes_{j\ne i}\sigma_{A_j}
 =\tr_{A_i}(\rho_R\otimes\sigma_A^{\otimes n}).
\ee
We need the corresponding cancellation for $X_i-Y$. While $\tr_{A_i}[X_i - Y]$ need not vanish, we can
insert $\sigma_{A_i}^{(\alpha-1)/\alpha}$ in the partial traces of $X_i$ and $Y$. Moving the factors acting
on $A_i$ cyclically under $\tr_{A_i}$ brings together the three factors
\be
 \sigma_{A_i}^{\frac{1-\alpha}{2\alpha}}
 \sigma_{A_i}^{\frac{\alpha-1}{\alpha}}
 \sigma_{A_i}^{\frac{1-\alpha}{2\alpha}}
 =I_{\supp\sigma_{A_i}} .
\ee
Since $a<\infty$, this projector acts as the identity on the support
of $\rho_{RA_i}$. The factors on $R$ can be pulled outside the partial
trace, and every other slot retains its factor from~\eqref{eq:split-sandwiched}.
For $Y$, the product on slot $A_i$ is simply
$\sigma_{A_i}^{(\alpha-1)/\alpha}\sigma_{A_i}^{1/\alpha}=\sigma_{A_i}$,
whose trace is one. Write $A_{\ne i}$
for all the $A$-slots except $A_i$. The two partial traces therefore satisfy
\be\label{eq:review-cancel}
 \tr_{A_i}\!\left[
 (I_{RA_{\ne i}}\otimes\sigma_{A_i}^{(\alpha-1)/\alpha})X_i\right]
 =\left(\omega_R^{\frac{1-\alpha}{2\alpha}}\rho_R
                  \omega_R^{\frac{1-\alpha}{2\alpha}}\right)
           \otimes\bigotimes_{j\ne i}\sigma_{A_j}^{1/\alpha}=\tr_{A_i}\!\left[
 (I_{RA_{\ne i}}\otimes\sigma_{A_i}^{(\alpha-1)/\alpha})Y\right].
\ee
In particular, for any positive semidefinite $W$ on $RA_{\ne i}$,
\be\label{eq:split-slot-cancel}
\tr\!\left[(W\otimes\sigma_{A_i}^{1/\alpha})^{\alpha-1}(X_i-Y)\right]=\tr\!\left[W^{\alpha-1}\,
 \tr_{A_i}\!\left[(I_{RA_{\ne i}}\otimes\sigma_{A_i}^{(\alpha-1)/\alpha})
                    (X_i-Y)\right]\right]=0 .
\ee

\smallskip\noindent\emph{The upper bound.}
By~\eqref{eq:split-placement-traces},
$\Power_\alpha(\tau_{RA^n}(\rho)\|\eta)-b=\tr X^\alpha-\tr Y^\alpha$.
To obtain the upper bound in~\eqref{eq:review-envelope}, it suffices to prove
\be
 \tr X^\alpha-\tr Y^\alpha\le\sum_i p_i^\alpha(a-b).
\ee
Start with $Y=\sum_i p_iY$ and
replace $p_iY$ by $p_iX_i$ in order. We will bound the change in
$V\mapsto\tr V^\alpha$ at the $i$th replacement by $p_i^\alpha(a-b)$.

For positive semidefinite $V,W$, the linear term in
$\tr V^\alpha-\tr W^\alpha$ is the derivative at $W$ in the
direction $V-W$,
\be
 \left.\frac{d}{dt}\tr\!\left[(W+t(V-W))^\alpha\right]\right|_{t=0^+}
 =\alpha\tr[W^{\alpha-1}(V-W)].
\ee
Subtracting this term gives the Bregman divergence associated with
$V\mapsto\tr V^\alpha$,
\be
 B_\alpha(V,W)=\tr V^\alpha-\tr W^\alpha
                  -\alpha\tr[W^{\alpha-1}(V-W)].
\ee
Its homogeneity is $B_\alpha(tV,tW)=t^\alpha B_\alpha(V,W)$ for $t\ge0$.
To bound one replacement, we will require the inequality
\be\label{eq:review-shift}
 B_\alpha(V+C,W+C)\le B_\alpha(V,W),\qquad V,W,C\ge0 .
\ee
By~\cite[Eq.~(5) and Theorem~3]{PitrikVirosztek2015}, $B_\alpha$ is
jointly convex on positive definite matrices. Indeed, the second
derivative of $x^\alpha$ is $\alpha(\alpha-1)x^{\alpha-2}$, which is
operator convex and scalar nonincreasing for $1<\alpha\le2$.
The trace formula defining $B_\alpha$ is continuous on positive
semidefinite matrices, giving joint convexity there as well.
For $0<t<1$, apply it to $(V,W)$ and $(C/t,C/t)$ with coefficients
$1-t$ and $t$. This gives
\be
 B_\alpha((1-t)V+C,(1-t)W+C)
 \le (1-t)B_\alpha(V,W)+tB_\alpha(C/t,C/t)=(1-t)B_\alpha(V,W).
\ee
Letting $t\downarrow0$ proves~\eqref{eq:review-shift}.

In the $i$th replacement the unchanged part is
\be
 C_i=\sum_{j<i}p_jX_j+\sum_{j>i}p_jY .
\ee
The sum changes from $C_i+p_iY$ to $C_i+p_iX_i$. Every $X_j$ occurring
in $C_i$ has $j\ne i$ and thus has the factor $\sigma_{A_i}^{1/\alpha}$
in~\eqref{eq:split-sandwiched}. So does $Y$. Consequently both
$C_i+p_iY$ and $Y$ have the form $W\otimes\sigma_{A_i}^{1/\alpha}$
for a positive semidefinite $W$ on the other systems. Applying
\eqref{eq:split-slot-cancel} to each of them gives
\be
 \tr[(C_i+p_iY)^{\alpha-1}(X_i-Y)]=0,\qquad
 \tr[Y^{\alpha-1}(X_i-Y)]=0 .
\ee
The first equality removes the linear term in the change from
$C_i+p_iY$ to $C_i+p_iX_i$. The second gives
$B_\alpha(X_i,Y)=\tr X_i^\alpha-\tr Y^\alpha=a-b$. Thus
\be
 \tr[(C_i+p_iX_i)^\alpha]-\tr[(C_i+p_iY)^\alpha]
 =B_\alpha(C_i+p_iX_i,C_i+p_iY)\le B_\alpha(p_iX_i,p_iY)=p_i^\alpha(a-b),
\ee
where the inequality is~\eqref{eq:review-shift} with
$(V,W,C)=(p_iX_i,p_iY,C_i)$. Summing the increments gives
\be\label{eq:split-excess-upper}
 \Power_\alpha(\tau_{RA^n}(\rho)\|\eta)-b
 =\tr X^\alpha-\tr Y^\alpha=\sum_{i=1}^n\bigl(\tr[(C_i+p_iX_i)^\alpha]
                      -\tr[(C_i+p_iY)^\alpha]\bigr)
 \le \|\p\|_\alpha^\alpha(a-b).
\ee
At $\alpha=2$, $B_2(V,W)=\tr[(V-W)^2]$, so adding the same $C$ to
both arguments leaves $B_2$ unchanged. The only inequality in estimating
the increments, \eqref{eq:review-shift}, is therefore an equality for
every input. This gives the stated equality at order two.

\smallskip\noindent\emph{Sharpness with $\sigma_A=\rho_A$.}
We now construct states for the prescribed $a,b$. We take
$\sigma_A=\u_A$ and use two types of input on $A$. One is $\u_A$,
which gives the same split output as its reference. The others are
the basis states $\Pi_j=\ket{j}\!\bra{j}_A$, $1\le j\le d=|A|$.
Since $\u_A=I_A/d$ and $\Pi_j$ is a rank-one projector,
$\Power_\alpha(\Pi_j\|\u_A)=d^{\alpha-1}\tr\Pi_j^\alpha=d^{\alpha-1}$.
Their uniform mixture is $\u_A$. We can therefore vary the total
probability $t$ of using these basis states and keep $\rho_A=\sigma_A$.

Explicitly, let $R$ have orthonormal basis $\ket{0},\ket{1},\ldots,\ket{d},\ket{\perp}$.
Record the choice of input on $A$ in $R$ by setting
\be\label{eq:split-sharp-state}
 \rho_{RA}=(1-t)\ket{0}\!\bra{0}_R\otimes\u_A
       +\frac{t}{d}\sum_{j=1}^d \ket{j}\!\bra{j}_R\otimes\Pi_j .
\ee
Here $t$ is the probability of preparing one of the basis states. The probabilities $p_i$ still specify the position of the input in
the convex split. Tracing~\eqref{eq:split-sharp-state} over $A$ and
over $R$, respectively, gives
\ba
 \rho_R&=(1-t)\ket{0}\!\bra{0}_R
       +\frac{t}{d}\sum_{j=1}^d\ket{j}\!\bra{j}_R,\\
 \rho_A&=(1-t)\u_A+\frac{t}{d}\sum_{j=1}^d\Pi_j=\u_A .
\ea
The vector $\ket{\perp}$ will let us prescribe
$\Power_\alpha(\rho_R\|\omega_R)=b$ independently of $t$.
Put the fraction $b^{1/(1-\alpha)}$ of the reference on $\rho_R$:
\be
 \omega_R=b^{1/(1-\alpha)}\rho_R+
            \bigl(1-b^{1/(1-\alpha)}\bigr)\ket{\perp}\!\bra{\perp}_R .
\ee
Since $b\ge1$, this is a state for every $t\in[0,1]$. Since the states and their references are diagonal in the chosen
product basis, direct substitution into~\eqref{eq:def:power} gives
\ba\label{eq:split-sharp-inputs}
 \Power_\alpha(\rho_R\|\omega_R)&=b,\\
 \Power_\alpha(\rho_{RA}\|\omega_R\otimes\u_A)
 &=b[(1-t)+td^{\alpha-1}].
\ea
For each $d\ge2$ with $d^{\alpha-1}\ge a/b$, choose
\be
 t=\frac{a/b-1}{d^{\alpha-1}-1}.
\ee
Then $0\le t\le1$ and $bt(d^{\alpha-1}-1)=a-b$, so the second line
of~\eqref{eq:split-sharp-inputs} equals $a$.
For the chosen $\rho$ we obtain
\be
 \tau_{RA^n}(\rho)
 = (1-t)\ket{0}\!\bra{0}_R\otimes\u_A^{\otimes n}+\frac{t}{d}\sum_{j=1}^d\ket{j}\!\bra{j}_R\otimes
   \left(\sum_{i=1}^n p_i\,(\Pi_j)_{A_i}
                   \otimes\bigotimes_{\ell\ne i}\u_{A_\ell}\right).
\ee

For this construction the output reference is
$\eta=\omega_R\otimes\u_A^{\otimes n}$. Substitution of the split state above into~\eqref{eq:def:power} gives
\ba
 \Power_\alpha\!\left(\tau_{RA^n}(\rho)\,\middle\|\,\eta\right)
 &=b(1-t)+\frac{bt}{d}\sum_{j=1}^d d^{n(\alpha-1)}
   \tr\!\left[
     \left(\sum_{i=1}^n p_i\,(\Pi_j)_{A_i}
                  \otimes\bigotimes_{\ell\ne i}\u_{A_\ell}\right)^\alpha
   \right].
\ea

For each fixed $j$, all the summands inside the parentheses are
diagonal in the same product basis. On each diagonal entry we may
therefore apply the scalar inequality
$(\sum_i x_i)^\alpha\ge\sum_i x_i^\alpha$ for $x_i\ge0$.
Taking the trace and using $\tr[\Pi_j^\alpha]=1$ and
$\tr[\u_A^\alpha]=d^{1-\alpha}$ yields
\ba
 \Power_\alpha\!\left(\tau_{RA^n}(\rho)\,\middle\|\,\eta\right)
 &\ge b(1-t)+\frac{bt}{d}\sum_{j=1}^d d^{n(\alpha-1)}
       \sum_{i=1}^n p_i^\alpha
       \bigl(\tr\Pi_j^\alpha\bigr)\bigl(\tr\u_A^\alpha\bigr)^{n-1}\\
 &=b(1-t)+bt\,d^{\alpha-1}\|\p\|_\alpha^\alpha\\
 &=b+\|\p\|_\alpha^\alpha(a-b)-bt(1-\|\p\|_\alpha^\alpha),
\ea
where the last equality uses $bt(d^{\alpha-1}-1)=a-b$.

Combining this lower bound with~\eqref{eq:split-excess-upper} gives
\ba
 0&\le b+\|\p\|_\alpha^\alpha(a-b)
       -\Power_\alpha\!\left(\tau_{RA^n}(\rho)\,\middle\|\,\eta\right)\\
  &\le bt(1-\|\p\|_\alpha^\alpha)
   =\frac{(a-b)(1-\|\p\|_\alpha^\alpha)}{d^{\alpha-1}-1}
   \longrightarrow 0\qquad(d\to\infty).
\ea
At each such $d$, the two input quantities equal $a$ and $b$ exactly
and $\rho_A=\sigma_A=\u_A$. Thus the supremum
in~\eqref{eq:review-envelope} has the stated value also under the
constraint $\sigma_A=\rho_A$. When $a=b$, the choice $t=0$ already
gives equality.
\end{proof}

\subsection{Channels with a replacer component (Proposition~\ref{prop:review-replacer})}\label{app:sharp-replacer}
\begin{proof}
\emph{Obtaining the output from a convex split.}
To apply Theorem~\ref{th:review-split} to the first line
of~\eqref{eq:replacer-powers}, we seek a convex split from which
that state can be obtained by a channel. In a convex split with
filler $\u_A$, keep only the first position. Placing the input
in that position leaves $\rho_{RA}$ there. Placing it anywhere
else leaves $\rho_R\otimes\u_A$. Giving the first position
probability $\lambda$ therefore produces the two coefficients we need.

Explicitly, take an integer $m\ge1$ and form the split state
$\tau_{RA^{m+1}}(\rho)$ of~\eqref{eq:intro:convex_split_state} with
\be\label{eq:replacer-weights}
 \sigma_A=\u_A,\qquad p_1=\lambda,\qquad
 p_2=\cdots=p_{m+1}=\frac{1-\lambda}{m}.
\ee
For the term $\tau^i_{RA^{m+1}}(\rho)$ with the input in position $i$,
tracing over positions $2,\ldots,m+1$ gives
\be
 \tr_{A_2\cdots A_{m+1}}\tau^i_{RA^{m+1}}(\rho)
 =
 \begin{cases}
 \rho_{RA_1}, & i=1,\\
 \rho_R\otimes\u_{A_1}, & i\ne1 .
 \end{cases}
\ee
Summing
with the probabilities in~\eqref{eq:replacer-weights} gives
\be\label{eq:replacer-retained}
 \tr_{A_2\cdots A_{m+1}}\tau_{RA^{m+1}}(\rho)
   =\lambda\rho_{RA_1}+(1-\lambda)\rho_R\otimes\u_{A_1}.
\ee
Identify $A_1$ with $A$ and apply $U$ followed by $\mathcal N$.
By $\mathcal N(U\u_AU^*)=\tau_B$, the image of~\eqref{eq:replacer-retained}
is $\lambda\mathcal N_{A\to B}(U_A\rho_{RA}U_A^*)
+(1-\lambda)\rho_R\otimes\tau_B$, exactly the channel output
in~\eqref{eq:replacer-powers}. The same partial trace sends
$\omega_R\otimes\u_A^{\otimes(m+1)}$ to $\omega_R\otimes\u_A$,
which $U$ and $\mathcal N$ send to $\omega_R\otimes\tau_B$.
Data processing therefore gives the first
inequality below. The second is the upper bound in
Theorem~\ref{th:review-split} applied with $\sigma_A=\u_A$ and the
probabilities~\eqref{eq:replacer-weights}. Together they give
\ba\label{eq:replacer-finite-m}
 &\Power_\alpha\!\left(\mE_{A\to B}(U_A\rho_{RA}U_A^*)
                \,\middle\|\,\omega_R\otimes\tau_B\right)\le \Power_\alpha\!\left(\tau_{RA^{m+1}}(\rho)
                \,\middle\|\,\omega_R\otimes\u_A^{\otimes(m+1)}\right)\\
 &\quad\le \Power_\alpha(\rho_R\|\omega_R)
   +\big[\lambda^\alpha+(1-\lambda)^\alpha m^{1-\alpha}\big]
    \big[\Power_\alpha(\rho_{RA}\|\omega_R\otimes\u_A)
                           -\Power_\alpha(\rho_R\|\omega_R)\big].
\ea
The channel output in the first line
is independent of $m$. Letting $m\to\infty$ removes the term
$(1-\lambda)^\alpha m^{1-\alpha}$ since $\alpha>1$.
Collecting the two contributions to $\Power_\alpha(\rho_R\|\omega_R)$
gives~\eqref{eq:replacer-upper}. The restriction $\alpha\le2$ comes
from Theorem~\ref{th:review-split}. Taking $U=I_A$ gives the required upper bound in~\eqref{eq:replacer-sup}.
Integrating gives the upper bound in~\eqref{eq:replacer-haar}.

\smallskip\noindent\emph{Choosing channels whose smallest coefficient is
$\lambda$.} We next construct examples approaching the upper bound for
the prescribed $a,b,\lambda$. We first choose a channel for which, at every input, the output
quantity is independent of $U$. Its Haar average then equals its value
at $U=I_A$.

To check the smallest coefficient, write
$\tau_{\tA B}=\mE_{A\to B}(\Phi_{\tA A})$ for the normalized Choi
state of a channel. The replacer has Choi state $\u_{\tA}\otimes\tau_B$.
A probability $r\in[0,1]$ for applying this replacer is admissible
precisely when
\be\label{eq:replacer-choi}
 \tau_{\tA B}-r\,\u_{\tA}\otimes\tau_B\ge0 .
\ee
Indeed, for $r<1$ this difference divided by $1-r$ is the Choi operator
of $(\mE-r\mathcal R_{\tau_B})/(1-r)$. That map is trace preserving
and sends $\u_A$ to $\tau_B$. The Choi criterion
says that the map is completely positive exactly
when~\eqref{eq:replacer-choi} holds. For $r=1$ the difference has trace
zero, so positivity is equivalent to equality of the two Choi states
and hence to $\mE=\mathcal R_{\tau_B}$. Since the coefficient of the
other channel is $1-r$, we obtain\footnote{This is the Choi comparison for a replacer with prescribed output
$\tau_B$ in the quantum Doeblin coefficient construction; see Equations~(3.25) and (6.22) in~\cite{GeorgeDoeblin}.}
\be\label{eq:replacer-min}
 \lambda_{\min}(\mE)
 =1-\max\{r\in[0,1]:\tau_{\tA B}\ge r\,\u_{\tA}\otimes\tau_B\}.
\ee

For any $d=|A|\ge2$, take $B=A$ and $\mathcal N=\id_A$. Then the channel
and its Choi state are
\be\label{eq:replacer-example}
 \mE(X)=(1-\lambda)(\tr X)\u_A+\lambda X,\qquad
 \tau_{\tA A}=(1-\lambda)I_{\tA A}/d^2+\lambda\Phi_{\tA A}.
\ee
Here $\tau_B=\mE(\u_A)=\u_A$. The eigenvalues of the difference
in~\eqref{eq:replacer-choi} are $(1-\lambda-r)/d^2$ on the
orthogonal complement of $\ket{\Phi}$ and $(1-\lambda-r)/d^2+\lambda$
on $\ket{\Phi}$. The smallest eigenvalue is \((1-\lambda-r)/d^2\), so the largest admissible
$r$ is $1-\lambda$, proving $\lambda_{\min}(\mE)=\lambda$.
Also, $\mE(UXU^*)=U\mE(X)U^*$ by~\eqref{eq:replacer-example},
and $U_A(\omega_R\otimes\u_A)U_A^*=\omega_R\otimes\u_A$.
Unitary invariance of $\Power_\alpha$ gives
\be\label{eq:replacer-covariance}
 \Power_\alpha\!\left(\mE_{A\to A}(U_A\rho_{RA}U_A^*)
                 \,\middle\|\,\omega_R\otimes\u_A\right)=\Power_\alpha\!\left(U_A\mE_{A\to A}(\rho_{RA})U_A^*
                 \,\middle\|\,U_A(\omega_R\otimes\u_A)U_A^*\right)
 =\Power_\alpha\!\left(\mE_{A\to A}(\rho_{RA})
                 \,\middle\|\,\omega_R\otimes\u_A\right).
\ee
We may therefore compute the output at $U=I_A$ throughout the construction.

\smallskip\noindent\emph{Choosing $\rho, \omega$ for given $a \geq  b \geq 1$.}
We use two inputs on $A$. One is $\u_A$, with $\Power_\alpha(\u_A \| \u_A) = 1$. At the other extreme, let $\Pi_1=\ket{1}\!\bra{1}_A$, which gives $\Power_\alpha(\Pi_1\|\u_A)=d^{\alpha - 1}$.
We now choose how often to use each input and record the choice in $R$.
Take three orthonormal vectors $\ket{0},\ket{1},\ket{2}$ spanning $R$.
For $0\le t\le1$, prepare the state
\ba\label{eq:replacer-flag}
 \rho_{RA}&=(1-t)\ket{0}\!\bra{0}_R\otimes\u_A
                 +t\ket{1}\!\bra{1}_R\otimes\Pi_1,\\
 \rho_R&=(1-t)\ket{0}\!\bra{0}_R+t\ket{1}\!\bra{1}_R .
\ea
The third vector will let us prescribe
$\Power_\alpha(\rho_R\|\omega_R)=b$ independently of $t$.
Put the fraction $b^{1/(1-\alpha)}$ of the reference on $\rho_R$:
\be\label{eq:replacer-reference}
 \omega_R=b^{1/(1-\alpha)}\rho_R+(1-b^{1/(1-\alpha)})\ket{2}\!\bra{2}_R,\qquad 0<b^{1/(1-\alpha)}\le1 .
\ee
Since the states and their references are diagonal in the chosen
product basis, direct substitution into~\eqref{eq:def:power} gives
\ba\label{eq:replacer-t}
 \Power_\alpha(\rho_R\|\omega_R)&=b,\\
 \Power_\alpha(\rho_{RA}\|\omega_R\otimes\u_A)
       &=b\big[(1-t)+td^{\alpha - 1}\big].
\ea
For every $d\ge2$ with $d^{\alpha - 1}\ge a/b$, choose
\be\label{eq:replacer-choice-t}
 t=\frac{a/b-1}{d^{\alpha - 1}-1}.
\ee
Then $0\le t\le1$ and the second line of~\eqref{eq:replacer-t} is
exactly $a$. In particular, every $d$ used below gives an admissible
instance of~\eqref{eq:replacer-sup}.

\smallskip\noindent\emph{Approaching the right-hand side of \eqref{eq:replacer-sup}.}
For the chosen $\mE$
\be
\mE_{A\to A}(\rho_{RA}) = (1-t)\ket{0}\!\bra{0}_R\otimes\u_A
                 +t\ket{1}\!\bra{1}_R\otimes((1-\lambda)\u_A + \lambda\Pi_1).
\ee
Direct computations via \eqref{eq:def:power} show 
\ba\label{eq:replacer-output-lower}
 \Power_\alpha\!\left(\mE_{A\to A}(\rho_{RA})\,\middle\|\,
                            \omega_R\otimes\u_A\right)
 &=b\big[(1-t)+t\tr[\u_A^{1-\alpha} \bigl((1-\lambda)\u_A + \lambda \Pi_1\bigr)^\alpha]\big]\\
 &=  b\big[(1-t)+td^{\alpha - 1} \!\left[
   \left(\lambda+\frac{1-\lambda}{d}\right)^\alpha
       +(d-1)\left(\frac{1-\lambda}{d}\right)^\alpha\right]\big]\\
       &\ge
 b\big[(1-t)+t d^{\alpha - 1} \lambda^\alpha\big]=b+\lambda^\alpha(a-b)-bt(1-\lambda^\alpha),
\ea
where the operator $(1-\lambda)\u_A+\lambda\Pi_1$ in the first line has eigenvalue
$\lambda+(1-\lambda)/d$ on $\ket{1}$ and $(1-\lambda)/d$
on its orthogonal complement.
The last equality uses $bt(d^{\alpha - 1}-1)=a-b$.
Combining this estimate with~\eqref{eq:replacer-upper} at $U=I_A$
gives the following bound on the gap.
\be\label{eq:replacer-gap}
 0\le b+\lambda^\alpha(a-b)
       -\Power_\alpha\!\left(\mE_{A\to A}(\rho_{RA})\,\middle\|\,
                             \omega_R\otimes\u_A\right)\le bt(1-\lambda^\alpha)= \frac{(a-b)(1-\lambda^\alpha)}{d^{\alpha - 1}-1}
       \longrightarrow 0\qquad(d\to\infty).
\ee
Thus the output approaches
the right-hand side of~\eqref{eq:replacer-sup}. By
\eqref{eq:replacer-covariance} the Haar average has exactly the same
value as this output quantity at each $d$, proving its sharpness as well.

If $a=b$, then~\eqref{eq:replacer-gap} already gives equality.
At $\alpha=2$ the same examples attain the supremum in finite dimension
for every $a\ge b$. Indeed, the second line of~\eqref{eq:replacer-output-lower}
now gives
\be
  \Power_2\!\left(\mE_{A\to A}(\rho_{RA})\,\middle\|\,      \omega_R\otimes\u_A\right)=b[(1-t)+t(d\lambda^2+2\lambda(1-\lambda)+(1-\lambda)^2)] = b[1+t\lambda^2(d-1)]=b+\lambda^2(a-b),
\ee
as claimed.
\end{proof}

\section{Derivations of the trace-distance bounds}\label{app:distance-proofs}

\subsection{The measured quadratic form and smooth decoupling}\label{app:distance-decoupling}
For a state $\sigma\in\md(S)$, set
\be\label{eq:measured_regularization}
\sigma_\delta\eqdef
\frac{\sigma+\delta I_S}{1+\delta|S|},
\qquad \delta>0.
\ee
Then $\sigma_\delta$ is a strictly positive state converging to $\sigma$.
In an eigenbasis $\sigma=\sum_i q_i|i\rangle\langle i|$, the spectral
formula~\eqref{eq:QM:spectral} gives, for every $Y\in\herm(S)$,
\be\label{eq:measured_regularization_limit}
\QMg(Y\|\sigma_\delta)
=2(1+\delta|S|)\sum_{i,j}
\frac{|\langle i|Y|j\rangle|^2}{q_i+q_j+2\delta}
\ \longrightarrow\ \QMsup(Y\|\sigma).
\ee
Here and below such limits are understood in the extended-real sense.
In particular, the limit is finite precisely when
$\Pi_{\ker(\sigma)}Y\Pi_{\ker(\sigma)}=0$; in that case it equals
$2\sum_{q_i+q_j>0}|\langle i|Y|j\rangle|^2/(q_i+q_j)$.
The same formula also shows that
\be\label{eq:measured_regularization_bound}
\QMg(Y\|\sigma_\delta)
\leq (1+\delta|S|)\QMsup(Y\|\sigma).
\ee
For product references, regularizing each factor gives the analogous
convergence, as is seen in the product eigenbasis. These observations
will allow us to take limits for each fixed Hermitian operator before
performing the smoothing optimization.

\medskip

We now prove the trace-norm bound~\eqref{eq:trace_QM}, by using the spectral projections of $Y$ as measurement effects. For $Y=0$ both sides vanish. Assume $Y\ne0$, and let $Y_+$ and $Y_-$ be the positive and negative parts of the Hermitian $Y$. Since
$\tr[Y]=0$,
\be
\tr[Y_+]=\tr[Y_-]=\frac12\|Y\|_1.
\ee
Applying in~\eqref{eq:A:mindef} the POVM $\mE$ whose elements are the support
projections $P_\pm$ of $Y_\pm$ together with the complementary
projection $I - P_+ - P_-$, and using the AM--HM inequality, we obtain
\be\label{eq:proof:trace_QM}
\QMsup(Y\|\sigma) \geq \Q_2(\mE(Y)\|\mE(\sigma)) \geq \frac{1}{4}\|Y\|_1^2\left(\frac{1}{s_+} + \frac{1}{s_-}\right) \geq \frac{1}{4}\|Y\|_1^2\frac{4}{s_+ + s_-}\geq \|Y\|_1^2,
\ee
where $s_\pm \eqdef \tr[\sigma P_\pm]$. If one of $s_\pm$ vanishes, the corresponding classical quadratic
quantity is infinite and the inequality is trivial. 

\medskip
We now derive~\eqref{eq:centered_QM_exact}. Fix $X\in\herm(RA)$ and assume first that $\omega_{RB}>0$. Recall from~\eqref{eq:decoupling_deviation} that $Z_U(X)=\mE_{A\to B}(U_{\!A}X_{RA}U_{\!A}^*)
-X_R\otimes\tau_B$.
Expanding the quadratic form, we find
\ba\label{eq:centered_QM}
\int_{\mfu(A)}dU\,
\QMg(Z_U(X)\|\omega_{RB})
&=\int_{\mfu(A)}dU\,
\QMg\!\left(\mE_{A\to B}(U_{\!A}X_{RA}U_{\!A}^*)\big\|\omega_{RB}\right)
\\
&\quad-\QMg(X_R\otimes\tau_B\|\omega_{RB}).
\ea
Indeed, expanding the quadratic form of
$Z_U( X)=\mathcal E(U_A X_{RA}U_A^*)
- X_R\otimes\tau_B$, and using the symmetry
and bilinearity of the associated form \eqref{eq:bilinear}, we find that the
two cross terms combine into
\be
-2\mB_{\omega_{RB}}\left(
\int dU\,\mathcal E(U_A X_{RA}U_A^*),
X_R\otimes\tau_B
\right).
\ee
By~\eqref{eq:decoupling_deviation_average}, this equals
$-2\QMg( X_R\otimes\tau_B\|
\omega_{RB})$, giving~\eqref{eq:centered_QM}. Applying Theorem~\ref{thmchi2} to the difference in~\eqref{eq:centered_QM} gives~\eqref{eq:centered_QM_exact}. For singular $\omega_{RB}$ we use the regularized difference in~\eqref{eq:general_V_regularization}.

\subsection{The partial-trace channel}\label{app:partial-trace}

Let $A=A_1A_2$, $|A_1|>1$, and take $\mE=\tr_{A_2}$, whose Choi state is given in~\eqref{eq:partial_trace_choi}. First take $\sigma_R\in\md(R)$ to be strictly positive and set
$\omega_{RB}=\sigma_R\otimes \u_B$.
Partial multiplicativity, together with
$\QMg(\Phi_{A_1B}\|\u_{A_1}\otimes \u_B)=|A_1|^2$, gives
\ba
\kappa_1^\M(X,\sigma_R\otimes \u_B)
&=(|A_1|^2-1)\QMg(X_{RA}\|\sigma_R\otimes \u_A),\\
\kappa_2^\M(X,\sigma_R\otimes \u_B)
&=(|A_1|^2-1)\QMg(X_R\|\sigma_R).
\ea
The expansion of the
quadratic form also gives
\be\label{eq:partial_trace_centering}
\QMg(X_{RA}-X_R\otimes \u_A\|\sigma_R\otimes \u_A)
=\QMg(X_{RA}\|\sigma_R\otimes \u_A)
-\QMg(X_R\|\sigma_R).
\ee
It follows that
\be\label{eq:partial_trace_V}
V_{\tr_{A_2}}(X\|\sigma_R\otimes \u_B)
=\frac{|A_1|^2-1}{|A|^2-1}
\QMsup(X_{RA}-X_R\otimes \u_A\|\sigma_R\otimes \u_A).
\ee
This identity extends to every $\sigma_R\in\md(R)$ and every
$X_{RA}\in\herm(RA)$: replace $\sigma_R$ by $\sigma_{R,\delta}$,
apply the full-rank identity, and let $\delta\downarrow0$.
On the right use~\eqref{eq:measured_regularization_limit} with the
fixed factor $\u_A$; on the left use the same monotone-convergence
argument as in~\eqref{eq:general_V_regularization}.
If $\QMsup(X_{RA}\|\sigma_R\otimes \u_A)<\infty$, then
\eqref{eq:partial_trace_centering} likewise extends with both
quadratic quantities replaced by their measured versions.
The marginal quantity is finite by data processing under $\tr_A$; see Appendix~\ref{App1:min}.
The centered expression in~\eqref{eq:partial_trace_V} remains
well defined even when the separate terms would both be infinite.

Combining~\eqref{eq:partial_trace_V} with
\eqref{eq:trace_decoupling_unsmoothed} gives the centered
Hermitian-input estimate of~\cite[Theorem~17]{RegulaTomamichel2026},
for every reference state $\sigma_R$. Taking the infimum over the smoothing candidates gives
\be\label{eq:partial_trace_smoothed_V}
V_{\tr_{A_2}}^\varepsilon(\rho\|\sigma_R\otimes \u_B)
=\frac{|A_1|^2-1}{|A|^2-1}
\inf_{\substack{X\in\herm(RA),\\ X\leq\rho, \quad \|\rho-X\|_+\leq \varepsilon}}
\QMsup(X_{RA}-X_R\otimes \u_A\|\sigma_R\otimes \u_A).
\ee
For each candidate with finite
$\QMsup(X_{RA}\|\sigma_R\otimes \u_A)$,
discarding the nonnegative marginal term in
\eqref{eq:partial_trace_centering} bounds the centered quantity
by the uncentered one. Taking the infimum and
using~\eqref{eq:RT_Hermitian_smoothing}, we obtain
\ba\label{eq:partial_trace_V_bound}
V_{\tr_{A_2}}^\varepsilon(\rho\|\sigma_R\otimes \u_B)
&\leq\frac{|A_1|^2-1}{|A|^2-1}
\Q_2^{\varepsilon,\M}(\rho_{RA}\|\sigma_R\otimes \u_A)\\
&=\frac{|A|(|A_1|^2-1)}{|A|^2-1}
\Q_2^{\varepsilon,\M}(\rho_{RA}\|\sigma_R\otimes I_A).
\ea
If the smooth quantity is infinite, the inequality is immediate.
Thus~\eqref{eq:partial_trace_V_bound} holds for every $\rho_{RA}$ and
$\sigma_R$, without a support assumption on the input state.
Substitution into~\eqref{eq:general_smoothed_trace_decoupling} yields
\begin{myt}{}
\be\label{eq:app:partial_trace_smoothed}
\int_{\mfu(A)}dU\,\frac12
\left\|\tr_{A_2}(U_{\!A}\rho_{RA}U_{\!A}^*)
-\rho_R\otimes \u_B\right\|_1
\leq\varepsilon+\frac12
\sqrt{\frac{|A|(|A_1|^2-1)}{|A|^2-1}
\Q_2^{\varepsilon,\M}(\rho_{RA}\|\sigma_R\otimes I_A)}.
\ee
\end{myt}
Finally,
\be\label{eq:RT_dimension_relaxation}
\frac{|A|(|A_1|^2-1)}{|A|^2-1}\leq\frac{|A_1|}{|A_2|},
\ee
so that
\begin{myt}{}
\be\label{eq:RT_decoupling_recovered}
\int_{\mfu(A)}dU\,\frac12
\left\|\tr_{A_2}(U_{\!A}\rho_{RA}U_{\!A}^*)
-\rho_R\otimes \u_B\right\|_1\leq\varepsilon+\frac12
\sqrt{\frac{|A_1|}{|A_2|}
\Q_2^{\varepsilon,\M}(\rho_{RA}\|\sigma_R\otimes I_A)}.
\ee
\end{myt}
Equation~\eqref{eq:RT_decoupling_recovered} is the first inequality
in~\cite[Theorem~17, Eq.~(119)]{RegulaTomamichel2026}.
Before the relaxation~\eqref{eq:RT_dimension_relaxation},
\eqref{eq:app:partial_trace_smoothed} retains the coefficient $|A|(|A_1|^2-1)/(|A|^2-1)$. The centered expression is given in~\eqref{eq:partial_trace_smoothed_V}.

\subsection{Proof of Corollary \ref{cor:renyi-transfer}}\label{app:distance-transfer}
For $1<\alpha<2$, put
\be
 r_\alpha=\frac{2-\alpha}{\alpha-1},\qquad
 K_\alpha=
 \left(\frac{2-\alpha}{\alpha}\right)^{r_\alpha}
 \left(\frac{2(\alpha-1)}{\alpha}\right)^2.
\ee
Exponentiating the measured collision bound of Regula and
Tomamichel~\cite[Lemma~11, Eq.~(78)]{RegulaTomamichel2026} gives the
following estimate for $0<\varepsilon<1$. It also holds for nonzero
$\eta$ of arbitrary trace, since both sides scale by $s^{-1}$ when $\eta$ is replaced by $s\eta$, $s>0$. See also Gour's bound for subnormalized smoothing~\cite[Theorem~5 and Eq.~(6)]{GourUniversal2026}.
\begin{equation}\label{eq:smooth-renyi-conversion}
 \Q_2^{\varepsilon,\M}(\rho\|\eta)
 \leq K_\alpha\,\varepsilon^{-r_\alpha}
 2^{D_\alpha^\M(\rho\|\eta)}.
\end{equation}

To prove Corollary~\ref{cor:renyi-transfer}, first fix $1<\alpha<2$ and assume that
$D_\alpha^\M(\rho\|\eta)<\infty$.
Substituting~\eqref{eq:smooth-renyi-conversion} into \eqref{eq:original_bound} yields
\be\label{eq:smooth-renyi-conversion_for_T}
 T_0\leq
 \varepsilon+
 \frac12\sqrt{cK_\alpha
 2^{D_\alpha^\M(\rho\|\eta)}}
 \,\varepsilon^{-r_\alpha/2}.
\ee

The right-hand side is strictly convex in $\varepsilon>0$. Differentiating with respect to $\varepsilon$ and setting the derivative to zero gives the unique minimizer
\be
\varepsilon_*=
 \frac{2-\alpha}{\alpha}\,b,\qquad
 b:=\left(
 \frac{c\,2^{D_\alpha^\M(\rho\|\eta)}}{4}
 \right)^{(\alpha-1)/\alpha}.
\ee
Moreover, direct computations show that the minimum is 
\be
 \frac{2-\alpha}{\alpha}\,b + \frac{2(\alpha-1)}{\alpha}b = b.
\ee

If $b<1$, then
$0<\varepsilon_*<(2-\alpha)/\alpha<1$,
so this choice is admissible. If $b\geq1$, the trivial
bound $T_0\leq1$ is sufficient.

At $\alpha=2$, taking $\varepsilon=0$ in the original
bound \eqref{eq:original_bound} gives
$T_0\leq\frac12\sqrt{c\,2^{D_2^\M(\rho\|\eta)}}$. An infinite divergence yields only the trivial bound.
Thus, for every $1<\alpha\leq2$ the bound \eqref{eq:renyi-transfer} holds.

\subsection{Product-reference estimate for general channels}\label{app:mixed-product}
We derive a factorized upper bound on the averaged measured quadratic form
$V_{\mE}(X\|\omega_R\otimes\tau_B)$ defined in~\eqref{eq:general_V}.
The essential step is to express the difference of quadratic quantities
appearing in~\eqref{eq:centered_QM_exact} as the quadratic form of a
\emph{tensor product of two centered operators}. We can then estimate that
tensor product using the measured quadratic form on the input and the Petz
quadratic form on the channel.

\smallskip\noindent\emph{Step 1: A mixed tensor-product inequality.}
Let $S>0$, $W>0$ and let $Y,Z$ be Hermitian operators on the respective
spaces. We claim that
\begin{equation}\label{eq:mixed-tensor}
 \QMsup(Y\otimes Z\|S\otimes W)
 \leq \QMsup(Y\|S)\,\Q_2^{(g_P)}(Z\|W).
\end{equation}
To prove it, choose eigenbases
$S=\sum_i s_i|i\rangle\langle i|$ and
$W=\sum_k w_k|k\rangle\langle k|$, with $s_i,w_k>0$.
The measured spectral formula~\eqref{eq:A:closed} gives
\ba
 \QMsup(Y\otimes Z\|S\otimes W)
 &=\sum_{i,j,k,l}\frac{2|Y_{ij}|^2|Z_{kl}|^2}
 {s_iw_k+s_jw_l},\\
 \QMsup(Y\|S)&=\sum_{i,j}\frac{2|Y_{ij}|^2}{s_i+s_j}.
\ea
For the Petz form, Hermiticity of $Z$ gives
\be
 \Q_2^{(g_P)}(Z\|W)
 =\tr[Z^2W^{-1}]
 =\sum_{k,l}\frac{|Z_{kl}|^2}{w_k}=\sum_{k,l}\frac{w_k+w_l}{2w_kw_l}|Z_{kl}|^2.
\ee
Fix $i,j,k,l$ and write $s=s_i$, $t=s_j$,
$e=w_k$ and $f=w_l$. Since $|Z_{kl}|^2=|Z_{lk}|^2$,
symmetrizing the coefficient of the left-hand side under $k\leftrightarrow l$
reduces~\eqref{eq:mixed-tensor} to the scalar inequality
\be
 \frac{1}{se+tf}+\frac{1}{sf+te}
 \leq \frac{e+f}{(s+t)ef}.
\ee
Indeed, the left side equals
$(s+t)(e+f)/[(se+tf)(sf+te)]$, and the desired inequality is equivalent to
\be
 (se+tf)(sf+te)-(s+t)^2ef=st(e-f)^2\geq0.
\ee
Multiplying this scalar comparison by
$|Y_{ij}|^2|Z_{kl}|^2\geq0$ and summing proves~\eqref{eq:mixed-tensor}.
Notice that neither $Y$ nor $Z$ needs to be positive semidefinite.

\smallskip\noindent\emph{Step 2: Reference operators and centered inputs.}
Let $\mE_{A\to B}$ be a quantum channel with normalized
Choi state $\tau_{\tilde{A}B}$, and suppose $\omega_R>0$ is a density operator.
Here $\tilde{A}$ is a copy of $A$. We may assume $\tau_B>0$ on $B$ by replacing
$B$ with $\supp\tau_B$. To see that this does not change the channel output,
let $P$ be the projection onto $\ker\tau_B$. Then
$\tr[(I_{\tilde{A}}\otimes P)\tau_{\tilde{A}B}]=\tr[P\tau_B]=0$.
Since $\tau_{\tilde{A}B}\geq0$, it follows that
$\tau_{\tilde{A}B}$ is supported on $\tilde{A}\otimes\supp\tau_B$.
The Choi reconstruction formula therefore shows that every
$\mE(M)$ is supported on $\supp\tau_B$, even for an arbitrary
input operator $M$.

Define full-rank reference states
\be
 S:=\omega_R\otimes\u_A,\qquad
 W:=\u_{\tilde{A}}\otimes\tau_B,\qquad
 \Theta:=S\otimes W.
\ee
Given $X=X_{RA}\in\herm(RA)$, put
\be
 X_0:=X_R\otimes\u_A,\qquad Y:=X-X_0,
 \qquad\tau_0:=W,\qquad Z:=\tau_{\tilde{A}B}-\tau_0.
\ee
Thus $\tr_A Y=0$ and $\tr_{\tilde{A}}Z=0$. The centered operators are Hermitian,
though they need not be positive. The key quantity will be
$\QMsup(Y\otimes Z\|\Theta)$.

\smallskip\noindent\emph{Step 3: Centering is orthogonal for the quadratic form.}
Let $T$ and $C$ be finite-dimensional systems. For an arbitrary Hermitian operator
$H\in\herm(TC)$, define
\be
 \mP_C(H_{TC}):=(\tr_C H_{TC})\otimes\u_C.
\ee
This linear map satisfies $\mP_C^2=\mP_C$.  Consider a positive definite reference $\eta_T\otimes\u_C$. We now show that $\mP_C$ is an \emph{orthogonal}
projection with respect to the bilinear form $\mB_{\eta\otimes\u_C}$,
defined in~\eqref{eq:bilinear}. In fact, for Hermitian $H_{TC}$ and $K_T$,
property~\eqref{eq:mB_right} yields
\be\label{eq:proj-pairing-expanded}
 \mB_{\eta\otimes\u_C}
    (H_{TC},K_T\otimes\u_C)
 =\mB_{\eta}(\tr_C H_{TC},K_T).
\ee
Apply this with $K_T=\tr_C L_{TC}$ for $L \in \herm(TC)$ to obtain
\be
 \mB_{\eta\otimes\u_C}(H,\mP_C L)
 =\mB_{\eta}(\tr_C H,\tr_C L)
 =\mB_{\eta\otimes\u_C}(\mP_C H,L).
\ee
Consequently $\mP_C$ is self-adjoint with respect to $\mB$.
Together with $\mP_C^2=\mP_C$, this proves orthogonality. In particular,
for every Hermitian $H$,
\begin{equation}\label{eq:proj-pythagoras-expanded}
 \QMsup((I-\mP_C)H\|\eta\otimes\u_C)
 =\QMsup(H\|\eta\otimes\u_C)
  -\QMsup(\mP_C H\|\eta\otimes\u_C).
\end{equation}
All of these identities apply to the measured quadratic form, since for a
full-rank reference it is the member with $g=g_M$; see Lemma \ref{lem:A:min}.

On $RA\tilde{A}B$, apply this construction to subsystem $A$ and, separately, to
subsystem $\tilde{A}$, with respect to the common reference $\Theta$.
Write the corresponding projections as $\mP_A$ and $\mP_{\tilde{A}}$.
They commute, because they trace out different subsystems and insert their
independent maximally mixed states. Set $H:=X_{RA}\otimes\tau_{\tilde{A}B}$.
Then
\ba
 \mP_A H &= X_0\otimes\tau_{\tilde{A}B},&
 \mP_{\tilde{A}}H &= X\otimes\tau_0,\\
 \mP_A\mP_{\tilde{A}}H&=X_0\otimes\tau_0,&
 (I-\mP_A)(I-\mP_{\tilde{A}})H&=Y\otimes Z.
\ea
Applying~\eqref{eq:proj-pythagoras-expanded} successively to these two
commuting orthogonal projections gives the identity
\ba\label{eq:mixed-center-expanded}
 \QMsup(Y\otimes Z\|\Theta)
 ={}&\QMsup(X\otimes\tau_{\tilde{A}B}\|\Theta)
     -\QMsup(X_0\otimes\tau_{\tilde{A}B}\|\Theta)\\
 &-\QMsup(X\otimes\tau_0\|\Theta)
     +\QMsup(X_0\otimes\tau_0\|\Theta).
\ea

\smallskip\noindent\emph{Step 4: Connecting the centered tensor product to decoupling.}
Since $\u_A$, $\u_{\tilde{A}}$ and $\tau_B$ are density operators, common-factor
multiplicativity~\eqref{CF:multiplicativity} gives
\ba
 \QMsup(X_0\otimes\tau_{\tilde{A}B}\|\Theta)
 &=\QMsup(X_R\otimes\tau_{\tilde{A}B}\|
     \omega_R\otimes\u_{\tilde{A}}\otimes\tau_B),\\
 \QMsup(X\otimes\tau_0\|\Theta)
 &=\QMsup(X\|\omega_R\otimes\u_A),\\
 \QMsup(X_0\otimes\tau_0\|\Theta)
 &=\QMsup(X_R\|\omega_R).
\ea
Compare these with the quantities $\kappa_1^\M$ and $\kappa_2^\M$
from~\eqref{eq:centered_QM_exact}, with reference
$\omega_{RB}=\omega_R\otimes\tau_B$. The first and third terms of
\eqref{eq:mixed-center-expanded} form $\kappa_1^\M$, while the second and
fourth form $\kappa_2^\M$. Thus
\be
 \QMsup(Y\otimes Z\|\Theta)=\kappa_1^\M-\kappa_2^\M.
\ee
Because $\omega_R\otimes\tau_B$ is positive definite on the reduced
output space, the exact centered identity~\eqref{eq:centered_QM_exact}
applies, giving
\begin{equation}\label{eq:mixed-variance-identity-expanded}
 (|A|^2-1)V_{\mE}(X\|\omega_R\otimes\tau_B)
 =\QMsup(Y\otimes Z\|S\otimes W).
\end{equation}

\smallskip\noindent\emph{Step 5: Evaluate the two factors and conclude.}
Since $\mP_A X = X_R \otimes \u_A = X_0$, and thus $Y = (I - \mP_A) X$, applying \eqref{eq:proj-pythagoras-expanded} to $H = X$ gives
\ba
 \QMsup(Y\|S)
 &=\QMsup(X\|\omega_R\otimes\u_A)
   -\QMsup(X_R\otimes\u_A\|\omega_R\otimes\u_A)\\
 &=\QMsup(X\|\omega_R\otimes\u_A)
   -\QMsup(X_R\|\omega_R)\\
 &=|A|\,\QMsup(X\|\omega_R\otimes I_A)
   -\QMsup(X_R\|\omega_R).
\ea

Second, for the Petz quadratic form,
\ba
 \Q_2^{(g_P)}(Z\|W)
 &=\tr[(\tau_{\tilde{A}B}-W)^2W^{-1}]\\
 &=\tr[\tau_{\tilde{A}B}^2W^{-1}]-2\tr[\tau_{\tilde{A}B}]+\tr[W]\\
 &=\Q_2^{(g_P)}(\tau_{\tilde{A}B}\|W)-1
 =\bchiP(\tau_{\tilde{A}B}\|\u_{\tilde{A}}\otimes\tau_B).
\ea

Now combine~\eqref{eq:mixed-variance-identity-expanded} with
\eqref{eq:mixed-tensor} and the two evaluations above. We conclude
\be\label{eq:mixed-variance}
 V_{\mE}(X\|\omega_R\otimes\tau_B)
\leq{}\frac{\bchiP(\tau_{\tilde{A}B}\|\u_{\tilde{A}}\otimes\tau_B)}{|A|^2-1}\Bigl[
 |A|\,\QMsup(X_{RA}\|\omega_R\otimes I_A)
 -\QMsup(X_R\|\omega_R)\Bigr].
\ee
The term in square brackets is precisely $\QMsup(Y\|S)$ and is therefore
nonnegative. If we discard the nonnegative marginal subtraction, we obtain
\be\label{eq:mixed-variance-after_discarding}
 V_{\mE}(X\|\omega_R\otimes\tau_B)
 \leq\frac{|A|}{|A|^2-1}\,
 \bchiP(\tau_{\tilde{A}B}\|\u_{\tilde{A}}\otimes\tau_B)
 \QMsup(X_{RA}\|\omega_R\otimes I_A).
\ee

\subsection{Proof of Corollary \ref{cor:factorized-renyi-decoupling}}\label{app:factorized-renyi-decoupling}
First assume that
$c_{\mE}^{P}>0$ and take $\omega_R>0$ with
$\tr[\omega_R]=1$. Inequality \eqref{eq:mixed-variance-after_discarding}
gives, for every $X\in\herm(RA)$,
\be
 V_{\mE}(X\|\omega_R\otimes\tau_B)
 \leq c_{\mE}^{P}
 \QMsup(X_{RA}\|\omega_R\otimes I_A).
\ee
Taking the infimum over the Hermitian smoothing candidates
in~\eqref{eq:general_smoothed_V} 
yields
\be
 V_{\mE}^{\varepsilon}
 (\rho\|\omega_R\otimes\tau_B)
 \leq c_{\mE}^{P}
 \Q_2^{\varepsilon,\M}
 (\rho_{RA}\|\omega_R\otimes I_A).
\ee
Substituting this into the smooth trace-distance bound
\eqref{eq:general_smoothed_trace_decoupling}, we obtain
\be
\int dU\,\frac12\|
 \mE(U_A\rho_{RA}U_A^*) -\rho_R\otimes\tau_B\|_1\leq\varepsilon+\frac12
 \sqrt{c_{\mE}^{P}
 \Q_2^{\varepsilon,\M}
 (\rho_{RA}\|\omega_R\otimes I_A)}.
\ee
This is precisely the setting of Corollary 
\ref{cor:renyi-transfer}, with
$c=c_{\mE}^{P}$ and $\eta=\omega_R\otimes I_A$.
Consequently, for every $1<\alpha\leq2$,
\be
\int dU\,\frac12\|
 \mE(U_A\rho_{RA}U_A^*) -\rho_R\otimes\tau_B\|_1\leq\left(\frac{c_{\mE}^{P}}4\,
 2^{D_\alpha^\M(\rho_{RA}\|
 \omega_R\otimes I_A)}
 \right)^{(\alpha-1)/\alpha}.
\ee

We now optimize over $\omega_R$. Although the preceding
argument assumes $\omega_R>0$, this does not restrict the
infimum. Indeed, for any $\omega_R\in\md(R)$, set
$\omega_{R,\delta}=(1-\delta)\omega_R+\delta\u_R$.
Every POVM outcome probability for the reference
$\omega_{R,\delta}\otimes I_A$ is at least $1-\delta$
times the corresponding probability for
$\omega_R\otimes I_A$. Hence, for $\alpha>1$,
\be
 D_\alpha^\M(\rho_{RA}\|
 \omega_{R,\delta}\otimes I_A)
 \leq
 D_\alpha^\M(\rho_{RA}\|
 \omega_R\otimes I_A)-\log(1-\delta).
\ee
Letting $\delta\downarrow0$ shows that the infimum over
strictly positive reference states equals the infimum
over all density operators. Therefore,
\be
 \inf_{\substack{\omega_R\in\md(R)\\ \omega_R>0}}
 2^{D_\alpha^\M(\rho_{RA}\|
 \omega_R\otimes I_A)}
 =
 2^{-H_\alpha^{\M,\uparrow}(A|R)_\rho},
\ee
which proves~\eqref{eq:renyi-channel}.

If $c_{\mE}^{P}=0$, then
$\tau_{AB}=\u_A\otimes\tau_B$, so $\mE$ is a
replacer channel and the decoupling error vanishes.
Thus~\eqref{eq:renyi-channel} also holds in this case.

\subsection{Centering and smoothing for convex splitting}\label{app:distance-split}
Recall $Z(X)=\tau_{RA^n}(X)-X_R\otimes\sigma_A^{\otimes n}$ from~\eqref{eq:csl_deviation}. Initially assume that both $\omega_R\in\md(R)$ and $\sigma_A$ are
strictly positive. The $\Q_2$-version of
Theorem~\ref{csl}, namely~\eqref{eq:thm2:Q}, then applies to every
$X_{RA}\in\herm(RA)$ and gives
\be\label{eq:csl_Q_X}
\Q_2(\tau_{RA^n}(X)\|\omega_R\otimes\sigma_A^{\otimes n})
=(1-\|\p\|^2)\Q_2(X_R\|\omega_R)
+\|\p\|^2\Q_2(X_{RA}\|\omega_R\otimes\sigma_A).
\ee
We next rewrite this identity in terms of the centered operator
$Z(X)$. Below we use the symmetric bilinear form $\mB$ \eqref{eq:bilinear} associated with $\Q_2$, so that
$\Q_2(Y\|\eta)=\mB_\eta(Y,Y)$. Expanding this form gives
\ba\label{eq:csl_centered_expansion}
\Q_2\left(
Z(X)
\big\|
\omega_R\otimes\sigma_A^{\otimes n}
\right)=\,
&\Q_2\left(
\tau_{RA^n}(X)
\big\|
\omega_R\otimes\sigma_A^{\otimes n}
\right)
+
\Q_2\left(
X_R\otimes\sigma_A^{\otimes n}
\big\|
\omega_R\otimes\sigma_A^{\otimes n}
\right)\\
&-2\mB_{\omega_R\otimes\sigma_A^{\otimes n}}
\left(
\tau_{RA^n}(X),
X_{\tR}\otimes\sigma_{\tA}^{\otimes n}
\right).
\ea
The common-factor
multiplicativity~\eqref{CF:multiplicativity} gives
\be\label{eq:csl_product_Q}
\Q_2(X_R\otimes\sigma_A^{\otimes n}
\|\omega_R\otimes\sigma_A^{\otimes n})
=\Q_2(X_R\|\omega_R).
\ee
For the cross term, applying~\eqref{CF:multiplicativity_B} to the
common factors $\sigma_{A_i}$, and then~\eqref{eq:mB_right} to the
remaining $A_x$ system, yields
\ba\label{eq:csl_cross_term}
&\mB_{\omega_R\otimes\sigma_A^{\otimes n}}
\left(\tau_{RA^n}(X),X_{\tR}\otimes\sigma_{\tA}^{\otimes n}\right)\\
&\qquad=\sum_{x\in[n]}p_x\,
\mB_{\omega_R\otimes\sigma_{A_x}}
\left(X_{RA_x},X_{\tR}\otimes\sigma_{\tA_x}\right)\\
&\qquad=\sum_{x\in[n]}p_x\,\Q_2(X_R\|\omega_R)
=\Q_2(X_R\|\omega_R).
\ea
Substituting \eqref{eq:csl_Q_X}, \eqref{eq:csl_product_Q}, and
\eqref{eq:csl_cross_term} into
\eqref{eq:csl_centered_expansion} gives 
\eqref{eq:csl_centered_Q}.

This identity also holds for singular references under the support
condition of Theorem~\ref{csl}. Specializing to $\QMg$ and applying~\eqref{eq:trace_QM}, we obtain,
for strictly positive $\omega_R$ and $\sigma_A$,
\be\label{eq:csl_trace_full_rank}
\frac12\|Z(X)\|_1
\leq\frac{\|\p\|}{2}
\sqrt{\QMg(X_{RA}\|\omega_R\otimes\sigma_A)
-\QMg(X_R\|\omega_R)}.
\ee

We now extend this estimate to arbitrary reference states. Fix
$X_{RA}$ with
$\QMsup(X_{RA}\|\omega_R\otimes\sigma_A)<\infty$,
and regularize both factors:
\be\label{eq:csl_reference_regularization}
\omega_{R,\delta}=\frac{\omega_R+\delta I_R}{1+\delta|R|},
\qquad
\sigma_{A,\delta}=\frac{\sigma_A+\delta I_A}{1+\delta|A|}.
\ee
Let $\tau^{(\delta)}_{RA^n}(X)$ denote the construction
\eqref{eq:csl_tau_X} with every copy of $\sigma_A$ replaced by
$\sigma_{A,\delta}$. Applying~\eqref{eq:csl_trace_full_rank} to
these strictly positive reference states gives
\be\label{eq:csl_regularized_trace}
\frac12\left\|\tau^{(\delta)}_{RA^n}(X)
-X_R\otimes\sigma_{A,\delta}^{\otimes n}\right\|_1 \leq\frac{\|\p\|}{2}
\sqrt{\QMg(X_{RA}\|\omega_{R,\delta}\otimes\sigma_{A,\delta})
-\QMg(X_R\|\omega_{R,\delta})}.
\ee
For fixed $n$ and $X$, both operators on the left converge in trace
norm to their unregularized counterparts. On the right, the product
version of~\eqref{eq:measured_regularization_limit} gives convergence
of the first quadratic quantity to
$\QMsup(X_{RA}\|\omega_R\otimes\sigma_A)$.
The marginal quantity converges to
$\QMsup(X_R\|\omega_R)$, which is finite by data processing
under $\tr_A$ (see Appendix~\ref{App1:min}). Thus both limits are finite, and their difference is
nonnegative. Letting $\delta\downarrow0$ proves
\be\label{eq:csl_trace_unsmoothed}
\frac12\|\tau_{RA^n}(X)-X_R\otimes\sigma_A^{\otimes n}\|_1
\leq\frac{\|\p\|}{2}
\sqrt{\QMsup(X_{RA}\|\omega_R\otimes\sigma_A)
-\QMsup(X_R\|\omega_R)}.
\ee
No support inclusion is required: finiteness of the joint measured
quantity suffices. After discarding the marginal subtraction, the
resulting estimate also holds when the joint quantity is infinite,
with an infinite right-hand side.

Now let $\rho_{RA}\in\md(RA)$, $\varepsilon\in[0,1)$, and
$X\in\herm(RA)$ with $X\leq\rho$ and $\|\rho-X\|_+\leq\varepsilon$.
Set $D_{RA}=\rho_{RA}-X_{RA}\geq0$. By linearity,
\be\label{eq:csl_smoothing_decomposition}
Z(\rho)=Z(X)+Z(D).
\ee
The two operators $\tau_{RA^n}(D)$ and
$D_R\otimes\sigma_A^{\otimes n}$ are positive semidefinite and have
the same trace $\tr[D_{RA}]\leq\varepsilon$. Consequently,
\be\label{eq:csl_smoothing_triangle}
\frac12\|Z(\rho)\|_1
\leq\varepsilon+\frac12\|Z(X)\|_1.
\ee
For each such $X$ with finite joint measured quantity,
\eqref{eq:csl_trace_unsmoothed} therefore gives
\be\label{eq:csl_smoothing_intermediate}
\frac12\|Z(\rho)\|_1
\leq\varepsilon+\frac{\|\p\|}{2}
\sqrt{\QMsup(X_{RA}\|\omega_R\otimes\sigma_A)
-\QMsup(X_R\|\omega_R)}.
\ee
In particular, retaining the marginal subtraction and optimizing
gives the stronger centered bound\footnote{We use the convention $\inf\varnothing=+\infty$.}
\be\label{eq:csl_smoothed_trace_centered}
\frac12\|Z(\rho)\|_1 \leq\varepsilon+\frac{\|\p\|}{2}
\sqrt{\inf_{\substack{X\in\herm(RA),\\ X\leq\rho,\quad \|\rho-X\|_+\leq\varepsilon,\\
\QMsup(X_{RA}\|\omega_R\otimes\sigma_A)<\infty}}
\left\{\QMsup(X_{RA}\|\omega_R\otimes\sigma_A)
-\QMsup(X_R\|\omega_R)\right\}}.
\ee

Alternatively, we can discard the nonnegative marginal term before
optimizing. Equation~\eqref{eq:RT_Hermitian_smoothing} then gives Proposition \ref{prop:smooth-trace-convex-split}.

\medskip

The optimization in Corollary \ref{cor:optimized-smooth-trace-convex-split} may be restricted to strictly positive
$\omega_R$. Indeed, the product eigenbasis gives
\be
\QMsup(X_{RA}\|\omega_{R,\delta}\otimes\sigma_A)
\leq(1+\delta|R|)
\QMsup(X_{RA}\|\omega_R\otimes\sigma_A),
\ee
and the argument of~\eqref{eq:general_smoothed_V_optimized} applies.
Regularizing $\sigma_A$ in the proof was nevertheless essential:
strict positivity of $\omega_R$ alone does not make the product
reference strictly positive when $\sigma_A$ is singular.

\subsection{Proof of Corollary \ref{cor:renyi-convex}}\label{app:proof_cor:renyi-convex}
\begin{proof}
Fix $\omega_R$ and write $\xi=\omega_R\otimes\sigma_A$ and $D_\omega=D_\alpha^\M(\rho_{RA}\|\xi)$. First assume $1<\alpha<2$ and $D_\omega<\infty$. Then $\rho=\Pi_\xi\rho\Pi_\xi$, where $\Pi_\xi$ projects onto $\supp\xi$. For any smoothing candidate $X_i\leq\rho$, compression gives $\Pi_\xi X_i\Pi_\xi\leq\rho$ and $\tr(\rho-\Pi_\xi X_i\Pi_\xi)=\tr[\Pi_\xi(\rho-X_i)\Pi_\xi]\leq\tr(\rho-X_i)$. If $\QMsup(X_i\|\xi)$ is finite, compression discards only nonnegative terms from~\eqref{eq:QM:spectral} in the eigenbasis of $\xi$. Hence $\QMsup(\Pi_\xi X_i\Pi_\xi\|\xi)\leq\QMsup(X_i\|\xi)$. This inequality also holds when its right-hand side is infinite. Thus at each position we may choose $X_i$ supported on $\supp\xi$, with $\tr(\rho-X_i)\leq\varepsilon_i$, when taking the infimum. Write $Z_i$ for its single-position contribution to~\eqref{eq:csl_deviation},
\be
 Z_i\coloneqq\bigl((X_i)_{RA_i}-(X_i)_R\otimes\sigma_{A_i}\bigr)
       \otimes\bigotimes_{\ell\ne i}\sigma_{A_\ell}.
\ee
To evaluate the cross terms, use the bilinear form $\mB$ of~\eqref{eq:bilinear} with the measured weight $g_M$ of~\eqref{eq:g_M}. For $i\ne j$, tracing $Z_i$ down to $RA_j$ gives
\be
 \tr_{A_{\ne j}}Z_i
 =\bigl(\tr_A X_i-(X_i)_R\,\tr\sigma_A\bigr)\otimes\sigma_{A_j}=0 ,
\ee
where $\tr_{A_{\ne j}}$ traces out all $A$-slots except $A_j$. Since $Z_j$ has the reference factors on all those other $A$-slots, \eqref{eq:mB_right} gives
\be
 \mB_{\omega_R\otimes\sigma_A^{\otimes n}}(Z_i,Z_j)
 =\mB_{\xi}\bigl(\tr_{A_{\ne j}}Z_i,\,X_j-(X_j)_R\otimes\sigma_A\bigr)=0 .
\ee
For each $i$, apply~\eqref{eq:csl_centered_Q} with input $X_i$ and all the probability on position $i$. This evaluates the diagonal term $\mB_{\omega_R\otimes\sigma_A^{\otimes n}}(Z_i,Z_i)=\QMsup(Z_i\|\omega_R\otimes\sigma_A^{\otimes n})$. Expanding the square and using the vanishing cross terms gives
\be
 \QMsup\left(\sum_i p_i Z_i\,\middle\|\,\omega_R\otimes\sigma_A^{\otimes n}\right)
 =\sum_i p_i^2\,\mB_{\omega_R\otimes\sigma_A^{\otimes n}}(Z_i,Z_i)
 =\sum_i p_i^2
   \bigl(\QMsup(X_i\|\xi)-\QMsup((X_i)_R\|\omega_R)\bigr)
 \le\sum_i p_i^2\QMsup(X_i\|\xi).
\ee
The last inequality drops the nonnegative marginal terms. By~\eqref{eq:trace_QM}, the square root of the right-hand side upper bounds $\|\sum_i p_i Z_i\|_1$. Restoring the residual $\rho-X_i$ at each position gives
\be
 Z(\rho)-\sum_i p_i Z_i
 =\sum_i p_i\left[
   \bigl(\rho_{RA_i}-(X_i)_{RA_i}\bigr)
      \otimes\bigotimes_{j\ne i}\sigma_{A_j}
   -\bigl(\rho_R-(X_i)_R\bigr)\otimes\sigma_A^{\otimes n}
 \right].
\ee
Since $X_i\leq\rho$, both operators in the brackets are positive and each has trace $\tr(\rho-X_i) \leq \varepsilon_i$. The triangle inequality therefore gives
\be
 \frac12\left\|Z(\rho)-\sum_i p_i Z_i\right\|_1
 \leq \sum_i p_i\,\tr(\rho-X_i)
 \leq \sum_i p_i\varepsilon_i .
\ee
Omit positions with $p_i=0$ and take $\varepsilon_i>0$ at each remaining
position. For $0<\varepsilon_i<1$, take the infimum over $X_i$ and use
\eqref{eq:smooth-renyi-conversion} to bound
$\Q_2^{\varepsilon_i,\M}(\rho_{RA}\|\xi)$ by
$K_\alpha 2^{D_\omega}\varepsilon_i^{-r_\alpha}$.
For $\varepsilon_i\ge1$, take $X_i=0$, since $\tr(\rho-X_i)=1$
and $\QMsup(0\|\xi)=0$. The choices at different positions are independent.
Combining the two preceding trace-norm estimates gives
\be\label{eq:Z_p:by:eps_i}
 \frac12\|Z(\rho)\|_1\le\sum_i p_i\varepsilon_i+
 \tfrac12\left(K_\alpha 2^{D_\omega}\sum_i p_i^2\varepsilon_i^{-r_\alpha}\right)^{1/2}.
\ee
A special choice of $\varepsilon_i$ will help us bring the bound \eqref{eq:Z_p:by:eps_i} to the form appropriate for Corollary \ref{cor:renyi-transfer}. For $t>0$, choose $\varepsilon_i=t p_i^{\alpha-1}$ at each position
with $p_i>0$. Since $(\alpha-1)r_\alpha=2-\alpha$, the two sums in
\eqref{eq:Z_p:by:eps_i} become
\be
 \sum_i p_i\varepsilon_i=t\|\p\|_\alpha^\alpha,\qquad
 \sum_i p_i^2\varepsilon_i^{-r_\alpha}
 =t^{-r_\alpha}\sum_i p_i^{2-(\alpha-1)r_\alpha}
 =t^{-r_\alpha}\|\p\|_\alpha^\alpha.
\ee
Setting $\varepsilon=t\|\p\|_\alpha^\alpha$ and
$c=\|\p\|_\alpha^{\alpha(1+r_\alpha)}$ therefore gives
\be
 \frac12\|Z(\rho)\|_1
 \le \varepsilon+
 \frac12\sqrt{cK_\alpha 2^{D_\omega}}\,\varepsilon^{-r_\alpha/2}.
\ee
Minimizing over $\varepsilon>0$ as in the proof of
Corollary~\ref{cor:renyi-transfer}, and using
$(1+r_\alpha)(\alpha-1)=1$, yields
\be
 \frac12\|Z(\rho)\|_1
 \le \left(\frac{2^{D_\omega}}4\right)^{(\alpha-1)/\alpha}
      \|\p\|_\alpha .
\ee
At $\alpha=2$, applying Corollary~\ref{cor:renyi-transfer} directly
to~\eqref{eq:csl_smoothed_trace} with $c=\|\p\|_2^2$ gives the same
bound. Taking the infimum over $\omega_R$ gives~\eqref{eq:renyi-convex}.
\end{proof}

\end{appendix}
\end{document}